\documentclass[aps,prd,reprint,onecolumn,11pt,tightenlines,superscriptaddress,longbibliography,nofootinbib]{revtex4-2}
\usepackage[T1]{fontenc}
\usepackage{amsmath,amssymb,mathrsfs,graphicx,booktabs,array,placeins}
\usepackage[colorlinks=true,citecolor=blue,linkcolor=blue,urlcolor=blue]{hyperref}
\newcommand{\ii}{\mathrm{i}}
\newcommand{\msw}{m_{\mathrm{SW}}}
\newcommand{\mphi}{m_{\phi}}
\newcommand{\Cin}{C_{\mathrm{in}}}
\newcommand{\Cout}{C_{\mathrm{out}}}
\newcommand{\Hc}{\mathcal H}
\newcommand{\Ac}{\mathcal A}
\newcommand{\Qc}{\mathcal Q}
\newcommand{\del}[1]{\left(\tfrac14-#1^2\right)}
\newcommand{\vp}{\varpi}
\newcommand{\Rc}{\mathcal R}
\newcommand{\Xil}{\Xi_{\rm ext}}
\newcommand{\ptens}{\mathsf{h}}
\newcommand{\Jrf}{\mathsf{J}}
\newcommand{\Ddu}{\mathsf{D}}
\newcommand{\Mform}{\mathcal{M}}
\newcommand{\Iform}{\mathcal{I}}
\DeclareMathOperator{\Log}{Log}
\DeclareMathOperator{\Wr}{W}
\DeclareMathOperator{\diag}{diag}

\hypersetup{pdftitle={Kerr Proca connection amplitudes and spectra from a confluent Seiberg-Witten quiver},pdfauthor={Peng Yang, Masataka Matsumoto, Xian-Hui Ge, Kilar Zhang}}
\ifdefined\pdfglyphtounicode
  \IfFileExists{glyphtounicode-cmex.tex}{\input{glyphtounicode-cmex.tex}}{}
\fi
\begin{document}
\title{Kerr Proca connection amplitudes and spectra from a confluent Seiberg--Witten quiver}
\author{Peng Yang}
\email[Email: ]{yangpeng522@shu.edu.cn}
\affiliation{Department of Physics and Institute for Quantum Science and Technology, Shanghai University, 99 Shangda Road, Shanghai 200444, China}
\author{Masataka Matsumoto}
\email[Email: ]{mmatsumoto173@g.chuo-u.ac.jp}
\affiliation{Department of Physics, Chuo University, 1-13-27 Kasuga, Bunkyo-ku, Tokyo 112-8551, Japan}
\affiliation{Department of Physics and Institute for Quantum Science and Technology, Shanghai University, 99 Shangda Road, Shanghai 200444, China}
\author{Xian-Hui Ge}
\email[Corresponding author: ]{gexh@shu.edu.cn}
\affiliation{Department of Physics and Institute for Quantum Science and Technology, Shanghai University, 99 Shangda Road, Shanghai 200444, China}
\author{Kilar Zhang}
\email[Corresponding author: ]{kilar@shu.edu.cn}
\affiliation{Department of Physics and Institute for Quantum Science and Technology, Shanghai University, 99 Shangda Road, Shanghai 200444, China}
\affiliation{Shanghai Key Lab for Astrophysics, Shanghai Normal University, 100 Guilin Road, Shanghai 200234, China}
\affiliation{Shanghai Key Laboratory of High Temperature Superconductors, Shanghai 200444, China}

\begin{abstract}
We derive a normalized Seiberg--Witten connection formula for all three Proca polarizations on a subextremal Kerr black hole. In the confluent extended Heun equation governing radial propagation, fusion at the apparent singularity leaves two contributions to the incident amplitude. Their cancellation fixes the quasinormal frequencies, while their interference at real frequencies governs absorption. At fixed subextremal spin, generic Maxwell doublets acquire equal and opposite complex frequency shifts to first order in the squared mass, as follows from electromagnetic duality and a principal tensor virial identity. For the corotating dipole, a small mass splits the near horizon conformal weights of the two transverse fundamental modes. Scaled by the Hawking temperature, their damping rates then oscillate with distinct limiting periods in the logarithm of the dimensionless horizon gap, reversing the lifetime ordering infinitely often toward extremality. A finite temperature expansion predicts the spin and absorption contrast at the first crossing.
\end{abstract}
\maketitle

\section{Introduction}
\label{sec:intro}

Quasinormal modes (QNMs) appear as poles of a black hole scattering amplitude~\cite{Berti:2009kk}. The imaginary part of a pole fixes the damping rate, whereas absorption at real frequencies also depends on the phase of the returning wave. On a Kerr black hole of mass $M$ and spin $a$ ($\chi=a/M$), a vector mass $\mu$ breaks electromagnetic duality, lifts the degeneracy of the two transverse Maxwell polarizations, and introduces a longitudinal (scalar type) mode. Separation of the Kerr Proca equations~\cite{Lunin:2017drx,Krtous:2018bvk,Frolov:2018ezx} has enabled studies of superradiant quasibound states~\cite{Brito:2015oca,Dolan:2018dqv}, all three QNM polarizations up to $\chi=0.99$~\cite{Percival:2020skc}, and polarization dependent greybody factors~\cite{Calza:2026}. We ask how the near extremal poles of the corotating dipole constrain absorption in its two transverse channels as $\mu\to0$.

Both observables follow from the connection between the horizon and infinity. For radial equations of confluent Heun type, a quantum Seiberg--Witten (SW) curve encodes this connection. A single gauge node suffices for the massless Teukolsky equation~\cite{Aminov:2020yma,Bonelli:2021uvf}, massive scalars on extremal Reissner--Nordstr\"om~\cite{Wang:2026ern}, and the Schwarzschild Proca odd vector and monopole sectors~\cite{Ge:2025yqk}. For Kerr Proca, the zeros of $1+\nu^2r^2$, where $\nu$ is the separation parameter, introduce two additional singularities into the radial equation. We use the two node case of the extended Heun hierarchy~\cite{Yang:2026xrz}. Its confluent limit~\cite{Yang:2026dpt} has three regular singular points and one irregular point of rank one, and admits a connection formula from quiver gauge theory and irregular Liouville theory~\cite{Bonelli:2022ten,Lisovyy:2022flm,Arnaudo:2025kof,Liu:2024eut}.

Writing the radial equation as a traceless $2\times2$ system removes both extra poles, while projection onto a radiation eigenvector at infinity introduces a single apparent singularity. Its position and residue encode the frequency dependent angular eigenvalue. The absence of a logarithmic solution yields a recursion for the prepotential. Fusion leaves two of the four quiver channels. We fix their normalizations by combining monodromy preserving transport with weak coupling matching.

The resulting connection formula applies to all three polarizations. Away from the poles, comparison with direct radial integration tests both the normalization of the incident amplitude and the choice of sheet. We use this formula to explain the lifetime crossings of the transverse dipole modes studied in the companion Letter~\cite{CompanionPRL}.

Near extremality, corotating zero damped modes accumulate at the superradiant threshold with damping rates proportional to the Hawking temperature $T_H$. For the corotating dipole, the leading pole estimate gives both transverse fundamental modes the same damping rate $\pi T_H$, leaving their lifetime ordering open. Extending near horizon matching and monodromy methods~\cite{Detweiler:1980gk,Bredberg:2009,Hartman:2009,Castro:2013} to massive vector fields, we obtain the oscillatory throat correction to each scaled damping rate. A small nonzero field mass splits the two near horizon conformal weights and drives infinitely many lifetime reversals as $\chi\to1$. Because the regular quiver coupling scales linearly with $T_H$, the connection series becomes a systematic finite temperature expansion that resolves the first reversal and predicts the absorption contrast there.

Equal lifetimes constrain only the imaginary parts of the two poles. The real parts can still differ, as can the interference phases at a common incident frequency. We construct sequences of crossings along which the absorbed fractions at $M\omega=1/2$ differ by $5.60$ percentage points in the limit $\mu\to0$. A uniform bound on the contrast shows how this effect depends on frequency resolution.

The first crossing occurs while the two throat phases are still close. Its limiting spin as $\mu\to0$ can therefore be obtained from perturbation theory at fixed spin. For a generic Maxwell doublet, electromagnetic duality and a principal tensor virial identity imply that the two complex frequency shifts at order $(M\mu)^2$ are equal and opposite. We also use the normalized amplitudes to compute radial reflection residues and to continue the spectrum below threshold to quasibound states.

We use $G=c=\hbar=1$ and set $M=1$ except where $M$ is restored explicitly (notably in Sec.~\ref{sec:antisymmetry}), with $\chi=a/M$, $\epsilon=1-\chi$, and $x=(M\mu)^2$. We denote damping by $\Gamma=-\operatorname{Im}\omega$ and the Euler function by $\Gamma(\cdot)$.

\section{Kerr Proca connection amplitudes}
\label{sec:quiver}
\subsection{From Kerr Proca waves to a confluent extended Heun equation}
\label{sec:reduction}

A massive vector (Proca) field $A_\alpha$ on a Kerr background obeys~\cite{Dolan:2018dqv,Percival:2020skc}
\begin{equation}
 \nabla_\beta F^{\beta\alpha}=\mu^2 A^\alpha,
 \qquad F_{\alpha\beta}=\nabla_\alpha A_\beta-\nabla_\beta A_\alpha,
 \label{eq:proca}
\end{equation}
and separates for modes with harmonic dependence $e^{-\ii\omega\tau+\ii\mphi\phi}$ in Boyer--Lindquist coordinates. With $\Delta=r^2-2r+a^2$, $r_\pm=1\pm\sqrt{1-a^2}$, $c=a^2\omega-a\mphi$, $K_r=\omega r^2+c$, $Q_r=1+\nu^2 r^2$, $\sigma=\omega-\nu^2c$, $q_\theta=1-a^2\nu^2\cos^2\theta$, and $K_\theta=\mphi-a\omega\sin^2\theta$, where $\nu$ is the separation parameter, the radial and angular equations read
\begin{align}
 Q_r(\Delta R'/Q_r)' &+\left[\frac{K_r^2}{\Delta}+\frac{2-Q_r}{Q_r}\frac{\sigma}{\nu}-\frac{Q_r\mu^2}{\nu^2}\right]R=0,\label{eq:radial}\\
 \frac{q_\theta}{\sin\theta}\partial_\theta\left(\frac{\sin\theta}{q_\theta}\partial_\theta S_\theta\right)
 &-\left[\frac{K_\theta^2}{\sin^2\theta}+\frac{2-q_\theta}{q_\theta}\frac{\sigma}{\nu}-\frac{q_\theta\mu^2}{\nu^2}\right]S_\theta=0.\label{eq:angular}
\end{align}
Regularity at both poles of the sphere fixes $\nu$ on each polarization branch. We define
\begin{equation}
 g=r_+-r_-,\qquad q=\sqrt{\mu^2-\omega^2},\qquad
 \rho_\pm=\frac{2r_\pm\omega-a\mphi}{g},\qquad
 m_0=\frac{2\omega^2-\mu^2}{q},
 \label{eq:boundary-parameters}
\end{equation}
and continue $q=+\ii\sqrt{\omega^2-\mu^2}$ from real $\omega>\mu$ into the lower half plane. In terms of the unit solutions
\begin{equation}
 R_H\sim(r-r_+)^{-\ii\rho_+},\qquad
 R_{\mathrm{out}}\sim e^{qr}r^{-m_0},\qquad
 R_{\mathrm{in}}\sim e^{-qr}r^{m_0},
 \label{eq:physical-bases}
\end{equation}
the connection coefficients are defined by $R_H=A_{\rm out}R_{\rm out}+A_{\rm in}R_{\rm in}$, and a QNM has $A_{\rm in}=0$; following Ref.~\cite{Percival:2020skc}, we label the three polarization branches even vector, odd vector, and scalar type.

Throughout this section we consider nonextremal Kerr black holes ($g\ne0$) at generic, nonresonant parameters. The radial equation forces $\Delta R'+\sigma rR/\nu=0$ at each zero of $Q_r$ when $R$ is analytic there. Both apparent poles are therefore removed by the vector $Y=(R,(\Delta R'+\sigma rR/\nu)/Q_r)^T$, which obeys
\begin{equation}
 Y'=\frac{1}{\Delta}
 \begin{pmatrix}
 -\sigma r/\nu & 1+\nu^2r^2\\[2pt]
 (q^2r^2-2\mu^2r+\mu^2a^2-\nu^2c^2)/\nu^2 & \sigma r/\nu
 \end{pmatrix}Y
 =\left[\mathsf A_\infty+\frac{\mathsf A_+}{r-r_+}+\frac{\mathsf A_-}{r-r_-}\right]Y,
 \label{eq:system}
\end{equation}
where $\mathsf A_\infty$ has the eigenvalues $\pm q$ and the residues $\mathsf A_j$ ($j=\pm$) have the eigenvalues $\pm\ii\rho_j$. This is the linear system associated with Painlev\'e~V~\cite{Jimbo:1981zz2,Novaes:2014lha,CarneirodaCunha:2015hzd,CarneirodaCunha:2019tia,Lisovyy:2018mnj,Lisovyy:2021bkm}. Diagonalizing $\mathsf A_\infty$ gives $y'=Ay+Bv$, $v'=Cy-Av$, with
\begin{align}
 y&=\frac{R}{2\nu^2}-\frac{Y_2}{2q},&v&=\frac{R}{2\nu^2}+\frac{Y_2}{2q},\label{eq:cyclic}\\
 d_A&=\frac{\sigma}{\nu}-\frac{\mu^2}{q},&
 r_A&=\frac{q/(2\nu^2)-(\mu^2a^2-\nu^2c^2)/(2q)}{d_A},\notag\\
 N&=-qr^2+\frac{\mu^2r}{q}-\frac{q}{2\nu^2}
       -\frac{\mu^2a^2-\nu^2c^2}{2q},&
 A&=\frac{N}{\Delta},\qquad
 B=-\frac{d_A(r-r_A)}{\Delta},\qquad
 E=\frac{B'}{B}.
 \label{eq:AB}
\end{align}
Eliminating $v$ and setting $\psi=y/\sqrt B$ gives
\begin{equation}
 \psi''+V_r(r)\psi=0,\qquad
 V_r=-A'-A^2-BC+AE+\frac{E'}2-\frac{E^2}4.
 \label{eq:normalr}
\end{equation}
The single zero of $B$ is an apparent singular point with exponents $-1/2$ and $3/2$. In terms of $h=r_A-r_+$, $z=(r-r_+)/h$, $t=-g/h$, $L=2qh$, $a_0=\ii\rho_+$, $a_t=\ii\rho_-$, and $\msw=m_0+1/2$, the equation becomes $\psi_{zz}+Q(z)\psi=0$ with
\begin{equation}
 Q(z)=\frac{\del{a_0}}{z^2}+\frac{\del{a_t}}{(z-t)^2}
 -\frac{3}{4(z-1)^2}+\frac{u_0}{z(z-1)}
 +\frac{(t-1)u_t}{z(z-1)(z-t)}-\frac{L^2}{4}+\frac{\msw L}{z}.
 \label{eq:curve}
\end{equation}
Equation~\eqref{eq:curve} is the confluent extended Heun equation of the $SU(2)\times SU(2)$ quantum curve~\cite{Yang:2026xrz,Yang:2026dpt,Gaiotto:2009we,Nekrasov:2013xda}. The shift by one half in $\msw$ comes from the cancellation of the leading outgoing term in $y$. Table~\ref{tab:dictionary} gives the map in terms of the physical input $(a,\mu,\omega,\mphi,\nu)$.

\begin{table}[!htbp]
\centering
\small
\renewcommand{\arraystretch}{1.18}
\begin{tabular}{@{}l@{\hspace{2.2em}}l@{}}
\toprule
Kerr Proca data & Quantum curve at $\epsilon_1=1$\\
\midrule
Horizons $r_+,r_-$ and zero $r_A$ of $B$
 & $z=0,t,1$ with $z=(r-r_+)/h$, $h=r_A-r_+$\\
Horizon gap and radiation scale & $t=-g/h$, \quad $L=2qh$, \quad $tL=-2qg$\\
Horizon exponents & $a_0=\ii\rho_+$, \quad $a_t=\ii\rho_-$\\
Apparent point and Coulomb tail & $a_1=1$, \quad $\msw=1/2+(2\omega^2-\mu^2)/q$\\
\addlinespace[4pt]
Shifted residue at $z=1$ & $s_A=\big[\sigma r_A/\nu-qQ_r(r_A)/\nu^2+h/2\big]/(r_A-r_-)$\\
No logarithm at $z=1$ & $u_t=(1-t)(a_0^2-s_A^2+L^2/4-\msw L)-(1/4-a_t^2)/(1-t)$\\
Second accessory parameter & $u_0=u_t+s_A+1/2$\\
Horizon pair trace $2\cos(2\pi b)$ & $(b_1,b_2)=(b+1/2,b)$ on the chosen lift\\
\bottomrule
\end{tabular}
\caption{Kerr Proca to SW dictionary for generic $gq\nu d_A\ne0$ and $r_A\ne r_\pm$, with $q$, $d_A$, and $r_A$ defined in Eqs.~\eqref{eq:boundary-parameters} and~\eqref{eq:AB}. The accessory entries require only the angular eigenvalue and the physical parameters, whereas integer and sign choices for $b$ are fixed by continuation.}
\label{tab:dictionary}
\end{table}

The accessory entries follow from $N-\Delta B=\sigma r/\nu-qQ_r/\nu^2$. At the zero $r_A$ of $B$ the residue of $Q$ is $s_A+1/2=h[N(r_A)+\Delta'(r_A)/2]/\Delta(r_A)$, combining the two accessory terms in Eq.~\eqref{eq:curve} into $u_t/[z(z-t)]+(s_A+1/2)/[z(z-1)]$. Because the two Frobenius exponents at $z=1$ differ by two, the recurrence is resonant, and the absence of a logarithm fixes $u_t$ as in Table~\ref{tab:dictionary}. Both local solutions then change sign on a circuit around $z=1$, and this sign cancels against that of $\sqrt B$ in $y=\sqrt B\,\psi$. Even though $z=1$ is apparent and carries no boundary condition, its residue $s_A+1/2$ enters the accessory parameters and therefore the connection problem.

Appendix~\ref{app:dictionary} derives the same map from the horizon residues and gives the explicit basis conversion factors $k_j$. If $R_j\mapsto k_j\Phi_j$ for the unit normal form waves $j=H,{\rm in},{\rm out}$ and $\Phi_H=\Cout\Phi_{\rm out}+\Cin\Phi_{\rm in}$, the map preserves the zeros that define the QNMs, since
\begin{equation}
 \Cin=\frac{k_{\mathrm{in}}}{k_H}A_{\mathrm{in}},\qquad
 \Wr_r[\psi_1,\psi_2]=\frac{\Delta}{2q\nu^2Q_r}\Wr_r[R_1,R_2].
 \label{eq:zero-and-wronskian-map}
\end{equation}

\subsection{Connection formula and choice of sheet}
\label{sec:connection}

We denote the Coulomb parameters of the two gauge nodes by $b_1,b_2$ and take the Nekrasov--Shatashvili (NS) limit $\epsilon_2\to0$ of the $\Omega$ background in units where $\epsilon_1=1$. Fusion at the apparent point~\cite{Yang:2026dpt} fixes
\begin{equation}
 a_1=1,\qquad b_1=b+\frac12,\qquad b_2=b,\qquad B_0=b+\frac12.
 \label{eq:fusion}
\end{equation}
The trace of the monodromy around the pair of horizons, $\operatorname{tr}M_{0t}=2\cos(2\pi b)$, fixes $b$ up to a sign and an integer, with $2B_0\notin\mathbb Z$. The loop does not enclose $z=1$, so that $\sqrt B$ returns to itself. We select the lift by continuation and by matching the accessory parameters. Let $F=F_{\rm inst}+F_{U(1)}$ be the NS prepotential~\cite{Nekrasov:2002qd,Nekrasov:2003rj,Nekrasov:2009rc}, normalized by $F(0,0)=0$, with $F_{U(1)}=-2(a_t+\tfrac12)(a_1+\tfrac12)\log(1-t)+(\tfrac12-a_1)L+(a_t+\tfrac12)tL$. With $P=tF_t$ and $H=LF_L$, where subscripts denote derivatives, the Matone relations~\cite{Matone:1995rx,Flume:2004rp,Iwaki:2026accessory} give
\begin{equation}
 u_t=U_t+P,\qquad U_t=a_0^2+a_t^2-\tfrac14-B_0^2,\qquad u_0=a_0^2+a_t^2+\tfrac12-b^2+H.
 \label{eq:matone}
\end{equation}
Their difference is $s_A=B_0+H-P$. For given $(a,\mu,\omega,\mphi)$, the angular eigenvalue thus fixes the accessory data entering the Matone relations. In practice we solve one Matone relation for $b$ and use the second to monitor series truncation, with independent checks from direct radial integration.

Writing $Q=-3/[4(z-1)^2]+c_1/(z-1)+c_0+\cdots$ with $c_1=u_0-u_t$, the absence of a logarithm requires $(u_0-u_t)^2+c_0=0$, that is,
\begin{equation}
 (H-P)^2+(2b+1)H-2bP+\frac{t(P+U_t)}{1-t}+\del{a_t}[(1-t)^{-2}-1]+\msw L-L^2/4=0 .
 \label{eq:Fpde}
\end{equation}
This relation, the confluent limit of a degenerate block equation~\cite{Belavin:1984vu,Alday:2009aq,Litvinov:2013sxa,Lencses:2017dgf}, determines $F$ and $D=dF/db=(F_{b_1}+F_{b_2})|_{\rm fusion}$ recursively at generic $b$ (Appendix~\ref{app:fusion}). The coefficient $f_{ik}$ enters linearly with the factor
\begin{equation}
 d_{ik}=(2b+1)k-2bi,\qquad F=\sum_{i+k\ge1}f_{ik}t^iL^k .
 \label{eq:denominator}
\end{equation}

With $u_r=(r-r_+)/g$, $z=-tu_r$, and $\Omega=2qg=-tL$, we normalize the horizon, outgoing, and incoming normal form waves to $u_r^{1/2-a_0}$, $e^{\Omega u_r/2}u_r^{-\msw}$, and $e^{-\Omega u_r/2}u_r^{\msw}$, respectively, and continue them to $\arg u_r=\pi/2-\arg\Omega$ along a path that avoids $u_r=-1$ and $u_r=-1/t$. All powers are transported with $\ell_\Lambda=\log\Omega-\ii\pi=\Log(tL)$, starting from $0<\arg\Omega<\pi$. The kernels for the upper sector~\cite{NIST:DLMF} are
\begin{equation}
 \Hc(x,y;c)=\frac{\Gamma(1+2x)\Gamma(2y)}{\prod_{\pm}\Gamma(\tfrac12+x+y\pm c)},\qquad
 J_s=\frac{\Gamma(1+2sb_2)}{\Gamma(\tfrac12+sb_2+\msw)}.
 \label{eq:Hkernel}
\end{equation}
The four channel coefficient~\cite{Bonelli:2022ten,Arnaudo:2025kof}
\begin{align}
 \Cin^{(u_r)}={}&e^{(F_{\msw}-F_{a_0})/2}
 \sum_{\eta,s=\pm1}
 \Hc(-a_0,\eta b_1;a_t)\Hc(\eta b_1,s b_2;a_1)J_s\notag\\
 &\quad\times t^{s b_2-\eta b_1}
 e^{(\eta F_{b_1}+s F_{b_2})/2}
 e^{(\msw-1/2-s b_2)\ell_\Lambda}
 \label{eq:four-channel}
\end{align}
simplifies under fusion, because $\Hc(\eta B_0,sb;1)$ vanishes for $\eta=-s$ and equals $1$ and $(2b+1)/(2b)$ for $\eta=s=1$ and $\eta=s=-1$, respectively. With only these two terms surviving (Appendix~\ref{app:deform}), Eq.~\eqref{eq:four-channel} reduces to
\begin{equation}
 \Cin^{(u_r)}=\mathcal N\,\Qc,\qquad
 \Qc=1+X,\qquad
 X=\Ac\,e^{-D}\,t\,e^{2b\ell_\Lambda},
 \label{eq:full-connection}
\end{equation}
\begin{align}
 \Ac={}&4B_0^2\left[\frac{\Gamma(-2B_0)}{\Gamma(2B_0)}\right]^2
 \frac{\Gamma(B_0+\msw)}{\Gamma(1-B_0+\msw)}
 \prod_{s=\pm}\frac{\Gamma(\tfrac12+B_0-a_0+sa_t)}{\Gamma(\tfrac12-B_0-a_0+sa_t)},
 \label{eq:A-explicit}\\
 \mathcal N={}&e^{(F_{\msw}-F_{a_0}+D)/2}\,t^{-1/2}\,e^{(\msw-B_0)\ell_\Lambda}\,
 \frac{\Gamma(1-2a_0)\,\Gamma(2B_0)^2}{\Gamma(B_0+\msw)\prod_{s=\pm}\Gamma(\tfrac12+B_0-a_0+sa_t)}.
 \label{eq:N-explicit}
\end{align}
Away from zeros or poles of $\mathcal N$, the QNM condition reduces to $1+X=0$ (i.e., $\Qc=0$), whereas the normalized amplitude also requires $\mathcal N$. Since $e^{\ell_\Lambda}=tL$ on this continuation, $t\,e^{2b\ell_\Lambda}=e^{2B_0\ell_\Lambda}/L$; an expansion in the small horizon gap must therefore keep $B_0$ unexpanded, because even an analytic correction to $B_0$ shifts the phase through $\log g$.

At fixed nonzero $h$ and $q$, the coupling $t$ tends to zero while $L$ remains finite, and for scalar type modes $|L|$ can exceed the radius of convergence of the double series in $(t,L)$ (see Sec.~\ref{sec:moderate}). We therefore expand in $t$ at finite $L$, writing $F=\sum_{j\ge0}F_j(L)t^j$ and $H_j=L\partial_LF_j$. Equation~\eqref{eq:Fpde} places $S=B_0+H_0$ on the conic
\begin{equation}
 S^2=B_0^2-\msw L+L^2/4,\quad S(0)=B_0,\qquad w=S+L/2,\quad L=(w^2-B_0^2)/(w-\msw).
 \label{eq:S-curve}
\end{equation}
The involution $w\mapsto L-w$ exchanges the two sheets at fixed $L$, and the branch points are $L_\pm=2(\msw\pm\sqrt{\msw^2-B_0^2})$. Integrating from $w=B_0$ gives
\begin{equation}
 Z\equiv e^{-\partial_b F_0}=\frac{(B_0-\msw)(w+B_0)^2}{4B_0^2(w-\msw)},\qquad
 W\equiv e^{-\partial_{\msw}F_0}=\frac{w-\msw}{B_0-\msw}.
 \label{eq:Z-uniform}
\end{equation}
The apparent point residue $C_A$ of $V_r$ (Appendix~\ref{app:dictionary}) selects the physical endpoint on the conic through $u_0-u_t=s_A+1/2=hC_A$, giving
\begin{equation}
 S=hC_A-\frac12+O(t),\qquad w_*=h(C_A+q)-\frac12+O(t).
 \label{eq:w-endpoint}
\end{equation}
For $j\ge1$, writing $R_j=H_j-jF_j$ with $H_j=(w^2-B_0^2)F_j'/(2S)$, the triangular system
\begin{equation}
 (w^2-B_0^2)\frac{dF_j}{dw}=j(2S-1)F_j-\sum_{k=1}^{j-1}\big(R_kR_{j-k}+kF_k\big)-U_t-(j+1)\del{a_t}
 \label{eq:wODE}
\end{equation}
has a unique solution regular at $w=B_0$ for generic exponents (Appendix~\ref{app:transport}). With $\kappa_1=a_0^2-a_t^2+\tfrac14-B_0^2$, the first order coefficient needed in Sec.~\ref{sec:temperature} is
\begin{equation}
 F_1=\kappa_1(\psi_1-1),\qquad
 \psi_1=\frac{1}{2B_0(w-\msw)}\left[\frac{(B_0-\msw)(w+B_0)^2}{2B_0-1}-\frac{(B_0+\msw)(w-B_0)^2}{2B_0+1}\right],
 \label{eq:F1-closed}
\end{equation}
and the finite Laurent recursion of Appendix~\ref{app:deform} shows that all $F_{j\ge1}$ are rational functions on the conic.

A winding $\ell_\Lambda\mapsto\ell_\Lambda+2\pi\ii n$ multiplies $X$ by $e^{4\pi\ii nb}$, and in the unit $z$ basis the coefficient is $\Cin^{(z)}=(-t)^{1/2-a_0-\msw}\Cin^{(u_r)}$; both normalizations match the exact Whittaker intertwiner at $t=0$ (Appendix~\ref{app:exact}). For the reflected parameter $b'=-b-1$, the Gamma reflection recursion yields
\begin{equation}
 \Ac(b)\,\Ac(-b-1)=\frac{16B_0^4}{\msw^2-B_0^2}.
 \label{eq:A-reflection}
\end{equation}
Because the reflected lift shares the same $F_{j\ge1}$ while $F_0$ shifts by $-(2b+1)\log L+c(b)$ (Appendix~\ref{app:transport}), the ratio $X$ obeys
\begin{equation}
 X^{(b)}\big|_{\text{second sheet}}\,X^{(b')}\big|_{\text{first sheet}}=1,\qquad
 \Qc^{(b')}=\frac{\Qc^{(b)}}{\Qc^{(b)}-1}.
 \label{eq:X-inversion}
\end{equation}
The zeros of $\Qc$ therefore coincide on common regular continuations. Locally, the accessory pair is uniquely fixed whenever $S\ne0$ and $2B_0\notin\mathbb Z$; however, satisfying the local prepotential equation does not by itself select the physical sheet (Table~\ref{tab:offpole}), and at finite $t$ branch collisions can still occur away from $L_\pm$ (Sec.~\ref{sec:lifts}).

\subsection{Real frequency absorption}
\label{sec:flux}

The same channel ratio that fixes the QNM condition also governs the interference of waves incident from infinity. To relate it to the absorbed energy, we first fix the relative flux normalization of the two asymptotic radiation solutions. Let $\omega>\mu$ be real, let $\nu\ne0$ be a simple real angular root, and let $q=\ii k$ with $k=\sqrt{\omega^2-\mu^2}>0$. We write $H=R_H$, $F_\infty=R_{\rm out}$ and $\bar F_\infty=R_{\rm in}$. The conserved current $(\Delta/Q_r)\operatorname{Im}(\bar R R')$ equals $-g\rho_+/Q_r(r_+)$ for $H$ at the horizon and $\pm k/\nu^2$ for the unit waves at infinity. Complex conjugation followed by $(\tau,\phi)\mapsto(-\tau,-\phi)$ preserves the Fourier labels and reverses the energy flow, and the accompanying sign change of the principal tensor compensates the conjugation of $\ii\nu$. Outgoing and incoming waves of equal radial amplitude therefore carry energy fluxes of equal magnitude~\cite{Calza:2026}, and the absorbed fraction is
\begin{equation}
 \mathcal P=1-\left|\frac{A_{\rm out}}{A_{\rm in}}\right|^2
 =\frac{\nu^2 g \rho_+}{k Q_r(r_+)|A_{\rm in}|^2}.
 \label{eq:abs-energy}
\end{equation}
A negative $\mathcal P$ corresponds to amplification. For the counterclockwise monodromy $\mathsf M$ around both horizons we assume
\begin{equation}
 \operatorname{tr}\mathsf M=-2\cosh(2\pi\eta),\qquad
 \eta>0,\qquad
 \lambda_\pm=-e^{\mp2\pi\eta}.
 \label{eq:neg-trace}
\end{equation}
At a real base point in the exterior, reversing the contour gives $\bar{\mathsf M}=\mathsf M^{-1}$. We use conjugate eigenvectors $e_+$ and $e_-=\bar e_+$, denote the components of $H$ and $F_\infty$ by $H_\pm$ and $F_\pm$, and define
\begin{equation}
 r_H=\frac{H_+}{H_-},\quad r_F=\frac{F_-}{F_+},\quad
 \mathcal J=r_H r_F,\qquad
 \mathscr A=|r_H|^2,\quad\mathscr B=|r_F|^2 .
 \label{eq:project-ratios}
\end{equation}
Solving $H=A_{\rm out}F_\infty+A_{\rm in}\bar F_\infty$ yields~\cite{Castro:2013}
\begin{align}
 \frac{A_{\rm out}}{A_{\rm in}}&=\frac{r_H\bar F_+-\bar F_-}{F_+-r_H F_-},&
 \mathcal P&=\frac{(1-\mathscr A)(1-\mathscr B)}{|1-\mathcal J|^2}.
 \label{eq:project-power}
\end{align}
With $\alpha=(2\omega^2-\mu^2)/k$, $v=2\rho_+$, $C_j(\eta)=\cosh[\pi(j-\eta)]/\cosh[\pi(j+\eta)]$, we find
\begin{equation}
 \mathscr A=C_{2\omega}(\eta)C_{v-2\omega}(\eta),\qquad
 \mathscr B=e^{-2\pi\eta}C_{\alpha}(\eta).
 \label{eq:exact-moduli}
\end{equation}
To derive the first modulus, note that $\mathsf M\mathsf M_+^{-1}$ is conjugate to the monodromy around the inner horizon, where $\mathsf M_+$ has the eigenvectors $H$ and $\bar H$ with eigenvalues $h_+=e^{2\pi\rho_+}$ and $h_+^{-1}$. With $l=e^{2\pi\eta}$, its trace in the composite eigenbasis gives
\begin{equation}
 2\cosh(2\pi\rho_-)=
 \frac{\mathscr A[l h_++(l h_+)^{-1}]-(h_+/l+l/h_+)}{1-\mathscr A}.
\end{equation}
The first modulus follows with $\rho_+-\rho_-=2\omega$; at $v=0$ it is defined by continuity, which gives $\mathscr A=1$. For the second modulus, the determinant $[\,\cdot\,,\cdot\,]$ of two columns of Eq.~\eqref{eq:system} obeys
\begin{equation}
 \frac{[\mathsf M F_\infty,\bar F_\infty]}{[F_\infty,\bar F_\infty]}
 =\frac{\lambda_+-\mathscr B\lambda_-}{1-\mathscr B}
 =e^{-2\pi\alpha}.
 \label{eq:far-trace}
\end{equation}
To prove the last equality we transport both columns in the numerator clockwise along a half circle to the negative real axis. Since the horizons are the only singular points at finite $r$, the first column arrives there from above and the second from below. In the sector where each column decays, diagonalization to order $1/r$ leaves an integrable $O(r^{-2})$ Volterra remainder up to the boundary of the sector. The recessive exponentials cancel in the determinant, and each of the factors $r^{\pm\ii\alpha}$ contributes $e^{-\pi\alpha}$. It follows that $0<\mathscr B<1$ and that $e_+$ carries positive flux.

\begin{figure}[tb]
\centering
\includegraphics[width=.88\textwidth]{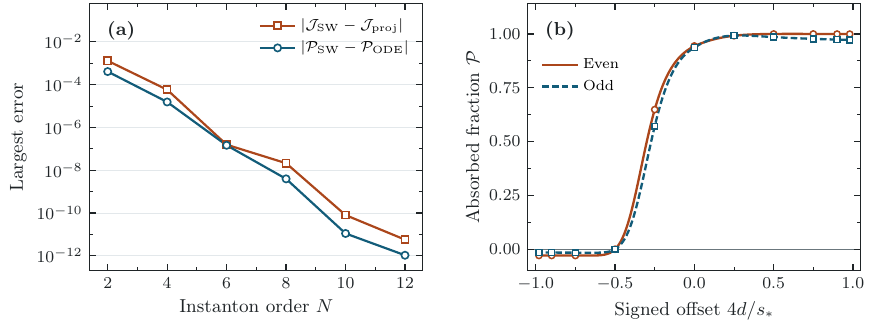}
\caption{(a) Maximum errors of the SW interference ratio $\mathcal J$ (relative to monodromy projection) and absorbed fraction $\mathcal P$ (relative to real axis flux) over six channels at $\chi=0.998$, $M\omega=1/2$, and $M\mu=0.10,0.15,0.20$. (b) Direct absorption compared with the uniform approximation of Sec.~\ref{sec:resolution} at $s_*=10^{-4}$ and $M\mu=0.15$ versus $4(M\omega-1/2)/s_*$.}
\label{fig:scattering}
\end{figure}

For $B_0=\ii\eta$, projecting $H$ onto the two eigenlines splits the determinant $[H,F_\infty]$ into terms proportional to $H_+F_-$ and $-H_-F_+$. The powers $z^{1/2\pm B_0}$ in Eq.~\eqref{eq:four-channel} have the multipliers $\lambda_\pm$, and fusion leaves one term on each eigenline; the term on the $+$ line scales as $t^{\msw-1/2-B_0}$ at fixed $L$ in the $u_r$ basis [Eq.~\eqref{eq:def-leading}]. This assignment is preserved under continuation as long as the eigenlines stay distinct. Hence
\begin{equation}
 X=\Ac e^{-D}t e^{2b\ell_\Lambda},\qquad
 \mathcal J=-X^{-1},\qquad
 \mathcal P=\frac{(1-\mathscr A)(1-\mathscr B)}{|1+X^{-1}|^2},
 \qquad |X|^{-2}=\mathscr A\mathscr B .
 \label{eq:sw-cross}
\end{equation}
The derivatives with respect to the external parameters are common to the two terms and cancel in $X$. Because the modulus constraint fixes only $|X|$, its phase must be evaluated from the connection series. Figure~\ref{fig:scattering}(a) compares Eq.~\eqref{eq:sw-cross} (with $b$ fixed by the $u_0$ Matone relation) against monodromy projection and direct scattering, showing rapid convergence with instanton order (detailed benchmarks are listed in Appendix~\ref{app:scatter-checks}).

\subsection{Spectral and off pole tests}
\label{sec:moderate}

We solve the pole condition together with angular regularity and one accessory relation (Appendix~\ref{app:solvers})
\begin{equation}
 \Qc=0,\qquad \mathcal R_\theta(\omega,\nu)=0,\qquad
 u_0=a_0^2+a_t^2+\tfrac12-b^2+H,
 \label{eq:coupled-root}
\end{equation}
where $\mathcal R_\theta$ is the residual of the regular angular boundary value problem. We use the residual in the $u_t$ relation to check the consistency of the truncated series. For the vector modes in Table~\ref{tab:modes}, diagonal Pad\'e summation along $(\lambda t,\lambda L)$ through total degree $K=64$ leaves $u_t$ residuals below $10^{-13}$. For the scalar type modes $|L|=13.6$--$18.0$ exceeds $\min |L_\pm|\simeq1.43$; there we evaluate the Laurent recursion at the endpoint on the conic and apply diagonal Pad\'e summation in $t$ through $N_t=28$.

\begin{table}[tb]
\centering
\small
\renewcommand{\arraystretch}{1.14}
\setlength{\tabcolsep}{12pt}
\begin{tabular}{@{}lcrlc@{}}
\toprule
Polarization & $n$ & \multicolumn{1}{c}{$\operatorname{Re}(M\omega_n)$} & \multicolumn{1}{c}{$\operatorname{Im}(M\omega_n)$} & $|M\Delta\omega_n|$\\
\midrule
Even & $0$ & $0.2904407378$ & $-0.08907952881$ & $4.40\times10^{-15}$\\
 & $1$ & $0.2718400440$ & $-0.2754798846$ & $3.62\times10^{-17}$\\
\addlinespace[3pt]
Odd & $0$ & $0.2982864971$ & $-0.08539541982$ & $2.44\times10^{-15}$\\
 & $1$ & $0.2736735986$ & $-0.2690751275$ & $2.14\times10^{-16}$\\
\addlinespace[3pt]
Scalar type & $0$ & $0.3542429911$ & $-0.09022823446$ & $1.78\times10^{-14}$\\
 & $1$ & $0.3275874380$ & $-0.2832022716$ & $2.23\times10^{-19}$\\
\bottomrule
\end{tabular}
\caption{Fundamental and first overtone at $\chi=0.5$, $M\mu=0.1$, $\ell=\mphi=1$. All frequencies reproduce the six digits of Ref.~\cite{Percival:2020skc}, with $\Delta\omega=\omega_{\rm SW}-\omega_{\rm ODE}$.}
\label{tab:modes}
\end{table}

\begin{table}[tb]
\centering
\small
\renewcommand{\arraystretch}{1.14}
\setlength{\tabcolsep}{11pt}
\begin{tabular}{@{}lclll@{}}
\toprule
\multicolumn{5}{@{}l}{\emph{Scalar type branch}}\\
\addlinespace[2pt]
$L$ path & $N_t$ & \multicolumn{1}{c}{$|\delta u_0|$} & \multicolumn{1}{c}{$|\mathcal E|$} & \multicolumn{1}{c@{}}{$\varepsilon_C$}\\
\midrule
Bent & 16 & $6.40\times10^{-8}$ & $7.83\times10^{-8}$ & $1.64\times10^{-6}$\\
Bent & 20 & $5.35\times10^{-9}$ & $1.41\times10^{-8}$ & $4.79\times10^{-8}$\\
Straight & 16 & $1.48\times10^{1}$ & $7.46\times10^{-8}$ & $5.13\times10^{2}$\\
\midrule
\multicolumn{5}{@{}l}{\emph{Vector branches ($K=64$)}}\\
\addlinespace[2pt]
$M\omega$ & \multicolumn{2}{c}{Even $\varepsilon_C$} & \multicolumn{2}{c@{}}{Odd $\varepsilon_C$}\\
\midrule
$0.32-0.05\,\ii$ & \multicolumn{2}{c}{$1.80\times10^{-8}$} & \multicolumn{2}{c@{}}{$2.70\times10^{-9\phantom{0}}$}\\
$0.28$ & \multicolumn{2}{c}{$8.08\times10^{-9}$} & \multicolumn{2}{c@{}}{$5.44\times10^{-12}$}\\
\bottomrule
\end{tabular}
\caption{Off pole errors $\varepsilon_C=|C_{\rm in,SW}^{(u_r)}/C_{\rm in,ODE}^{(u_r)}-1|$ at the parameters of Table~\ref{tab:modes}. At scalar type $M\omega=0.35524298942-0.0902282334\,\ii$, $\delta u_0=u_0^{\rm SW}-u_0^{\rm rad}$ and $\mathcal E$ is the residual of Eq.~\eqref{eq:Fpde}.}
\label{tab:offpole}
\end{table}

Table~\ref{tab:offpole} tests the full amplitude $\mathcal N\Qc$ away from the poles, including the factor $F_{\msw}-F_{a_0}$ at fixed $(b,t,L)$, which pole locations alone cannot verify. For the scalar type mode at a fixed lift, both contours in $L$ satisfy the local equation to similar accuracy, yet only the contour passing around the lower branch point reproduces the accessory parameter and the incident wave. Reflecting $b$ restores the amplitude on the straight path to a relative error of $1.7\times10^{-6}$ at $N_t=16$; independent projection checks of $\mathcal N$ and $\mathcal N X$ are given in Appendix~\ref{app:solvers}.

\section{Near extremal poles and lifetime reversals}
\label{sec:near-extremal}

At $\chi=0.5$ the odd vector fundamental of the corotating dipole outlives its even vector partner (Table~\ref{tab:modes}). As the spin increases, their lifetimes first cross near $\chi=0.9962$ ($M\mu=0.1$) and $\chi=0.9961$ ($M\mu=0.2$). By the thin disk reference spin $\chi=0.998$~\cite{Thorne:1974ve}, the damping contrast $D_\Gamma=(\Gamma_{\rm e}-\Gamma_{\rm o})/\bar\Gamma$, with $\bar\Gamma=(\Gamma_{\rm e}+\Gamma_{\rm o})/2$, reaches $-0.23\%$ and $-0.89\%$, respectively. The ordering reverses infinitely often near extremality. The first crossing is sensitive to finite temperature corrections, and its location as $\mu\to0$ follows from the fixed spin response in Sec.~\ref{sec:antisymmetry}.

\subsection{Matching at fixed scaled frequency}
\label{sec:extremal-eq}

With $M=1$, let $T_H=g/(8\pi r_+)$ and $\Omega_H=a/(2r_+)$. At a fixed scaled frequency $\vp=(\omega-\mphi\Omega_H)/(2\pi T_H)$ the horizon exponents are $a_0=\ii\vp/2$ and $a_t=a_0-2\ii\omega$. As $g\to0$ the frequency tends to $\mphi/2$ and the angular root to its extremal value $\nu_0$. For $\mu<\mphi/2$,
\begin{equation}
 q\to q_0=\ii\sqrt{\mphi^2/4-x},\qquad
 \msw\to\tfrac12-\ii m',\qquad m'=(\mphi^2-2x)/(2|q_0|).
 \label{eq:extremal-q}
\end{equation}
At extremality $K_r=\mphi(r^2-1)/2$, and substituting $R\sim(r-1)^{-1/2\pm\ii\delta}$ into Eq.~\eqref{eq:radial} gives the throat indices~\cite{Bardeen:1999px}
\begin{equation}
 \delta^2=\mphi^2-\tfrac14+\lambda_0-(1+\nu_0^2)x/\nu_0^2,\qquad
 \lambda_0=\mphi(1-\nu_0^2)/(2\nu_0),\qquad w_0=\tfrac12-\lambda_0 .
 \label{eq:delta-SM}
\end{equation}
For the transverse dipole ($\mphi=1$) the two Maxwell roots, $-0.564926$ and $1.770143$, are related by $\nu_0\mapsto-1/\nu_0$, which leaves $\lambda_0$ invariant, and we recover $\delta_M^2=3/2-{}_{-1}A_{11}=0.1473915538$~\cite{Hod:2008zz,Yang:2012pj,Yang:2013uba}. Differentiating the regular angular problem with respect to $x$ (Appendix~\ref{app:angular-identity}) gives
\begin{equation}
 \delta_{\rm e,o}^2=\delta_M^2\pm1.34719\,x+O(x^2),\qquad
 \Delta_\delta=\partial_x(\delta_{\rm e}-\delta_{\rm o})|_0\simeq3.50908 .
 \label{eq:delta-split}
\end{equation}
The odd index reaches zero near $\mu\simeq0.331$; on the oscillatory branches we take $\delta>0$. For $\delta^2<0$ the relative throat factor becomes a real power of $g$, and the logarithmic phase mechanism is absent.

For $B_*=\ii\delta$ let $\zeta(v)=\tfrac12-\ii(v-\mphi+\delta)$, $f_\delta(\zeta)\equiv\Gamma(\zeta+2\ii\delta)/\Gamma(\zeta)$, and
$U_j=\Gamma(2B_*)\Gamma(\tfrac12-\ii j-B_*)/[\Gamma(-2B_*)\Gamma(\tfrac12-\ii j+B_*)]$.
In this limit the SW coupling $t=-g/h$ vanishes while $L$ tends to the finite value $L_0=\lim 2qh$, and Eq.~\eqref{eq:matone} gives $B_0^2\to-\delta^2$. At the endpoint $w_0=\lim[h(C_A+q)-1/2]$ we have $e^{-D}=Z[1+O(t)]$, with $Z/L=(B_0-\msw)(w+B_0)/[4B_0^2(w-B_0)]$ by Eq.~\eqref{eq:Z-uniform}. Substituting into Eq.~\eqref{eq:full-connection} yields
\begin{equation}
 \frac{\Gamma(\zeta(\vp))}{\Gamma(\zeta(\vp)+2B_*)}
 =\Rc(B_*)e^{\pi\delta}(2|q_0|g)^{2B_*}[1+o(1)],\qquad
 \Rc(B_*)=\frac{w_0+B_*}{(w_0-B_*)U_{\mphi}U_{m'}} .
 \label{eq:master-B0}
\end{equation}
The same equation follows from direct matching in the Euler basis $(r-r_+)^{-1/2\pm\ii\delta}$, which also provides the separate near and far region reflection ratios needed for real frequency scattering in Sec.~\ref{sec:scattering-law}. The ingoing hypergeometric solution, normalized in $u_r=(r-r_+)/g$, has coefficients $g^{1/2\mp B_*}c_\pm$ with
\[
 c_\pm=\frac{\Gamma(1-\ii\vp)\Gamma(\pm 2B_*)}
 {\Gamma(\tfrac12-\ii\mphi\pm B_*)\Gamma(\tfrac12+\ii(\mphi-\vp)\pm B_*)}.
\]
Their ratio, and the opposite ratio for the outgoing Whittaker solution~\eqref{eq:Kexact}, give
\begin{equation}
 r_H^{(0)}=g^{-2B_*}U_{\mphi}/f_\delta(\zeta(\vp)),\quad
 r_F^{(0)}=(2|q_0|)^{-2B_*}e^{-\pi\delta}U_{m'}(w_0-B_*)/(w_0+B_*).
 \label{eq:individual-r}
\end{equation}
The real exponential $e^{-\pi\delta}$ is fixed by continuing the outgoing wave through the upper half plane. Setting the product $r_H^{(0)}r_F^{(0)}$ to unity gives the leading mode equation
\begin{equation}
 f_\delta(\zeta)=s_\delta(g),\qquad
 s_\delta(g)=\frac{(2|q_0|g)^{-2\ii\delta}}{\Rc(B_*)e^{\pi\delta}},\qquad
 \varrho_s=|s_\delta| .
 \label{eq:nonlinear-inverse}
\end{equation}

\subsection{Analytic inverse and reversals}
\label{sec:reversals}

In Eq.~\eqref{eq:nonlinear-inverse}, each polarization acquires a logarithmic throat phase $2\delta_p|\ln g|$ from the near horizon factor $g^{-2\ii\delta_p}$. The mass induced splitting $\delta_{\rm e}-\delta_{\rm o}=O((M\mu)^2)$ thus produces an order unity phase difference once $(M\mu)^2|\ln g|\sim1$. The two damping profiles oscillate at slightly different frequencies in $\ln g$, leading to infinitely many reversals as $g\to0$.

For $0<\delta\le1/2$ and $\mphi,m'\ge1$, Rouch\'e's theorem gives a unique simple root $Z_{\delta,n}(s)$ of $f_\delta(\zeta)=s$ in a rectangle around $-n$. This root is holomorphic in $s$ on a neighborhood of the closed disk $|s|\le\varrho_s$ (Appendix~\ref{app:matching-bound}). For the fundamental mode ($n=0$) we write $Z_\delta(s)\equiv Z_{\delta,0}(s)=s/\Gamma(2\ii\delta)+O(s^2)$. The matching error is uniform in phase and mass, so these fundamental roots persist in the full radial problem.

Let $u=-\ln g$ and $\theta_p=\arg s_{\delta_p}=2\delta_p u+\phi_p(x)$, with continuous phases satisfying $\phi_p(0)=\phi_M$. The fundamental rates obey
\begin{equation}
 \gamma_p=\frac{\Gamma_p}{2\pi T_H}=-\operatorname{Im}\vp_p=G_p(\theta_p;x)+o(1),\quad
 G_p(\theta;x)=\tfrac12-\operatorname{Re}Z_{\delta_p}(\varrho_{s,p}e^{\ii\theta}) .
 \label{eq:profile}
\end{equation}
Each profile has mean $1/2$, since $Z_{\delta_p}$ is analytic in the disk and vanishes at its center, and limiting period $\pi/\delta_p$ in $u$ (asymptotically $2\pi/\delta_p$ in $-\ln\epsilon$, since $g=2\sqrt{\epsilon(2-\epsilon)}$). For distinct indices, the smaller fundamental frequency $2\min\delta_p$ enters only one of the two series with a nonzero coefficient, making the leading difference of rates a nonconstant almost periodic function of zero mean. Both signs therefore recur with finite margins even for commensurate periods, and continuity together with the uniform error bound implies infinitely many reversals as $g\to0$ at each such mass.

When $x\to0^+$ and $\chi\to1^-$ are taken together with bounded $\lambda=\Delta_\delta x u$, the two rates approach $G(2\delta_M u+\phi_M\pm\lambda)$ with errors $O(x+x^2u+g L_g)$, where $G(\theta)=G_p(\theta;0)$ and $L_g=1+|\ln g|$ (Appendix~\ref{app:matching-bound}). At any sufficiently small fixed $x>0$, the phase difference passes through any prescribed value modulo $2\pi$ at arbitrarily large $u$. A shift of at most $\pi/(2\delta_{\rm o})$ then aligns the odd phase with its target while leaving the even phase within $\pi|\delta_{\rm e}-\delta_{\rm o}|/\delta_{\rm o}=O(x)$ of its own. Thus every phase pair is accessible in the joint limit.

As shown in Appendix~\ref{app:matching-bound}, $G(\theta)$ has exactly two simple extrema per period, $G_{\min}\simeq0.4685$ and $G_{\max}\simeq0.5325$. By monotonicity of $D_\Gamma=2(\gamma_{\rm e}-\gamma_{\rm o})/(\gamma_{\rm e}+\gamma_{\rm o})$ in each rate, this yields $\lim_{x\to0^+}\limsup_{\chi\to1^-}D_\Gamma=-\lim_{x\to0^+}\liminf_{\chi\to1^-}D_\Gamma\simeq0.127809$. In the opposite order of limits the contrast vanishes because the Maxwell modes are degenerate. Whereas the dominant $\ell=\mphi=2$ gravitational zero damped mode has $\delta\simeq2.05$ and an exponentially tiny modulation $e^{-2\pi\delta}\simeq3\times10^{-6}$~\cite{Yang:2013uba}, the dipole Proca index $\delta_M\simeq0.384$ lifts the modulation to the percent level, allowing the lifetime contrast to reach $\pm12.8\%$.

\subsection{Finite temperature correction and crossing spins}
\label{sec:temperature}

The leading extremal equation accounts for the infinite sequence of reversals, yet it severely misplaces the first crossing. Because the regular quiver coupling $t=-8\pi r_+T_H/h$ scales linearly with the Hawking temperature, the small $t$ expansion acts as a finite temperature series (see also Ref.~\cite{ArnaudoWithers2024}). On a regular analytic lift we write $\Qc=1+X$ with
\begin{equation}
 X=K(g,\vp)g^{2B_0(g,\vp)},\qquad
 K=\frac{\Ac}{L}\exp[-D+2B_0(\log(2q)-\ii\pi)] .
 \label{eq:regularK}
\end{equation}
The power $g^{2B_0}$ is the only nonanalytic factor; keeping $B_0(g,\vp)$ unexpanded in $g^{2B_0}$ automatically resums all $T_H\ln T_H$ terms. A dot denotes the total derivative with respect to $g$ at $g=0$ and fixed $\vp$, including the angular response. Equation~\eqref{eq:matone} gives
$2B_*\dot B_0=\partial_g(a_0^2+a_t^2-u_t)|_0-F_1(L_0)/h_0$, with $h_0=\lim h$, while $e^{-D}=Z[1-t\partial_bF_1+O(t^2)]$. Expanding $\log X$ about the leading root $\vp_*(g)$, with $\zeta_*=\zeta(\vp_*)$, gives
\begin{equation}
 \vp=\vp_*-g\frac{\dot K/K(0,\vp_*)+2\dot B_0\ln g}
 {-\ii[\psi(\zeta_*+2B_*)-\psi(\zeta_*)]}+O(g^2 L_g^2).
 \label{eq:first-displacement}
\end{equation}
The denominator is $\partial_\vp\log X$ at leading order, whose inverse is bounded because the roots are uniformly simple, and $\psi$ denotes the digamma function. Truncating the analytic series after $t^N$ ($N\ge1$) leaves a scaled pole error $O(g^{N+1}L_g)$, with the logarithm arising from the error in $B_0$ multiplying $\ln g$.

We locate the first crossings by solving $X=-1$ with $B_0$ kept unexpanded and with diagonal Pad\'e sums of $H$, $P$, and $D-\partial_bF_0$, varying $\ln\epsilon$ jointly with both complex mode frequencies to enforce $\Gamma_{\rm e}=\Gamma_{\rm o}$. For $\mu=0.15$, the fourth order result for the second crossing, $\epsilon\simeq2.00926573\times10^{-8}$, agrees with radial integration to the precision shown. The first crossing occurs at a much larger horizon gap, where higher order finite spin corrections to the pole condition become important.

Equation~\eqref{eq:first-displacement} linearizes the pole displacement in $g$. For Table~\ref{tab:signs} we truncate the connection series in $t$ and solve the nonlinear mode equations with the full finite spin radial map. At $\chi=0.998$, the $N=1$ partial sum gives the wrong sign for the damping contrast. Both the second order Taylor series and the $[1/1]$ Pad\'e approximant recover the correct sign. Closer to the crossing, at $\chi=0.997$, both second order approximations give the wrong sign for all three masses, whereas $[3/3]$ agrees with radial integration ($D_\Gamma=-0.204\%$ at $M\mu=0.15$).

\begin{table}[!htbp]
\centering
\small
\renewcommand{\arraystretch}{1.14}
\setlength{\tabcolsep}{9pt}
\begin{tabular}{@{}crrrrrr@{}}
\toprule
 & & \multicolumn{2}{c}{Partial sums} & \multicolumn{2}{c}{Diagonal Pad\'e} & \\
\cmidrule(lr){3-4}\cmidrule(lr){5-6}
$M\mu$ & \multicolumn{1}{c}{Leading} & \multicolumn{1}{c}{$N=1$} & \multicolumn{1}{c}{$N=2$} & \multicolumn{1}{c}{$[1/1]$} & \multicolumn{1}{c}{$[3/3]$} & \multicolumn{1}{c@{}}{Radial}\\
\midrule
$0.10$ & $+0.24253$ & $+0.16858$ & $-0.10337$ & $-0.14462$ & $-0.22967$ & $-0.22966$\\
$0.15$ & $+0.54649$ & $+0.36313$ & $-0.23088$ & $-0.32100$ & $-0.51090$ & $-0.51090$\\
$0.20$ & $+1.01816$ & $+0.65086$ & $-0.38184$ & $-0.53907$ & $-0.88884$ & $-0.88895$\\
\bottomrule
\end{tabular}
\caption{Signed $D_\Gamma$ in percent at $a/M=0.998$. Leading denotes the full nonlinear inverse of Eq.~\eqref{eq:master-B0}. The two $N$ columns are plain partial sums in $t$. Brackets $[m/m]$ denote diagonal Pad\'e approximants of numerator and denominator degree $m$.}
\label{tab:signs}
\end{table}

At SW order $N$, let $\epsilon_N$ denote the spin deficit at the first zero of $D_{\Gamma,N}$ as the spin increases. Evaluating Eq.~\eqref{eq:sw-cross} at this spin to the same order gives the carrier contrast $C_N=\Delta P_N(\epsilon_N)$ at $M\omega_c=1/2$, where $\Delta P$ is the even channel absorbed fraction minus the odd channel fraction. Radial integration independently gives $\epsilon_*$ and $C_*=\Delta P_{\rm rad}(\epsilon_*)$ (Table~\ref{tab:joint}).

\begin{table}[!htbp]
\centering
\small
\renewcommand{\arraystretch}{1.14}
\setlength{\tabcolsep}{13pt}
\begin{tabular}{@{}llll@{}}
\toprule
Approximation & \multicolumn{1}{c}{$\epsilon_N$} & \multicolumn{1}{c}{$C_N$} & \multicolumn{1}{c@{}}{$|C_N/C_*-1|$}\\
\midrule
Leading & $0.00097759849$ & $0.026826124$ & $1.09$\\
\addlinespace[3pt]
$[2/2]$ & $0.00379377844$ & $0.0130162012$ & $1.41\times10^{-2}$\\
$[3/3]$ & $0.00389615974$ & $0.0128243192$ & $8.64\times10^{-4}$\\
$[4/4]$ & $0.00389183365$ & $0.0128321212$ & $2.56\times10^{-4}$\\
$[5/5]$ & $0.00388996392$ & $0.01283527234$ & $1.05\times10^{-5}$\\
$[6/6]$ & $0.00388989295$ & $0.01283539297$ & $1.11\times10^{-6}$\\
$[7/7]$ & $0.00388988484$ & $0.01283540673$ & $3.62\times10^{-8}$\\
\midrule
Radial & $0.00388988456611$ & $0.01283540719395$ & \multicolumn{1}{c@{}}{---}\\
\bottomrule
\end{tabular}
\caption{Joint prediction at $M\mu=0.15$. Each row predicts a crossing spin and evaluates the carrier absorption contrast at that spin. Leading matching uses the limiting carrier detuning $v=1$; the SW rows use $[N/2\,/\,N/2]$ and the finite spin carrier.}
\label{tab:joint}
\end{table}

At $M\mu=0.15$, the first crossing occurs at $\epsilon_*\simeq0.00389$, where $x|\ln g|\simeq0.039$ and the common scaled damping rate is $\gamma\simeq0.526$. The two throat phases have accumulated little relative drift at this point. Finite spin corrections therefore control the location of the crossing and its carrier contrast of about $1.28$ percentage points. At both leading and high orders, most of the error in the contrast comes from the shift in the predicted crossing spin (Appendix~\ref{app:solvers}).

\section{Polarization resolved absorption and frequency resolution}
\label{sec:scattering-law}

\subsection{Equal lifetimes with different absorbed powers}
\label{sec:power-transfer}

At fixed real scaled frequency $v$, the angular eigenvalue $\nu(\omega)$ approaches its complex pole value in the extremal limit, though the two differ at finite spin. Throughout this section we write $f(v)=f_\delta(\zeta(v))$ for real scaled frequency $v$ and use $A=C_1(\delta)C_{v-1}(\delta)$ and $B=e^{-2\pi\delta}C_{m'}(\delta)$, the squared moduli of the amplitudes in Eq.~\eqref{eq:individual-r}, whose product satisfies $AB\le C_1 C_{m'}<1$. The exterior phase is eliminated by replacing $s_\delta$ in $r_H^{(0)}r_F^{(0)}=s_\delta/f(v)$ with its value at the pole. Equation~\eqref{eq:project-power} and Appendix~\ref{app:matching-bound} then give, uniformly for bounded $v$ near the Maxwell point,
\begin{equation}
 \mathcal P_p(v)=\frac{(1-A)(1-B)}{|1-f(\vp_p)/f(v)|^2}+O(gL_g).
 \label{eq:pole-to-power}
\end{equation}
The ratio of Gamma functions retains the interference of the two throat waves~\cite{Bredberg:2009,Hartman:2009}. Even when the two poles have the same imaginary part, their real parts can differ. At a common incident frequency, the returning waves can therefore differ in phase and the two channels can absorb different fractions of the incident energy.

With $v_c=1+2\epsilon/g$ the scaled frequency of the carrier $\omega_c=1/2$, let $\Delta P=\mathcal P_{\rm e}(v_c)-\mathcal P_{\rm o}(v_c)$, and let $P_v(\alpha)$ be the Maxwell limit of Eq.~\eqref{eq:pole-to-power} with $f(\vp_p)$ replaced by $\rho e^{\ii\alpha}$, where $\rho=\varrho_s|_{x=0}\simeq0.027382$. Allowing the two phases to vary independently, the extrema $(1-A)(1-B)/(1\mp\sqrt{AB})^2$ of the carrier power give a maximum absolute contrast $|\Delta P|$ of $0.098842$.

Equal damping imposes one real constraint on the two phases. At fixed mass, successive crossings can sample different phase pairs. At $M\mu=0.15$, for instance, the first two crossings of Sec.~\ref{sec:temperature} yield carrier contrasts $\Delta P\simeq0.01284$ and $0.07615$; at $M\mu=0.05$, crossings near $-\log_{10}\epsilon\simeq157.16$ and $160.71$ give $+6.15$ and $-5.02$ percentage points. Conversely, equal carrier absorption does not imply equal lifetimes: at $\epsilon\simeq9.41\times10^{-10}$ ($M\mu=0.15$), the two carrier powers coincide while $D_\Gamma\simeq+7.68\%$.

To construct sequences with a nonzero limiting contrast, we seek crossings at which both scaled damping rates equal $1/2$ ($\Gamma_p=\pi T_H$). In the limiting Maxwell profile this requires $Z_{\delta_M}(\rho e^{\ii\alpha})=\ii y$ with real $y$, yielding
\begin{equation}
 |f_{\delta_M}(\ii y)|^2=
 \frac{y\sinh(\pi y)}{(y+2\delta_M)\sinh[\pi(y+2\delta_M)]}=\rho^2,\qquad
 \alpha_\pm=\arg f_{\delta_M}(\ii y_\pm).
 \label{eq:two-targets}
\end{equation}
For $|y|<0.04$ the ratio decreases to zero and then increases, because $1/y+\pi\coth(\pi y)$ is monotonic for $y>0$. The two roots, $y_+\simeq0.03435$ and $y_-\simeq-0.02975$, are transverse, and the slopes $G'(\alpha_\pm)$ at $\alpha_+\simeq-0.28457$ and $\alpha_-\simeq2.82624$ are nonzero and of opposite sign. Choosing either ordering $(\alpha_{\rm e},\alpha_{\rm o})$ of $(\alpha_+,\alpha_-)$ and a fixed integer $k$ such that
\begin{equation}
 \lambda_*=(\alpha_{\rm e}-\alpha_{\rm o}+2\pi k)/2>0,\qquad
 u_j^*=\frac{\alpha_{\rm e}+\alpha_{\rm o}+2\pi(2j+k)-2\phi_M}{4\delta_M},
\end{equation}
we write $\Delta u=u-u_j^*$, $l=\lambda-\lambda_*$, and $x=\lambda/(\Delta_\delta u)$. On a small disk around the origin, $\gamma_p-1/2$ equals $G(\alpha_p+2\delta_M\Delta u\pm l)-1/2$ up to $O(x+x^2u+gL_g)=O(j^{-1})$. Because the limiting Jacobian determinant $-4\delta_M G'(\alpha_{\rm e})G'(\alpha_{\rm o})$ is nonzero, the linear term dominates all errors on a circle of radius $R/j$ for sufficiently large $R$, preserving winding number $\pm1$ and guaranteeing a nearby zero of the exact map for every sufficiently large $j$. Thus $u=u_j^*+O(j^{-1})$, $x=\lambda_*/(\Delta_\delta u_j^*)+O(j^{-2})$, and
\begin{equation}
 \Gamma_{\rm e}=\Gamma_{\rm o}=\pi T_H,\qquad
 \Delta P\to\pm[P_1(\alpha_+)-P_1(\alpha_-)]=\pm0.0559634 .
 \label{eq:exact-ties}
\end{equation}
The powers approach their limits with errors $O(j^{-1})$ while the real parts of the two poles approach the distinct scaled values $1-\delta_M-y_\pm$, as verified against full radial integration in Table~\ref{tab:half}.

\begin{table}[t]
\centering
\small
\renewcommand{\arraystretch}{1.14}
\setlength{\tabcolsep}{10pt}
\begin{tabular}{@{}crrrrrr@{}}
\toprule
$(\alpha_{\rm e},\alpha_{\rm o})$ & \multicolumn{1}{c}{$j$} & \multicolumn{1}{c}{$M\mu$} & \multicolumn{1}{c}{$-\log_{10}\epsilon$} & \multicolumn{1}{c}{$\operatorname{Re}\vp_{\rm e}$} & \multicolumn{1}{c}{$\operatorname{Re}\vp_{\rm o}$} & \multicolumn{1}{c@{}}{$100\Delta P$}\\
\midrule
$(\alpha_+,\alpha_-)$ & $2$ & $0.143133$ & $22.281$ & $0.556702$ & $0.688909$ & $+10.793$\\
 & $6$ & $0.091103$ & $50.598$ & $0.570603$ & $0.662687$ & $+7.553$\\
 & $16$ & $0.057621$ & $121.624$ & $0.577095$ & $0.652487$ & $+6.361$\\
 & $30$ & $0.042466$ & $221.116$ & $0.579182$ & $0.649434$ & $+6.009$\\
\addlinespace[4pt]
$(\alpha_-,\alpha_+)$ & $2$ & $0.156523$ & $18.759$ & $0.606664$ & $0.618122$ & $-1.065$\\
 & $6$ & $0.093768$ & $47.048$ & $0.629783$ & $0.594520$ & $-3.769$\\
 & $16$ & $0.057930$ & $118.071$ & $0.639388$ & $0.586580$ & $-4.861$\\
 & $30$ & $0.042397$ & $217.562$ & $0.642329$ & $0.584325$ & $-5.196$\\
\bottomrule
\end{tabular}
\caption{Simultaneous $\gamma_p=1/2$ ($\Gamma_p=\pi T_H$) dipole modes from full radial integration, with $100\Delta P$ in percentage points. All tabulated modes satisfy $|\gamma_p-1/2|<10^{-14}$ under multiprecision refinement.}
\label{tab:half}
\end{table}

Along the sequences in Eq.~\eqref{eq:exact-ties}, a flat spectrum of full width $2\pi T_H$ centered on $\omega_c$ gives limiting absorbed fractions $\int_{1/2}^{3/2}P_v(\alpha_\pm)\,dv$ and hence a contrast of $\pm0.06418$. At finite spin the integration window is $[v_c-1/2,v_c+1/2]$, which yields $0.02257$ and $0.09645$ at the first two crossings for $M\mu=0.15$.

\subsection{A uniform bandwidth bound}
\label{sec:resolution}

We now determine how narrow a bounded incident spectrum must be for the absorption contrast to survive as $\mu\to0$. In this subsection and the next, $d=\omega-1/2$ denotes the physical detuning in units $M=1$, and we compare equal incident spectra in the two parity channels with each channel's angular root followed across the band. Integrated over time, the absorbed fraction is $\overline P_p=\int w(d)\mathcal P_p(\omega)\,dd$ for a normalized spectral density $w$. For small $x$, $g>0$, and $|d|$ we prove
\begin{equation}
 s_*=g+4|d|,\qquad
 |\mathcal P_{\rm e}-\mathcal P_{\rm o}|\le Cx(1+|\ln s_*|),\qquad
 |\overline P_{\rm e}-\overline P_{\rm o}|\le C'x[1+|\ln(g+4W)|] .
 \label{eq:log-cutoff}
\end{equation}
The second bound assumes that $w$ is supported on $|d|\le W$ with $0\le w\le C_w/W$, and follows from the first with $s_*\ge(|d|/W)(g+4W)$ and $\int_0^1|\ln t|dt=1$. A difference that stays bounded away from zero as $x\to0$ therefore requires $g=O(e^{-c/x})$ and $W=O(e^{-c/x})$ for some $c>0$.

At $x=0$ Maxwell duality exchanges the two angular parities~\cite{FrolovKrtous:2019Duality}. With $c=-a(\mphi-a\omega)$, the map $(Y_1,Y_2)\mapsto(Y_2,-c^2Y_1)$ takes solutions of Eq.~\eqref{eq:system} with separation constant $\nu$ to solutions with $\omega/(c\nu)$. By continuity it preserves the ingoing line at the horizon, including at the superradiant threshold, and since $Y_2/Y_1\to\pm q/\nu^2$ at infinity it multiplies the moduli of the outgoing and incoming waves by the same factor. The two absorbed fractions therefore coincide at $x=0$, leaving a uniform bound on their $x$ derivatives to be established, including for unbounded $|v|$.

To bound the $x$ derivative uniformly in $\beta_s=g/s_*$ and $\varsigma=\operatorname{sgn}d$, we match across the inner region $y=(r-r_+)/s_*$ and the logarithmic overlap $Ys_*\le r-r_+\le\eta_0$ (Appendix~\ref{app:matching-bound}). Rescaling the inner coordinate by $s_*$ keeps the near horizon solution and its $x$ derivative uniformly bounded down to $\beta_s=0$ (including across $v=0$), while differentiating the Euler propagator across the overlap of logarithmic length introduces at most a factor $O(1+|\ln s_*|)$.

Because the denominator of $\mathcal P_p$ contains $|A_{\rm in}|^2$, we also verify that the rescaled incoming amplitude remains uniformly bounded away from zero. Rescaling Eq.~\eqref{eq:individual-r} at fixed $\beta_s>0$ with $v_0=1+\varsigma(1-\beta_s)/\beta_s$ yields the limiting data
\begin{equation}
 I_\delta=\frac{\beta_s^{-2\ii\delta}}{f(v_0)},\qquad
 \mathcal J_0=s_\delta(s_*) I_\delta,\qquad
 A=C_1(\delta)|I_\delta|^2,\qquad B=e^{-2\pi\delta}C_{m'}(\delta),
 \label{eq:uniform-J}
\end{equation}
where $s_\delta(s_*)$ denotes the expression in Eq.~\eqref{eq:nonlinear-inverse} with $g$ replaced by $s_*$, and $I_\delta(0,\varsigma)=e^{-\varsigma\pi\delta}$ matches the inner limit continuously. Removing the common $s_*^{1/2}$ normalization keeps the matched columns invertible and bounded away from zero uniformly in $\beta_s$ (Appendix~\ref{app:matching-bound}), and $|\mathcal J_0|^2\le C_1 C_{m'}<1$ keeps both $|1-\mathcal J|^2$ and the rescaled incoming amplitude away from zero even across the superradiant threshold $v=0$. The $O(1+|\ln s_*|)$ derivative bound therefore passes directly to $\mathcal P_p$, and integrating in $x$ from the degenerate Maxwell point proves Eq.~\eqref{eq:log-cutoff}. Figure~\ref{fig:scattering}(b) illustrates that the uniform approximation built from Eq.~\eqref{eq:uniform-J} tracks direct real axis scattering smoothly across the superradiant threshold near $4d/s_*=-0.5$.

\subsection{Flat spectra wider than the thermal scale}

\begin{figure}[!htbp]
\centering
\includegraphics[width=.83\linewidth]{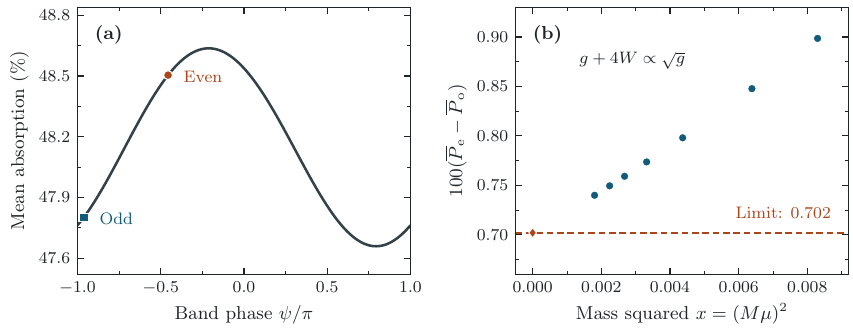}
\caption{Flat spectra with $g/W\to0$. (a) Limiting signed absorbed fraction~\eqref{eq:wide-flat} with the phases of Eq.~\eqref{eq:sqrt-band} highlighted. (b) Direct integrations at equal lifetimes for $j=6,8,12,16,20,24,30$. The diamond marks the analytic limit for the widths~\eqref{eq:band-choice}.}
\label{fig:wide}
\end{figure}

Equation~\eqref{eq:log-cutoff} requires the bandwidth to be exponentially small in $1/x$ rather than smaller than the thermal scale $T_H\sim g$. To show that this scaling is sharp and that a finite contrast survives even for bands much wider than $T_H$, we now take $w=1/(2W)$ on $|d|\le W$ and let $x,g,W\to0^+$ with $g/W\to0$. Let $h_W=g+4W$, $\psi_p=2\delta_p(x)\ln(1/h_W)+\phi_p(x)$, $C=C_1(\delta_M)$, $B_M=C e^{-2\pi\delta_M}$ and
\[
 A_\varsigma=C e^{-2\varsigma\pi\delta_M},\qquad
 q_\varsigma=\sqrt{A_\varsigma B_M},\qquad
 k_\varsigma=\frac{(1-A_\varsigma)(1-B_M)}{1-q_\varsigma^2}.
\]
For $d=\varsigma W\tau$ with $0<\tau\le1$ we have $s_*/h_W\to\tau$ and $\beta_s\to0$, and Eq.~\eqref{eq:uniform-J} gives $\mathcal J=q_\varsigma e^{\ii\psi_p}\tau^{-2\ii\delta_M}+o(1)$ and $(\mathscr A,\mathscr B)=(A_\varsigma,B_M)+o(1)$. Because the denominator is bounded uniformly away from zero, dominated convergence applies down to $\tau=0$. Integrating the Poisson kernel harmonic by harmonic gives
\begin{equation}
 \overline P_p=\mathcal F(\psi_p)+o(1),\qquad
 \mathcal F(\psi)=\frac{k_++k_-}{2}+\operatorname{Re}\sum_{n\ge1}H_n e^{\ii n\psi},\qquad
 H_n=\frac{k_+q_+^n+k_-q_-^n}{1-2\ii n\delta_M}.
 \label{eq:wide-flat}
\end{equation}
Here $q_+\simeq0.00820$, $q_-\simeq0.0915$, and $|H_1|\simeq0.00490$, and the superradiant side contributes with $k_-<0$; Fig.~\ref{fig:wide}(a) displays the resulting oscillatory profile $\mathcal F(\psi)$. On either sequence of Eq.~\eqref{eq:exact-ties} with $0<\lambda_*<\pi$ we choose
\begin{equation}
 \ln(1/h_W)=\xi u+\ell_j,\qquad 0<\xi<1,\quad
 |\ell_j|\le\pi/(2\delta_M),\qquad
 2\delta_M\ln(1/h_W)+\phi_M=\Theta\pmod{2\pi}.
 \label{eq:band-choice}
\end{equation}
The limiting difference $\mathcal F(\Theta+\xi\lambda_*)-\mathcal F(\Theta-\xi\lambda_*)$ has zero mean in $\Theta$ and a nonzero first harmonic of magnitude $2|H_1\sin(\xi\lambda_*)|$, so both signs occur even though the characteristic time scale $1/W$ grows only as $g^{-\xi}$ up to bounded factors.

For $(\alpha_{\rm e},\alpha_{\rm o})=(\alpha_+,\alpha_-)$, $k=1$, $\xi=1/2$, and $\Theta=-\pi/2-\arg H_1$ [highlighted in Fig.~\ref{fig:wide}(a)], we obtain
\begin{equation}
 \overline P_{\rm e}\to0.48505,\qquad
 \overline P_{\rm o}\to0.47803,\qquad
 \Delta\overline P\to0.0070195.
 \label{eq:sqrt-band}
\end{equation}
Direct radial integration gives $0.00899$ at $j=6$ ($\mu\simeq0.0911$) and $0.00740$ at $j=30$ ($\mu\simeq0.0425$) [Fig.~\ref{fig:wide}(b)], in close agreement with the finite mass evaluation of Eq.~\eqref{eq:uniform-J} (Appendix~\ref{app:scatter-checks}).

\section{Mass splitting at fixed spin}
\label{sec:antisymmetry}

At fixed subextremal spin, the phase difference accumulated across the throat vanishes as $\mu\to0$. Because the first dipole reversal occurs in the regime $x|\ln g|\ll1$ (Sec.~\ref{sec:temperature}), its small mass limit is controlled by the fixed spin perturbation about the massless spectrum. In this section we restore $M$, fix $\mphi$ and $|a|<M$, and show that an isolated transverse Maxwell doublet obeys
\begin{equation}
 \omega_{\rm e,o}=\omega_M\pm\mu^2\omega^{(1)}+O(\mu^4).
 \label{eq:antisymmetric-shift}
\end{equation}
This antisymmetry applies to the full complex frequency shifts induced by the minimal Proca mass term (for curvature coupling perturbations of Maxwell QNMs, see Ref.~\cite{Miguel:2024EFT}).

\subsection{Duality and the mass perturbation}
\label{sec:antisymmetry-proof}

Consider an isolated Maxwell QNM $(\omega_M,\mphi)$ with $\omega_M\ne0$ on subextremal Kerr, away from outer horizon resonances ($2\ii\rho_+\notin\mathbb Z$). We assume that no massless scalar QNM coincides with $\omega_M$, that the Maxwell eigenspace is spanned by a single simple chiral pair whose equatorial parity branches continue analytically in $\mu^2$, and that the frequency pairing $\Iform$ defined below is nonzero. The ingoing branch is held fixed, and $k=\sqrt{\omega^2-\mu^2}$ is continued from $k(\omega_M,0)=\omega_M$. On Ricci flat Kerr it suffices to perturb the vector equation $(H(\omega)-\mu^2)A=0$, where $H$ is the Fourier reduction of $\Box$: the divergence of $A$ solves the scalar equation and therefore vanishes locally, since scalar modes are excluded.

For a Maxwell field $F$ we define $\mathcal E^F=\iota_\xi F$ with $\xi=\partial_\tau$, and we use the principal tensor of Kerr, $\nabla_\alpha\ptens_{\beta\gamma}=g_{\alpha\beta}\xi_\gamma-g_{\alpha\gamma}\xi_\beta$~\cite{Frolov:2017kze}, to lift $F$ to a potential in Lorenz gauge,
\begin{equation}
 a_F=-\tfrac12 F_{\alpha\beta}\ptens^{\alpha\beta},\qquad
 A=\frac{\ii}{\omega_M}(\mathcal E^F+d a_F).
 \label{eq:potential-from-field}
\end{equation}
Cartan's identity gives $dA=F$, and commuting covariant derivatives gives $\nabla_\alpha\xi_\beta=R_{\alpha\beta\gamma\rho}\ptens^{\gamma\rho}/4$. Together with $\Box F_{\alpha\beta}=-R_{\alpha\beta\gamma\rho}F^{\gamma\rho}$ and $\nabla^\alpha F_{\alpha\beta}=0$, this yields $\Box a_F=F_{\alpha\beta}\nabla^\alpha\xi^\beta=-\nabla\cdot\mathcal E^F$, so that $A$ satisfies the Lorenz condition. The lift preserves both boundary conditions and is unique because scalar modes are excluded. The duality $F\mapsto\star F$ therefore induces a map $\Ddu$ on potentials~\cite{FrolovKrtous:2019Duality,Dolan:2019Lorenz}. Equatorial reflection reverses the orientation and exchanges the two chiralities, and its two one dimensional eigenspaces are interchanged by $\Ddu$, so the two parity sectors decouple under the pairings below.

Let $\Jrf$ denote the reversal of $(\tau,\phi)$. We use the bilinear forms at $\omega_M$
\begin{equation}
 \Mform(A,B)=\mathrm{FP}\!\int_\Sigma(\Jrf A)\cdot B\,\sqrt{-g}\,d^3x,\qquad
 \Iform(A,B)=\Mform(A,\partial_\omega H\,B).
\end{equation}
On the slice of constant $\tau$ the integrals are defined along a common ray at infinity on which the outgoing solutions decay, and by the analytic finite part at the horizon~\cite{Leung:1997was,Green:2022htq}. With $z_r=r-r_+$, the boundary terms at the horizon are sums of $z_r^{-2\ii\rho_++j}(\ln z_r)^n$ with integer $j$ and $n\ge0$, whose finite parts vanish by nonresonance even after parameter differentiation. Products containing one reflected factor are stationary and regular on the axis, so integration by parts makes $H$ symmetric with respect to $\Mform$, including on the differentiated solutions. Pairing the differentiated wave equation with the eigenmode $A_p$ of parity $p$ eliminates the derivative of the mode and gives
\begin{equation}
 \partial_{\mu^2}\omega_p|_0=\Mform(A_p,A_p)/\Iform(A_p,A_p).
\end{equation}
Electromagnetic duality preserves the frequency pairing of the two Maxwell partners, while the Kerr virial identity reverses the sign of their integrated mass perturbations, so the doublet splits without shifting its mean frequency at first order in $\mu^2$.

Since $\partial_\omega H=-\ii[H,\tau]$ and $\Box\tau=0$, symmetrizing the commutator gives $\Iform(A,B)=-\ii\Omega(\Jrf A,B)$. In Lorenz gauge the wave flux reduces, up to a surface term, to $\Omega(A,B)=\int_\Sigma(A\wedge\star dB-B\wedge\star dA)$, which is invariant when $d(\Ddu A)=\star dA$ is substituted and integrated by parts with $\star^2=-1$. Because $\Jrf$ preserves orientation, we obtain $\Iform(\Ddu A,\Ddu B)=\Iform(A,B)$.

The numerator, by contrast, changes sign. Let $G=\Jrf dA$ and $F=dB$, and suppress the volume measure. Applying Eq.~\eqref{eq:potential-from-field} at the two opposite frequencies and integrating by parts gives
\begin{equation}
 \omega_M^2\Mform(A,B)=\int_\Sigma[\mathcal E^G\cdot\mathcal E^F+(\Box a_G)a_F].
\end{equation}
When the dual expression is added, the two electric terms combine into $2T_{\alpha\beta}\xi^\alpha\xi^\beta$, where $T_{\alpha\beta}=G_{(\alpha|\gamma|}F_{\beta)}{}^\gamma-g_{\alpha\beta}G_{\gamma\rho}F^{\gamma\rho}/4$. The vector $v_\beta=\ptens_{\beta\gamma}\xi^\gamma$ satisfies $\nabla_\alpha v_\beta=g_{\alpha\beta}\xi^2-\xi_\alpha\xi_\beta+\mathcal K_{\alpha\beta}$ with $\mathcal K_{\alpha\beta}=\ptens_{\beta\gamma}\nabla_\alpha\xi^\gamma$. Since $T$ is conserved and traceless, integrating $\nabla_\alpha(T^{\alpha\beta}v_\beta)$ yields the virial identity
\[
 \int_\Sigma T_{\alpha\beta}\xi^\alpha\xi^\beta=\int_\Sigma T^{\alpha\beta}\mathcal K_{\alpha\beta}.
\]
In the Carter frame $\ptens$ and $\nabla\xi$ have only $01$ and $23$ blocks, with entries $(r,a\cos\theta)$ and $(p_K,q_K)$, respectively, where $p_K+\ii q_K=M/(r+\ii a\cos\theta)^2$. Contracting with $T$ gives
\begin{equation}
 2T^{\alpha\beta}\mathcal K_{\alpha\beta}=-(\Box a_G)a_F-a_{\star G}\Box a_{\star F},
\end{equation}
where both sides equal $2(rp_K+a\cos\theta\,q_K)(G_{01}F_{01}+G_{23}F_{23})$. The remaining terms cancel by the scalar Green identity, so that $\Mform(\Ddu A,\Ddu B)=-\Mform(A,B)$. The ratios for the two parities are therefore opposite, which proves Eq.~\eqref{eq:antisymmetric-shift}.

\subsection{Dipole response}
\label{sec:universal-response}

Recalling $D_\Gamma=(\Gamma_{\rm e}-\Gamma_{\rm o})/\bar\Gamma$ and writing $\Gamma_M=-\operatorname{Im}\omega_M$,
\begin{equation}
 D_\Gamma=\frac{\Gamma_{\rm e}-\Gamma_{\rm o}}{\bar\Gamma}=x\Xi(\chi)+O(x^2),\qquad
 \Xi=-\frac{2\operatorname{Im}\omega^{(1)}}{M^2\Gamma_M}
 =2\,\partial_x\ln\Gamma_{\rm e}|_0=-2\,\partial_x\ln\Gamma_{\rm o}|_0 .
 \label{eq:Xi-def}
\end{equation}
For the dipole let $\zeta_M=Z_{\delta_M}(s_{\delta_M}(g))$ and
$\Delta_{\Rc}=\partial_x\ln[(\Rc_{\rm e}e^{\pi\delta_{\rm e}})/(\Rc_{\rm o}e^{\pi\delta_{\rm o}})]|_0\simeq32.6185+9.3132\ii$.
In the difference of the logarithmic derivatives of Eq.~\eqref{eq:nonlinear-inverse} for the two parities the variation of $|q_0|$ cancels, and $\ln(2|q_0|g)$ reduces to $\ln g$ because $2|q_0|=1$ at the Maxwell point. The leading response is
\begin{equation}
 \Xil(g)=\frac{1}{\tfrac12-\operatorname{Re}\zeta_M}\,
 \operatorname{Re}\frac{2\ii\Delta_\delta\big[\ln g+\psi(\zeta_M+2\ii\delta_M)\big]+\Delta_{\Rc}}
      {\psi(\zeta_M+2\ii\delta_M)-\psi(\zeta_M)}.
 \label{eq:Xi-ext}
\end{equation}

Here $\psi$ is the digamma function, $g=(r_+-r_-)/M$ is the dimensionless horizon gap, and Appendix~\ref{app:matching-bound} gives $\Xi-\Xil=O(gL_g^2)$. Because the logarithm multiplies the difference of the two indices, the expansion to first order in the squared mass requires $x|\ln g|\ll1$. Outside this regime the phase construction of Sec.~\ref{sec:reversals}, which keeps the full indices, has to be used.

Differentiating the mode conditions at finite spin (Appendix~\ref{app:solvers}) gives the first three zeros of $\Xi$ at $\chi_1(0)\simeq0.996295$, $\epsilon_2(0)=2.47505\times10^{-8}$, and $\epsilon_3(0)=9.7516\times10^{-12}$, which are the limits of the crossings as $x\to0^+$. At $\chi=0.998$ the leading near extremal response gives $\Xil=+0.24844$, whereas the derivative at finite spin gives $\Xi=-0.23044$. At this spin the leading approximation therefore predicts the wrong ordering for arbitrarily small positive masses.

At the fixed spin $\chi=\chi_1(0)$, the order $(M\mu)^2$ shifts in Eq.~\eqref{eq:antisymmetric-shift} are purely real and opposite, leaving both damping rates unchanged at this order. Along the equal damping curve emanating from $\chi_1(0)$, the shift of the underlying Maxwell frequency enters both modes equally and cancels in their difference, giving
\begin{equation}
 M\operatorname{Re}(\omega_{\rm odd}-\omega_{\rm even})=0.088491\,(M\mu)^2+O((M\mu)^4).
 \label{eq:crossing-real-split}
\end{equation}

\section{Reflection residues and quasibound states}
\label{sec:residues-qbs}

\subsection{From a normalized amplitude to a pole residue}
\label{sec:reflection-residue}

At a simple pole $\omega_n$ the excitation factor involves the derivative of the incident amplitude~\cite{BertiCardoso2006,Decanini2014}. In the normal basis we write $\Phi_\pm\sim u_r^{1/2\pm a_0}$ at the outer horizon and $\Phi_\pm=O_\pm\Phi_{\rm out}+I_\pm\Phi_{\rm in}$ at infinity. For a nonresonant horizon, $q\nu d_A\ne0$, and regular channel factors, Eq.~\eqref{eq:full-connection} gives $I_-=\mathcal N_-(1+X_-)$, and $I_+$ follows by reversing the sign of $a_0$. At $X_-=-1$ the Wronskians $2a_0$ and $-2qg$ give $O_-I_+=-a_0/(qg)$, while $\dot I_-=-\mathcal N_-\dot{\log X_-}$. Here the dot denotes the derivative with respect to $\omega$ along simple branches of the angular constraint and of the $u_0$ Matone relation, at fixed $a$, $\mu$ and $\mphi$.

Since $F$ is even in $a_0$, the derivative $F_{a_0}$ cancels in $\mathcal N_- I_+$. Substituting $e^D=-\Ac_- t e^{2b\ell_\Lambda}$, using the reflection formula for the Gamma function and converting to unit radiation waves (Appendix~\ref{app:dictionary}) gives the residue of $\mathscr S=A_{\rm out}/A_{\rm in}$,
\begin{equation}
 \mathscr B_n=\mathop{\rm Res}_{\omega_n}\mathscr S
 =-\left.\frac{\sin(2\pi B_0)\,\Gamma(\msw+B_0)\Gamma(1+\msw-B_0)}
 {\pi d_A\,\dot{\log X_-}}\,e^{-2qr_+-F_{\msw}-2m_0(\ell_\Lambda-\ln g)}\right|_{\omega_n}.
 \label{eq:fkks-reflection-residue}
\end{equation}
Equation~\eqref{eq:fkks-reflection-residue} gives the radial reflection residue, where $F_{\msw}$ is the partial derivative at fixed $b$, $t$, $L$, $a_0$, and $a_t$; the full spacetime excitation amplitude additionally requires angular reconstruction and source projection~\cite{BertiCardoso2006}. At the first equal lifetime crossing for $M\mu=0.10$ ($\chi\simeq0.996193$), Eq.~\eqref{eq:fkks-reflection-residue} and direct radial integration give $M\mathscr B_{\rm e}\simeq-0.02296+0.00563\,\ii$ and $M\mathscr B_{\rm o}\simeq0.02218-0.00789\,\ii$. Despite their identical damping rates, the two modes have radial residues differing by $0.43\%$ in modulus and $174.2^\circ$ in phase in our radial wave normalization.

For the fundamental root $\vp_*(g)$ of Eq.~\eqref{eq:nonlinear-inverse}, let $m_*=\tfrac12-\ii m'$, $m_{0*}=m_*-\tfrac12$, $d_*=\lim d_A$ and $\ell_*=\log(2q_0)-\ii\pi$. By Eq.~\eqref{eq:Z-uniform}, $\mathscr B_0\,\dot{\log X_-}$ tends to
\begin{equation}
 K_\delta=-\frac{\sin(2\pi B_*)\,\Gamma(m_*+B_*)\Gamma(1+m_*-B_*)}{\pi d_*}
 \frac{w_0-m_*}{B_*-m_*}\,e^{-2q_0-2m_{0*}\ell_*}.
 \label{eq:reflection-tangent-constant}
\end{equation}
Since $X_*=-f_\delta(\zeta)/s_\delta(g)$, implicit differentiation at $X_*=-1$ and uniform analytic matching on a contour around the simple root (Appendix~\ref{app:matching-bound}) give
\begin{equation}
 \frac{\mathscr B_0}{2\pi T_H}
 =\frac{K_\delta}{\partial_{\vp}\log X_*}+o(1)
 =\frac{\ii K_\delta}{2\delta}\frac{d\vp_*}{d\ln g}+o(1).
 \label{eq:residue-spiral-tangent}
\end{equation}

In thermal units the residue is thus tangent to the limiting trajectory of the pole, up to a fixed complex factor. The speed and direction of the pole along its throat spiral therefore govern both the modulus and phase of $\mathscr B_0/(2\pi T_H)$, so equal damping rates do not equalize the two poles' contributions to the reflected wave. For both transverse dipoles at $M\mu=0.10$ and $0.20$, radial contour integrals deviate from Eq.~\eqref{eq:residue-spiral-tangent} by less than $4\times10^{-5}$ in relative terms at $1-\chi=10^{-12}$.

\subsection{Continuation to bound states}
\label{sec:qbs}

Continuing the same connection formula through $\operatorname{Im}\omega>0$ gives $q=-\sqrt{\mu^2-\omega^2}$ below the threshold $\omega=\mu$. There $R_{\rm out}$ decays at infinity, $\ell_\Lambda=\Log(-2qg)$ is continuous across the real axis, and the condition $A_{\rm in}=0$ selects both growing and decaying bound modes. The difficulty lies in summing the two contributions on the correct sheet.

Toward the nonrelativistic hydrogenic limit ($M\mu\ll1$), $r_A$ for the dominant even vector level approaches half the Bohr radius, driving $L\to-1$, $B_0\to\tfrac12$, and $\msw+B_0\to0$ so that $S^2=(B_0+L/2)^2-(\msw+B_0)L\to0$ on the conic~\eqref{eq:S-curve}. This explains why a square root branch point where the two fusion channels $b$ and $b'=-b-1$ coalesce can sit close to the physical continuation path and obstruct single channel summation. At $a/M=0.99$ and $M\mu=0.4$, continuation along $(t,L)\mapsto\lambda(t,L)$ indeed meets this branch point near $\lambda=0.85459-0.01366\,\ii$, at which the branches $b$ and $b'=-b-1$ exchange their accessory parameters $s_\alpha=B_{0,\alpha}+H_\alpha-P_\alpha$, with $B_{0,\alpha}=\alpha+1/2$. By Eq.~\eqref{eq:A-reflection} and the reversal of the eigenlines, $y_b=e^{-D_b}$ is exchanged with $\mathcal K/y_{b'}$, where $\mathcal K=L^2(\msw^2-B_0^2)/(16B_0^4)$ is evaluated at the current value of $L$. The symmetric polynomials
\begin{equation}
 p(v)=(v-s_b)(v-s_{b'}),\qquad h(v)=y_b(v-s_{b'})+(\mathcal K/y_{b'})(v-s_b)
 \label{eq:two-sheet-series}
\end{equation}
are therefore free of the local branch point for regular data. At a simple root $v$ continued from $s_b$, the ratio $h(v)/p'(v)$ reproduces $y_b$ for use in the equation $\Qc=0$, which we solve together with angular regularity and $v=u_0^{\rm rad}-u_t^{\rm rad}-1/2$. At fixed $M\mu=0.4$, the even vector ground state crosses from decay to superradiant growth as the spin increases from $a/M=0.90$ ($M\omega\simeq0.355810-1.041\times10^{-3}\,\ii$) to $a/M=0.99$ ($M\omega\simeq0.359206+2.369\times10^{-4}\,\ii$). Along the dominant growing branch at $a/M=0.999$, the growth rate peaks at $M\operatorname{Im}\omega\simeq4.27\times10^{-4}$ near $M\mu=0.542$~\cite{Dolan:2018dqv}. Order $40$ two sheet summation agrees with direct radial integration to better than $10^{-16}$ at the two spins quoted for $M\mu=0.4$, with $M|\Delta\omega|<2\times10^{-19}$ at the sampled masses in $0.40\le M\mu\le0.56$ for $a/M=0.999$.

\subsection{Three integer lifts for the odd vector ground state}
\label{sec:lifts}

For the odd vector ground state, the integer lifts $B_j=\beta+j$ ($j\in\mathbb Z$) share the same monodromy eigenvalues and radiation channels. When the principal exponent $\beta$ is small, the accessory roots associated with $j=\pm1$ are nearly degenerate at $t=0$. At $a/M=0.99$ and $M\mu=0.4$, for example, the odd bound mode has
\[
 \beta=(2\pi)^{-1}\arccos[-\operatorname{tr}M_{0t}/2]\simeq0.00002433-0.04607168\,\ii ,
\]
and even at order $64$ the two sheet sum along $(t,L)\mapsto\lambda(t,L)$ leaves $|\Qc|\simeq0.83$ at the direct integration root. We therefore hold $L$ fixed and continue in $t\mapsto\lambda t$, which exposes three square root branch points inside the unit disk,
\begin{align}
 \lambda_1&\simeq 0.356380+0.000162\,\ii,\qquad
 \lambda_2\simeq-0.422979-0.000230\,\ii,\notag\\
 \lambda_3&\simeq 0.603514+0.0000133\,\ii,
 \label{eq:three-points}
\end{align}
verified directly by trace transport (Appendix~\ref{app:trace-lifts}). Continuing around $\lambda_1$ and $\lambda_2$ exchanges the lifts $-1$ and $+1$, whereas continuing around $\lambda_3$ exchanges $-1$ and $0$, with the $+1$ lift reaching the physical accessory parameter $\varsigma=u_0^{\rm rad}-u_t^{\rm rad}-\tfrac12$ along a lower half plane contour. These two transpositions connect all three lifts, so no proper nonempty subset of $J=\{-1,0,1\}$ is invariant under these exchanges.

To build a representation regular across these branch point collisions, we take $S_j^2=B_j^2-\msw L+L^2/4$ with $\operatorname{Re}S_j>0$ for each $j\in J$ and compute $s_j=u_{0,j}-u_{t,j}-1/2$ and $X_j$ from the Laurent recursion~\eqref{eq:laurent}. With $j_{\min}=\min J$ and $\ell_\Lambda$ evaluated at the target, removing the common power defines
\begin{equation}
 Y_j=\lambda^{-2(\beta+j_{\min})}X_j
 =\lambda^{2(j-j_{\min})}\frac{\Ac(B_j-\tfrac12)}{L}
 e^{2B_j\ell_\Lambda-D_j(\lambda t,L)} ,
 \label{eq:strip-lifts}
\end{equation}
which is analytic at $\lambda=0$ on regular branches with $S_j\ne0$. We form the symmetric polynomials
\begin{equation}
 p(v)=\prod_{j\in J}(v-s_j),\qquad
 h_Y(v)=\sum_{j\in J}Y_j\prod_{k\in J\setminus\{j\}}(v-s_k) .
 \label{eq:cluster}
\end{equation}
As shown via contour integrals over the trace curve $T(\lambda,s)=\operatorname{tr}M_{0,\lambda t}+2\cos(2\pi\beta)=0$ in Appendix~\ref{app:trace-lifts}, for an isolated cluster of roots with nonvanishing projected denominator, the coefficients of $p$ and $h_Y$ remain holomorphic when accessory roots collide. At fixed $\lambda$, the residue of $h_Y/p$ at a root $v_*$ of multiplicity $r$ is $rY(\lambda,v_*)$, so $\lim_{v\to v_*}h_Y(v)/p'(v)=h_Y^{(r-1)}(v_*)/p^{(r)}(v_*)=Y(\lambda,v_*)$. Clearing the denominator in the mode equation would admit every multiple root, since both $p'$ and $h_Y$ vanish there.

\begin{figure}[!htbp]
\centering
\includegraphics[width=0.87\linewidth]{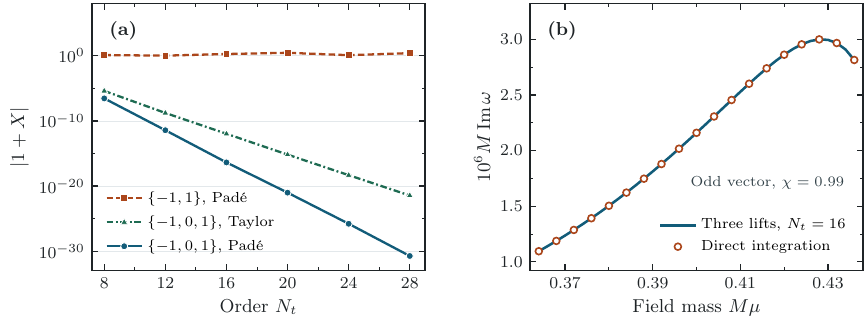}
\caption{Odd vector bound state at $a/M=0.99$. (a) Residual at the direct root for $M\mu=0.4$ using the indicated integer shifts at fixed $L$. (b) Growth rates from the three lift equations, with alternating radial points shown for clarity.}
\label{fig:integer-lifts}
\end{figure}

At $\lambda=1$ we solve for a simple root together with angular regularity,
\begin{equation}
 p(\varsigma)=0,\qquad 1+h_Y(\varsigma)/p'(\varsigma)=0,
 \label{eq:cluster-use}
\end{equation}
summing $p$, $p'$, and $h_Y$ separately at a fixed trial value of $\varsigma$. Figure~\ref{fig:integer-lifts}(a) displays the resulting mode equation residual at the direct root along this fixed $L$ continuation (distinct from the $(t,L)$ ray above).

Solving Eq.~\eqref{eq:cluster-use} at $a/M=0.99$, $M\mu=0.4$ (initialized from Ref.~\cite{Dolan:2018dqv}) reproduces the direct integration root
\begin{equation}
 M\omega=0.38959049144536149+2.15992452983313\times10^{-6}\,\ii ,
 \label{eq:odd-level}
\end{equation}
with rapid convergence of both Taylor and diagonal Pad\'e sums (Appendix~\ref{app:trace-lifts}).

Figure~\ref{fig:integer-lifts}(b) shows the odd vector ground state at $37$ masses in $0.364\le M\mu\le0.436$ (down to $|\beta|\simeq0.015$). The growth rate peaks at $M\operatorname{Im}\omega\simeq3.00\times10^{-6}$ near $M\mu\simeq0.428$. Throughout the sample, order $16$ diagonal Pad\'e summation agrees with direct radial integration to $M|\omega_{\rm SW}-\omega_{\rm dir}|<10^{-18}$.

\section{Discussion}
\label{sec:discussion}

The angular eigenvalue enters the two node Seiberg--Witten curve through the position and residue of a single apparent singularity. At a quasinormal frequency the two terms in the incident amplitude cancel, whereas at real frequencies their relative phase controls the interference pattern in absorption. The radial reflection residue also depends on the frequency derivative of the incident amplitude along the angular branch.

The small mass expansion of the transverse dipole frequencies is nonuniform near extremality. At fixed subextremal spin, the virial identity gives equal and opposite complex frequency shifts at order $(M\mu)^2$. The first zero of the damping response $\Xi(\chi)$ fixes the limiting spin of the first lifetime crossing. For each polarization the ratio of the two terms in the incident amplitude contains the factor $g^{2B_0}$. As the horizon gap $g$ shrinks, the small difference between the two near horizon indices therefore produces a relative phase of order $(M\mu)^2|\ln g|$. The two scaled damping rates oscillate with different periods, reversing their ordering infinitely often. Once the phase difference is of order unity, equal lifetimes can coexist with a finite absorption contrast even in the massless limit. For the spectra considered in Sec.~\ref{sec:resolution}, a contrast bounded away from zero as $\mu\to0$ requires both the gap and the bandwidth to shrink exponentially in $1/(M\mu)^2$.

As Table~\ref{tab:offpole} shows for the scalar type mode, satisfying the local prepotential equation does not by itself select the physical sheet. Below the mass threshold, branch collisions can prevent a two sheet expansion from closing. For the odd vector ground state, the three lift sums remain regular across the observed branch collisions and converge rapidly. It remains to identify the smallest closed sets of lifts for other modes and to combine the radial amplitudes with source dependent polarization weights.

\begin{acknowledgments}
We would like to thank SangJin Sin, Futoshi Yagi, Yang Lei, Hongfei Shu, Rui-Dong Zhu and Yi-Rong Wang
for helpful discussions. Generative AI tools assisted with the writing, literature research, coding, and results checking. The study was partially supported by NSFC, China (Grant No.~12275166 and No.~12675074).
The work of M.M. is supported by Shanghai Sci-tech Co-research Program (Grant No.~25HB2700600) and the Scholarship Fund for Young Researchers from the Promotion and Mutual Aid Corporation for Private Schools of Japan.
K.Z. (Hong Zhang) is supported by
a classified fund from Shanghai Municipality.
\end{acknowledgments}

\appendix

\section{Reduction, connection theory and the angular identity}
\label{app:formal}

\subsection{Accessory parameters, inverse map, and boundary conversion}
\label{app:dictionary}

With $\mathscr D=(\sigma r/\nu)^2+(Q_r/\nu^2)(q^2r^2-2\mu^2r+\mu^2a^2-\nu^2c^2)=\mu^2 Q_r\Delta/\nu^2-K_r^2$, the entries of Eq.~\eqref{eq:AB} satisfy $A^2+BC=\mathscr D/\Delta^2$, so Eq.~\eqref{eq:normalr} becomes $V_r=-A'-\mathscr D/\Delta^2+AE+E'/2-E^2/4$. At either horizon $p\in\{r_+,r_-\}$, let $p'$ be the other horizon and $d_p=p-p'$. Defining $A_{-1}=N(p)/d_p$, $A_0=N'(p)/d_p-N(p)/d_p^2$, $E_0=(p-r_A)^{-1}-d_p^{-1}$, and $\mathscr D_{-1}=\mathscr D'(p)/d_p^2-2\mathscr D(p)/d_p^3$, the residues $C_p=\operatorname{Res}_{r=p}V_r$ and $C_A=\operatorname{Res}_{r=r_A}V_r$ are
\begin{equation}
 C_p=-\mathscr D_{-1}+A_{-1}E_0-A_0+\frac{E_0}{2},\qquad
 C_A=\left.\frac{N+\Delta'/2}{\Delta}\right|_{r_A},
\end{equation}
giving the accessory parameters of Eq.~\eqref{eq:curve} as
\begin{equation}
 u_t=(r_--r_+)C_-,\qquad u_0=(r_--r_+)C_-+hC_A,
 \label{eq:accessory-residues}
\end{equation}
with $h(C_++C_-+C_A)=\msw L$. From a solution $\psi$ of Eq.~\eqref{eq:normalr}, the original radial function is reconstructed via $y=\sqrt B\,\psi$, $v=B^{-1/2}[\psi'+(B'/(2B)-A)\psi]$, and $R=\nu^2(y+v)$, while the first order system~\eqref{eq:system} continues $R$ analytically through the zeros of $Q_r$.

Mapping the unit local bases $R_\alpha=z_r^\alpha(1+O(z_r))$ ($z_r=r-r_+$, $\alpha=\pm\ii\rho_+$) and $R_{\mathrm{out/in}}\sim e^{\pm qr}r^{\mp m_0}$ through Eq.~\eqref{eq:cyclic} yields
\begin{equation}
 C_\alpha=\frac{1}{2\nu^2}-\frac{g\alpha+\sigma r_+/\nu}{2qQ_+},\qquad
 B_H=-\frac{d_A(r_+-r_A)}{g},
 \label{eq:horizon-factors}
\end{equation}
with $Q_+=1+\nu^2r_+^2$, so $\psi_\alpha\sim(C_\alpha/\sqrt{B_H})z_r^{1/2+\alpha}$. At infinity, $Y_2/R_\epsilon=\epsilon q/\nu^2+(-2\epsilon q-\epsilon m_0+\sigma/\nu)/(\nu^2 r)+O(r^{-2})$ ($\epsilon=+1$ for outgoing, $-1$ for incoming) and $2q+m_0=\mu^2/q$ give $y_{\mathrm{out}}\sim-[d_A/(2q\nu^2 r)]R_{\mathrm{out}}$ and $y_{\mathrm{in}}\sim\nu^{-2}R_{\mathrm{in}}$; dividing by $\sqrt B\sim\sqrt{-d_A/r}$ produces
\begin{equation}
 \psi_{\mathrm{out}}\sim-\frac{d_A}{2q\nu^2\sqrt{-d_A}}\,e^{qr}r^{-m_0-1/2},\qquad
 \psi_{\mathrm{in}}\sim\frac{1}{\nu^2\sqrt{-d_A}}\,e^{-qr}r^{m_0+1/2},
 \label{eq:infinity-map}
\end{equation}
explaining the shift $\msw=m_0+\tfrac12$. Comparing unit bases in $r$ and $u_r=(r-r_+)/g$ for $q\nu d_A\neq0$ and $C_\alpha B_H\neq0$ yields the exact amplitude conversion used in Secs.~\ref{sec:moderate} and~\ref{sec:reflection-residue}:
\begin{equation}
 C_{\rm in}^{(u_r)}=\frac{\sqrt{-h/g}}{\nu^2 C_{-a_0}}\,e^{-qr_+}g^{m_0+a_0}A_{\rm in},\qquad
 \frac{k_{\rm in}}{k_{\rm out}}=-\frac{2q}{d_A}\,e^{-2qr_+}g^{2m_0+1}.
 \label{eq:amplitude-conversion}
\end{equation}
Here $\sqrt{-h/g}$ denotes $\sqrt{B_H}/\sqrt{-d_A}$ continued along the same exterior path, rather than independent principal roots (which can differ by a sign).

\subsection{Fusion and confluence at fixed order}
\label{app:fusion}

We use $\epsilon_2=\kappa_{\rm L}^2$ and the weights $\Delta_\alpha=(\kappa_{\rm L}+\kappa_{\rm L}^{-1})^2/4-\alpha^2$. The dual degenerate field obeys $(\kappa_{\rm L}^2L_{-1}^2+L_{-2})\Phi_{1,2}=0$~\cite{Belavin:1984vu,Arnaudo:2025kof}. With the shifted momentum $-\kappa_{\rm L}/2-1/\kappa_{\rm L}$ it gives the classical value $a_1=1$ and the half unit shift in Eq.~\eqref{eq:fusion}. Acting on $\exp(\mathfrak f/\kappa_{\rm L}^2)$, the leading Ward identity equates the square of the derivative of $\mathfrak f$ with respect to the insertion point to minus the regular part of the stress tensor. This is the condition $c_1^2+c_0=0$ and, once the coordinate powers are removed, Eq.~\eqref{eq:Fpde}.

In the instanton sum~\cite{Nekrasov:2002qd,Nekrasov:2003rj,Yang:2026dpt} only the vector multiplet factors contribute denominators, which involve the individual $\pm2b_j$ and integer shifts in the deformation parameters. The polynomial matter factors therefore introduce no mixed pole in the NS coefficient of fixed degree of $\epsilon_2\log Z_{\rm inst}$ on the line $b_1=b+1/2$, $b_2=b$ for $2b\notin\mathbb Z$, and the two forbidden channels in Eq.~\eqref{eq:four-channel} vanish once the coefficients are extracted. For the second coupling $q_2$ before confluence, a heavy mass $\eta_c$ in a term with $k$ boxes gives, at fixed $L=\eta_c q_2$, the factor $L^k\prod_{s=1}^k(1+d_s/\eta_c)$, which is polynomial in $1/\eta_c$ for fixed box shifts $d_s$. Confluence therefore commutes with the extraction of the NS limit at each fixed order, establishing formal coefficient by coefficient agreement~\cite{Gaiotto:2009ma,Bonelli:2022ten}. With $a_{z_c}=(\eta_c-\msw)/2$ and $a_\infty=-(\eta_c+\msw)/2$, holding $q_2$ and $a_\infty$ fixed gives $\partial_{a_{z_c}}=-\partial_{\msw}+\partial_{\eta_c}+(L/\eta_c)\partial_L\to-\partial_{\msw}$ on the renormalized prepotential.

\subsection{Exact Whittaker intertwiner at \texorpdfstring{$t=0$}{t=0}}
\label{app:exact}

At $t=0$, Eq.~\eqref{eq:curve} collapses to
\begin{equation}
 Q_0(z)=-\frac{L^2}{4}+\frac{\msw L}{z}+\frac{1/4-B_0^2}{z^2}-\frac{3}{4(z-1)^2}+\frac{S+1/2}{z(z-1)},
 \label{eq:Qzero}
\end{equation}
with $S^2=B_0^2-\msw L+L^2/4$. Setting $\beta=S-\msw+L/2$ and $\gamma=S+\msw-L/2$ ($\msw^2+\beta\gamma=B_0^2$), eliminating one component of $Y'=\left(\begin{smallmatrix}L/2-\msw/z&\beta/z\\ \gamma/z&-L/2+\msw/z\end{smallmatrix}\right)Y$ yields Eq.~\eqref{eq:Qzero} for $\psi=\sqrt{z/(z-1)}\,(Y_1+Y_2)$, whereas $Y_1=\sqrt{\beta/z}\,\varphi$ gives the standard Whittaker equation $\varphi''+[-L^2/4+(\msw-\tfrac12)L/z+(\tfrac14-B_0^2)/z^2]\varphi=0$. The resulting intertwiner
\begin{equation}
 \mathcal T\varphi=\frac{z\varphi'+(\beta+\msw-\tfrac12-Lz/2)\varphi}{\sqrt{z-1}}
 \label{eq:intertwiner}
\end{equation}
maps Whittaker solutions directly to solutions of Eq.~\eqref{eq:Qzero} with $\Wr[\mathcal T\varphi_1,\mathcal T\varphi_2]=-\beta L\Wr[\varphi_1,\varphi_2]$. For $\beta L\ne0$ this is an invertible map of the solution spaces. At generic nonresonant parameters, tracking the leading multipliers along the negative $z$ ray with $Lz$ in the upper Whittaker sector~\cite{NIST:DLMF} yields the exact incoming coefficient of the unit local basis $(-z)^{1/2+\sigma B_0}$ ($\sigma=\pm1$) in the incoming basis $e^{-Lz/2}(-z)^{\msw}$. Starting with $L>0$, $z<0$ and $\arg(Lz)=\pi$ and continuing the two bases together gives
\begin{equation}
 K_\sigma^{\rm exact}=\frac{\Gamma(1+2\sigma B_0)}{\Gamma(\msw+\sigma B_0)}\frac{L^{\msw-\sigma B_0}}{S+L/2+\sigma B_0}.
 \label{eq:Kexact}
\end{equation}

This agrees with the connection formula. By continuation from $L=0$, Eq.~\eqref{eq:Z-uniform} gives $e^{(\partial_{\msw}\pm\partial_b)F_0/2}=2B_0/(w+B_0)$ and $(B_0-\msw)L/[2B_0(w-B_0)]$, respectively, and substituting these into the outer factors of Eq.~\eqref{eq:four-channel} reproduces Eq.~\eqref{eq:Kexact} for both signs.

\subsection{Uniformized transport, monodromy lift, and channel exchange}
\label{app:transport}

Because the homogeneous solution $[(w-B_0)^{1-1/(2B_0)}(w+B_0)^{1+1/(2B_0)}/(w-\msw)]^j$ of Eq.~\eqref{eq:wODE} is branched at $w=\pm B_0$ for generic $B_0$, regularity at $w=B_0$ fixes $F_j$ uniquely. Appendix~\ref{app:deform} proves independently that these solutions are rational in $w$, while numerical integration along an $L$ plane contour remains a useful check on sheet selection.

To prove Eq.~\eqref{eq:X-inversion}, let $N=c_1^2+c_0$ and $T=\operatorname{tr}M_{0t}-2\cos(2\pi b)$ around a fixed loop enclosing $0,t$ and excluding $1$. At $t=0$, $T=-2\cos(2\pi B)-2\cos(2\pi b)$ with $B^2=a_0^2+a_t^2-\tfrac14-u_t$, and at $B^2=B_0^2$, $u_t=U_t$, $S=u_0-u_t-\tfrac12$ the Jacobian
\begin{equation}
 \left.\frac{\partial(N,T)}{\partial(u_0,u_t)}\right|_{t=0}
 =\begin{pmatrix}2S & 1-2S\\ 0 & -2\pi\sin(2\pi B_0)/B_0\end{pmatrix}
 \label{eq:accessory-jacobian}
\end{equation}
is invertible whenever $S\neq0$ and $2B_0\notin\mathbb Z$. By the implicit function theorem, a common limiting $(L,S,B_0^2)$ uniquely determines the local analytic accessory pair. Comparing the lifts $b$ and $b'=-b-1$ (which share $B_0^2$) in the Matone relations~\eqref{eq:matone} gives $F_j^{(b)}=F_j^{(b')}$ ($j\geq1$) and $F_0^{(b)}-F_0^{(b')}=-(2b+1)\log L+c(b)$. Evaluating Eq.~\eqref{eq:Z-uniform} at the same $w$ for $\pm B_0$ yields $Z^{(b)}Z^{(b')}=(\msw^2-B_0^2)L^2/(16B_0^4)$, which combines with Eq.~\eqref{eq:A-reflection}, $\partial_b F_j^{(b)}+\partial_{b'} F_j^{(b')}=0$ for $j\ge1$, and $t^2 e^{2(b+b')\ell_\Lambda}=L^{-2}$ to produce Eq.~\eqref{eq:X-inversion}.

\subsection{Fixed monodromy, a finite recursion and the two channel normalizations}
\label{app:deform}

Here we derive the local prepotential, the rational $t$ series recursion, and both channel normalizations directly from Eq.~\eqref{eq:curve}. Throughout, we hold the external exponents fixed unless differentiated explicitly, working at generic nonresonant parameters ($2B_0\notin\mathbb Z$, nonresonant horizons, fixed radiation sector), with removable exceptional values understood by continuation.

\paragraph{A deformation at fixed composite exponent.}
Let $s=u_0-u_t-1/2$, $\delta_t=1/4-a_t^2$ and $c=1-t$. The two accessory terms in Eq.~\eqref{eq:curve} combine into $(s+1/2)/[z(z-1)]+u_t/[z(z-t)]$. Apparency gives
\begin{equation}
 u_t=\mathcal U(t,L,s)=c(a_0^2-s^2+L^2/4-\msw L)-\delta_t/c .
 \label{eq:u-app}
\end{equation}
We fix $\operatorname{tr}M_{0t}=-2\cos(2\pi B_0)$. Taken on a fixed loop, this trace is holomorphic in $(t,L,s)$ down to $t=0$, and the Jacobian~\eqref{eq:accessory-jacobian} gives an analytic graph $s(t,L)$ near $t=0$ on either regular sheet of the conic, $s(0,L)=S\ne0$. We define the following vector field in the ambient variables, where subscripts denote partial derivatives taken before restriction to the graph,
\begin{align}
 \mathcal V &=(1+\mathcal U_s)t\partial_t-\mathcal U_s L\partial_L+
       (L\mathcal U_L-t\mathcal U_t)\partial_s, \notag\\
 v(z)&=cz[2s+1/(z-1)] .
 \label{eq:def-vector}
\end{align}
Direct substitution in the scalar potential gives
\begin{equation}
 \mathcal V Q=v Q_z+2v_z Q+\tfrac12 v_{zzz}.
 \label{eq:def-identity}
\end{equation}
Consequently the deformation $\mathcal V\psi=v\psi_z-v_z\psi/2$ is compatible with the wave equation. The deformation operator is single valued on the loop and therefore preserves the monodromy up to conjugation; in particular, $\mathcal V$ is tangent to the graph.

On this graph let $P=\mathcal U-U_t$ and $H=s-B_0+P$. Tangency then reads $(1+\mathcal U_s)t s_t-\mathcal U_s L s_L=L\mathcal U_L-t\mathcal U_t$, or
\begin{equation}
 t\partial_t H=L\partial_L P .
 \label{eq:def-exact}
\end{equation}
On the germ with $S(0)=B_0$ we have $P(0,L)=0$ and hence $H(t,0)=H(0,0)=0$. The one form $P\,dt/t+H\,dL/L$ therefore has a holomorphic primitive $F$ with $F(0,0)=0$, which solves Eq.~\eqref{eq:Fpde} identically. For generic $B_0$ the unique formal series solution is thus the Taylor series of this primitive, and its identification with the fused NS normalization uses Appendix~\ref{app:fusion}. If a divisor~\eqref{eq:denominator} vanishes while the monodromy remains nonresonant ($2B_0\notin\mathbb Z$), the apparent pole in an individual coefficient is removable because the primitive depends analytically on $B_0$.

\paragraph{Analytic normal form on an annulus.}
We first record a general two variable factorization used both in the Laurent recursion below and in the near extremal overlap of Appendix~\ref{app:matching-bound}. Consider a traceless system $\mathcal D W=[D_*+E(z_1,z_2)]W$, where $\mathcal D=z_1\partial_{z_1}-z_2\partial_{z_2}$, $g_0=z_1z_2$, $D_*=\diag(B_*,-B_*)$ with $2B_*\notin\mathbb Z$, and $E$ is holomorphic in a bidisk around $(z_1,z_2)=(0,0)$ with $E(0,0)=0$. Let $\Pi$ project a double power series onto the diagonal entries of its monomials $z_1^j z_2^j=g_0^j$. We seek a fundamental matrix
\begin{equation}
 (I+V(z_1,z_2))\,z_1^{D_*+\Lambda(g_0)},\qquad \Pi V=0,\qquad
 \Lambda=\Pi\Lambda,\quad \Lambda(0)=0 .
 \label{eq:normal-annulus}
\end{equation}
The conjugation equations are equivalent to
\begin{align}
 \Lambda&=\Pi[E(I+V)],\notag\\
 V&=(\mathcal D-\operatorname{ad}_{D_*})^{-1}(1-\Pi)
       [E(I+V)-V\Lambda] .
 \label{eq:contraction}
\end{align}
We have $\Pi(V\Lambda)=0$, and on the complementary subspace the divisors of $\mathcal D-\operatorname{ad}_{D_*}$ are nonzero integers or $j-k\pm2B_*$, with uniformly bounded inverses on smaller parameter neighborhoods. Equipped with the sum of matrix norms of coefficients weighted by the corresponding powers of the polydisk radii, the space forms a Banach algebra in which the norm of $E$ vanishes as the radii shrink. Substituting the first equation into the second gives a contraction on a ball $\|V\|\leq C\|E\|$, yielding holomorphic $I+V$ and $\Lambda$. Taking the trace of the gauge equation gives $\mathcal D\log\det(I+V)=-\operatorname{tr}\Lambda$, so projecting onto equal powers forces $\operatorname{tr}\Lambda=0$ and hence $D_*+\Lambda=\diag(B_0,-B_0)$ with $B_0=B_*+O(g_0)$.

\paragraph{Rational coefficients at every positive order.}
On the annulus $|t|<|z|<1$ we select the Floquet solution
$\psi=z^{1/2+B_0}\sum_{n\in\mathbb Z}c_n(t)z^n$ with $c_0=1$. Since the two multipliers are distinct, the eigenline is holomorphic on a fixed circle. At $t=0$ it is the Frobenius solution of Eq.~\eqref{eq:Qzero}, so that the normalization is regular for small $t$. The Laurent expansion of $z^2Q$ gives the recurrence
\begin{align}
 0={}&[n(n+2B_0)+P]c_n+
 \sum_{j\geq1}[(j+1)\delta_t+U_t+P]t^j c_{n+j}\notag\\
 &+\sum_{j\geq1}\left[-s+\tfrac14-\tfrac{3j}4+
      \msw L\,\delta_{j1}-\tfrac14 L^2\delta_{j2}\right]c_{n-j}.
 \label{eq:laurent}
\end{align}
The order of the pole in $z$ at each order in $t$ is bounded by means of Eqs.~\eqref{eq:normal-annulus}--\eqref{eq:contraction} with $(z_1,z_2)=(z,t/z)$ and $g_0=t$. At fixed $L$ on a regular sheet, let $y=t/z$. The traceless Euler column $(z^{-1/2}\psi,z^{1/2}\psi')^{\mathsf T}$ has a coefficient matrix holomorphic in $(z,y)$ at the origin with eigenvalues $\pm B_0$ there, and the fixed simple multipliers force the continuous exponent correction $\Lambda(t)$ to vanish. Before normalization the selected solution therefore takes the form
\[
 z^{1/2+B_0}G(z,t/z),\qquad
 G(z,y)=\sum_{p,q\geq0}g_{pq}z^p y^q,\qquad g_{00}\ne0 .
\]
Dividing by $\sum_qg_{qq}t^q$ fixes $c_0=1$. Every monomial before division
has $n=p-q\geq-q$, and the division preserves this bound. Hence
$c_{n,k}=[t^k]c_n=0$ for $n<-k$.

In the term $t^jc_{n+j}$ the input index and order sum to $n+k$.
All other shifts in Eq.~\eqref{eq:laurent} leave this sum unchanged
or decrease it. Thus $-k\leq n\leq K-k$ is a closed set of inputs for
$P_1,\ldots,P_K$. At each order $k\ge1$ we first solve for the negative indices in increasing order. At $n=0$ the coefficient of $P_k$ is one, while $s_k$ multiplies only coefficients of negative index at order zero, which vanish, so that this equation determines $P_k$. We then use
\begin{equation}
 2S s_k=-U_t-\sum_{j=1}^k P_j-(k+1)\delta_t
             -\sum_{j=1}^{k-1}s_j s_{k-j}
 \label{eq:s-rec}
\end{equation}
and solve for the positive indices in increasing order. It follows that $F_k=P_k/k$ for every $k>0$ is rational in $(S,L)$ and hence in $w$. Through order $K$ the only parameter dependent divisors are $S$ and
$n(n+2B_0)$ for $0<|n|\leq K$. Both Floquet eigenlines give the same result, and the solution for $k=1$ reduces to Eq.~\eqref{eq:F1-closed}. Maintaining cumulative sums reduces the recursion to $O(K^3)$ operations and $O(K^2)$ storage. Derivatives with respect to $b$ are taken at fixed couplings and include the variation of $S$; once the endpoint on the conic is specified, no integration across a cut is needed.

\paragraph{Transport of a normalized Wronskian.}
We now identify each channel with a matrix element of the ODE. Let $E_\sigma$ be the projector onto the eigenvalue $-e^{2\pi\ii\sigma B_0}$ of $M_{0t}$, $\sigma=\pm1$. In the unit $z$ bases the two coefficients are
\begin{equation}
 C_\sigma^{(z)}=\frac{\Wr_z[E_\sigma\Phi_H^{(z)},\Phi_{\rm out}^{(z)}]}
                        {\Wr_z[\Phi_{\rm in}^{(z)},\Phi_{\rm out}^{(z)}]} .
 \label{eq:def-proj}
\end{equation}
The outgoing column is defined first in a sector where it decays; its continuation then fixes the channel, even though the complementary growing column is defined only up to a multiple of it. Let $\alpha=-\mathcal U_s$, so that $v=\alpha z+cz/(z-1)$. For the unit horizon and outgoing columns we write $\mathcal V\Phi=(v\partial_z-v_z/2+\chi)\Phi$, where compatibility and the boundary conditions force the additional terms $\chi$ to be scalars. Matching $z^{1/2-a_0}$ at zero and $e^{Lz/2}z^{-\msw}$ at infinity gives
\begin{equation}
 \chi_H=a_0(\alpha-c),\qquad
 \chi_{\rm out}=-cL/2+\alpha(\msw+1/2).
\end{equation}
After $\chi I$ is subtracted, the matrix acting on $(\Phi,\Phi_z)$ has the diagonal entries $-v_z/2$ and $v_z/2$, and $E_\sigma$ is transported covariantly. The logarithmic derivative of the numerator in Eq.~\eqref{eq:def-proj} along $\mathcal V$ is therefore $\chi_H+\chi_{\rm out}$, while the denominator is proportional to $L$. Converting with $C_\sigma^{(z)}=(-t)^{1/2-a_0-\msw}C_\sigma^{(u_r)}$ yields
\begin{equation}
 \mathcal V\log C_\sigma^{(u_r)}
      =\msw-\tfrac12+t a_0-cL/2 .
 \label{eq:def-norm}
\end{equation}
For the ODE primitive, differentiation at fixed $(t,L)$ gives
\begin{equation}
 \mathcal V F_{\msw}=-cL,\qquad
 \mathcal V F_{a_0}=-2ta_0,\qquad
 \mathcal V D=2B_0+\mathcal U_s .
\end{equation}
For instance, $\mathcal V D=(1+\mathcal U_s)P_{B_0}-\mathcal U_s H_{B_0}$, with total derivatives on the graph. Together with $\mathcal V\ell_\Lambda=1$ these relations show that $\mathcal N$ and $\mathcal N X$ each obey Eq.~\eqref{eq:def-norm}.

\paragraph{Matching at weak coupling.}
A transport equation in two variables determines its solution only up to a first integral. To fix it, we show that both sides are holomorphic at the corner $t=L=0$ once the same leading powers are removed. We use the variables $(z,t/z)$ at small $z$ and $(1/z,Lz)$ at large $z$; in the traceless Euler column $(z^{-1/2}\psi,z^{1/2}\psi')$, the coefficient matrices are holomorphic in each pair and in the remaining small parameter, with central eigenvalues $\pm B_0$ and $\pm b$, respectively. At the outer corner $L=0$, $H(t,0)=0$ implies $s+P=B_0$, so $z^2Q\to B_0-B_0^2$ even for small fixed $t$; enclosing the apparent point in a positively oriented $z$ loop multiplies the scalar monodromy by $-1$, turning $-e^{2\pi\ii\sigma B_0}$ into $+e^{2\pi\ii\sigma B_0}=-e^{2\pi\ii\sigma b}$. Applying Eqs.~\eqref{eq:normal-annulus}--\eqref{eq:contraction} to the outer pair $(\zeta_1,\zeta_2)=(1/z,Lz)$ (with $g_0=L$ and $-z\partial_z=\zeta_1\partial_{\zeta_1}-\zeta_2\partial_{\zeta_2}$), on each annulus the two multipliers are fixed and distinct, so the continuous exponent corrections vanish.

At fixed $z/t$, the unit horizon column contributes $t^{-a_0-\sigma B_0}$ to the $\sigma$ component in the $z$ basis, while at fixed $Lz$ the outgoing solution carries $L^{\msw}$ from its normalization and contributes $L^{\msw+1/2-\sigma b}$ to the opposite component at an exterior cut. The remaining data are holomorphic: at the inner cut by the Frobenius expansion in $z/t$, at the outer cut by locally uniform Volterra contraction on a common decay ray (where the scaled equation has fixed exponential type, coupling independent Coulomb power, and an integrable $O((Lz)^{-2})$ remainder), and between cuts by regular continuation avoiding $z=1$. Dividing by the Wronskian at infinity and converting to $u_r$ yields, with phases on the chosen lift,
\begin{equation}
 C_\sigma^{(u_r)}=t^{\msw-1/2-\sigma B_0}L^{\msw-1/2-\sigma b}
                         \,\mathcal C_\sigma(t,L),
 \qquad \mathcal C_\sigma\ \text{holomorphic}.
 \label{eq:def-leading}
\end{equation}
Evaluating the leading constant on $t,L>0$, $z=-tu_r<0$ and continuing, the inner bridge gives $\Hc(-a_0,\sigma B_0;a_t)$ while Eq.~\eqref{eq:Kexact}, after removing the leading powers of $L$, supplies $\Gamma(2B_0)/\Gamma(\msw+B_0)$ for $\sigma=+$ and $-2B_0\Gamma(1-2B_0)/\Gamma(1+\msw-B_0)$ for $\sigma=-$ (with $S+L/2-B_0=(B_0-\msw)L/(2B_0)+O(L^2)$ providing the extra outer power); their products match the weak coupling constants of $\mathcal N$ and $\mathcal N X$ identically.

Consider, for either channel in which these constants are nonzero, the quotient of the two sides. It is holomorphic, equals one at the corner, and is annihilated by $\mathcal V$. Its lowest nonconstant homogeneous terms would be multiplied by $(1-2B_0)i+2B_0 k$ on $t^i L^k$, none of which vanishes for generic $B_0$. The quotient is therefore identically one, and analytic dependence on $B_0$ extends the equality to regular nonresonant exceptional divisors. This local identification proves $C_+^{(u_r)}=\mathcal N$ and $C_-^{(u_r)}=\mathcal N X$ on common analytic continuations of the bases and the accessory graph from weak coupling.

\subsection{Angular duality at first order}
\label{app:angular-identity}

Here we prove that the first order mass derivatives $(\delta_{\rm e}^2)'(0)$ and $(\delta_{\rm o}^2)'(0)$ of the two extremal dipole throat indices in Eq.~\eqref{eq:delta-split} are opposite. At the extremal synchronous point $a=1$, $\omega=\mphi/2$ ($\mphi\geq1$), write $x=\mu^2$, $u=\nu$, $y=\cos\theta$, $p=1-y^2$, and $q_\theta=1-u^2y^2$. Then $\sigma=\omega(1+u^2)$, $K_\theta=\omega(1+y^2)$, and Eq.~\eqref{eq:angular} reads
\begin{equation}
 q_\theta\frac{d}{dy}\left(\frac{p}{q_\theta}S_\theta'\right)
 -\left[\frac{K_\theta^2}{p}+\frac{2-q_\theta}{q_\theta}\frac{\sigma}{u}-\frac{q_\theta x}{u^2}\right]S_\theta=0.
\end{equation}
Introducing
\begin{equation}
 V=\frac{pS_\theta'-(\sigma/u)yS_\theta}{\omega q_\theta},\qquad Y=\begin{pmatrix}S_\theta\\ V\end{pmatrix}
\end{equation}
removes the apparent poles at $q_\theta=0$ identically (using $(y/q_\theta)'=(2-q_\theta)/q_\theta^2$) and yields the traceless first order system $Y'=\mathsf L(u,x)Y$ with
\begin{equation}
 \mathsf L(u,x)=\frac{\omega}{p}
 \begin{pmatrix}
 (u+u^{-1})y & 1-u^2y^2\\[2pt]
 1-u^{-2}y^2-xp/(\omega^2u^2) & -(u+u^{-1})y
 \end{pmatrix}.
 \label{eq:L-angular}
\end{equation}
Because $\mathsf L$ is analytic across $q_\theta=0$, the odd vector eigenfunction ($|u|>1$) is regular there. At $y=\pm1$, the residue matrix of $\mathsf L$ has eigenvalues $\pm\omega=\pm\mphi/2$ independent of $u$ and $x$, so any regular eigenfunction obeys $Y(y)=O((1-y^2)^{\mphi/2})$ as $y\to\pm1$. Moreover, $\mathsf L(-y)=-\sigma_3\mathsf L(y)\sigma_3$ with $\sigma_3=\diag(1,-1)$, so regular eigenfunctions split into definite equatorial parities obeying $V(0)=0$ (even $S_\theta$) or $S_\theta(0)=0$ (odd $S_\theta$).

At $x=0$, let $J_s=\left(\begin{smallmatrix}0&1\\ 1&0\end{smallmatrix}\right)$. The massless coefficient matrix satisfies the duality symmetry $J_s\mathsf L(-1/u,0)J_s=\mathsf L(u,0)$, so massless roots occur in dual pairs $u_{\rm e}(0)=u$, $u_{\rm o}(0)=-1/u$, with $J_s$ reversing equatorial parity since $J_s\sigma_3=-\sigma_3J_s$. With the polynomial matrix $K(y)=-(y/\omega)\left(\begin{smallmatrix}0&u^2\\ u^{-2}&0\end{smallmatrix}\right)$, one verifies the first order gauge identity
\begin{equation}
 \mathsf L_x(u,0)+J_s\mathsf L_x(-1/u,0)J_s-\frac{1+u^2}{\omega}\mathsf L_u(u,0)
 =\partial_y K+\big[K,\mathsf L(u,0)\big].
 \label{eq:angular-gauge-identity}
\end{equation}

Let $Y(y)$ be the regular eigenfunction at a simple massless root $u=u_{\rm e}(0)$, and set $\Omega_J=\left(\begin{smallmatrix}0&1\\ -1&0\end{smallmatrix}\right)$. Since $\operatorname{tr}\mathsf L=0$, $(Y^{\mathsf T}\Omega_J)'=-Y^{\mathsf T}\Omega_J\mathsf L(u,0)$. For any first order perturbation $\delta\mathsf L$ preserving regularity at $y=\pm1$, integrating $(Y^{\mathsf T}\Omega_J\delta Y)'=Y^{\mathsf T}\Omega_J\,\delta\mathsf L\,Y$ over $[-1,1]$ gives the solvability condition $\int_{-1}^{1}Y^{\mathsf T}\Omega_J\,\delta\mathsf L\,Y\,dy=0$, because $Y^{\mathsf T}\Omega_J\delta Y=O((1-y^2)^{\mphi})\to0$ at $y=\pm1$ for every $\mphi\geq1$. Applying this to the even branch ($\delta\mathsf L_{\rm e}=\mathsf L_x(u,0)+\nu_{\rm e}'(0)\mathsf L_u(u,0)$) and to the $J_s$ conjugated odd branch ($\delta\mathsf L_{\rm o}=J_s\mathsf L_x(-1/u,0)J_s+u^2\nu_{\rm o}'(0)\mathsf L_u(u,0)$, since $d(-1/u)/du=+u^{-2}$), adding the two conditions, and substituting Eq.~\eqref{eq:angular-gauge-identity} gives
\begin{equation}
 \left[\nu_{\rm e}'(0)+u^2\nu_{\rm o}'(0)+\frac{1+u^2}{\omega}\right]
 \int_{-1}^{1}Y^{\mathsf T}\Omega_J\,\mathsf L_u(u,0)\,Y\,dy
 =-\Big[Y^{\mathsf T}\Omega_J K Y\Big]_{-1}^{+1}=0,
\end{equation}
where the boundary term vanishes because $K(y)$ is smooth at $y=\pm1$ and $Y=O((1-y^2)^{\mphi/2})$. Simplicity of the massless root ensures the integral multiplying the bracket is nonzero, yielding
\begin{equation}
 \nu_{\rm e}'(0)+u^2\nu_{\rm o}'(0)=-\frac{1+u^2}{\omega}.
 \label{eq:nu-sum-identity}
\end{equation}
Differentiating $\delta^2=\mphi^2-\tfrac14+\omega(u^{-1}-u)-(1+u^2)x/u^2$ at $x=0$ on both branches and summing yields
\begin{equation}
 (\delta_{\rm e}^2)'(0)+(\delta_{\rm o}^2)'(0)
 =-\frac{1+u^2}{u^2}\Big[\omega\big(\nu_{\rm e}'(0)+u^2\nu_{\rm o}'(0)\big)+(1+u^2)\Big]=0,
\end{equation}
so the derivatives of the two positive indices are opposite whenever $\delta_M\ne0$.

\section{Numerical tests and analytic bounds}
\label{app:methods}

\subsection{Angular roots and radial propagation}
\label{app:solvers}

We compute angular eigenvalues spectrally in a basis of associated Legendre functions~\cite{Dolan:2018dqv,Percival:2020skc} and verify branch selection with a regular two component Frobenius system valid at arbitrary spin. With $y=\cos\theta$, $p=1-y^2$, $s=\sigma/\nu$, $D_\theta=\mphi-a\omega$, and $x=\mu^2$, let $V_\theta=(p S_\theta'-s y S_\theta)/q_\theta$, where the prime denotes $\partial_y$; this component equals $\omega V$ in the special case of Eq.~\eqref{eq:L-angular}. Equation~\eqref{eq:angular} gives
\begin{equation}
 p\frac{d}{dy}\binom{S_\theta}{V_\theta}=
 \mathsf L(y)\binom{S_\theta}{V_\theta},\qquad
 \mathsf L(y)=\begin{pmatrix}
 s y & 1-a^2\nu^2 y^2\\
 D_\theta^2-(\omega/\nu)^2y^2-xp/\nu^2 & -s y
 \end{pmatrix}.
 \label{eq:ang-regular}
\end{equation}
This follows from $K_\theta^2-s^2y^2=q_\theta[D_\theta^2-(\omega/\nu)^2y^2]$, and the system has no pole where $q_\theta=0$. At $x=0$ the map $(S_\theta,V_\theta)\mapsto(V_\theta,D_\theta^2 S_\theta)$ interchanges the parities and gives the dual eigenvalue $\omega/(c\nu)$ used in Sec.~\ref{sec:resolution}.

For the Frobenius calculation let $t_y=1-y$, $m=|\mphi|$, $\mathsf L(1-t_y)=L_0+L_1t_y+L_2t_y^2$, and expand the column as $t_y^{m/2}\sum_{j\geq0}Y_j t_y^j$. We start with $Y_{-1}=0$ and $Y_0=(q_\theta(1),-s-m)^{\mathsf T}$ or another nonzero eigenvector of $L_0$ for $-m$. For $j\geq1$,
\begin{equation}
 [(2j+m)I+L_0]Y_j=[(j-1+m/2)I-L_1]Y_{j-1}-L_2Y_{j-2}.
 \label{eq:ang-rec}
\end{equation}
The determinant of the matrix on the left is $4j(j+m)$, and the nearest other singularity lies at $t_y=2$, placing the equator $t_y=1$ inside the disk of convergence. We impose $V_\theta(0)=0$ for even $S_\theta$ and $S_\theta(0)=0$ for odd $S_\theta$. Because truncated spectral matrices can occasionally admit spurious roots at high spin that disappear at larger matrix size, we initialize the real frequency branches by Frobenius shooting and cross check them against the spectral matrix. Evaluated through $j=84$, Eq.~\eqref{eq:ang-rec} keeps normalized equatorial residuals below $10^{-11}$ across all checked transverse roots.

For outgoing modes we match the ingoing and outgoing radial columns along the ray $\arg[q(r-r_+)]=\pi/2$, and for bound modes along the positive real axis. We extract $A_{\rm in}=\Wr_r[R_{\rm out},R_H]/\Wr_r[R_{\rm out},R_{\rm in}]$ and convert it with Eq.~\eqref{eq:amplitude-conversion}. Refining the multiprecision Taylor integration of Eq.~\eqref{eq:system} (increasing working precision from $40$ to $52$ digits at higher radial and angular orders) keeps the benchmark QNM frequencies stable well below $10^{-26}$.

For Table~\ref{tab:offpole} we propagate around $r=1+1.42e^{\ii\theta}$ counterclockwise and use $b=1-\arccos(\operatorname{tr}M_{0t}/2)/(2\pi)$. The scalar path to $L_*$ bends as $L/L_*=\tau-\ii\sin[\pi(\tau-0.01)/0.99]$ for $0.01\le\tau\le1$ after a short straight segment. The endpoints in $w$ for bent and straight paths are $-12.98161+5.80912\ii$ and $0.40228-0.59011\ii$. At this and neighboring off pole frequencies, multiprecision centered differences match both projected ODE channels [Eq.~\eqref{eq:def-proj}] to better than $5\times10^{-9}$ at $N_t=20$ and $2\times10^{-20}$ at $N_t=48$.

Near extremality we store $g$ and $\epsilon=g^2/[4(1+\sqrt{1-g^2/4})]$ separately, propagate $(R,\Delta R')$, and write $K_r=g\vp/2+\omega(r-r_+)(r+r_+)$ so that the detuning is retained even when $1-\epsilon$ rounds to unity.

For Table~\ref{tab:joint}, increasing the angular truncation from $24$ to $36$ harmonics while tightening the coupling cutoff and transport tolerances shifts $\epsilon_{14}$ and $C_{14}$ by less than $2\times10^{-12}$, while radial refinement preserves both reference values to $10^{-15}$. Decomposing $C_{14}-C_*=[\Delta P_{14}(\epsilon_{14})-\Delta P_{\rm rad}(\epsilon_{14})]+[\Delta P_{\rm rad}(\epsilon_{14})-\Delta P_{\rm rad}(\epsilon_*)]$ yields $+1.2\times10^{-12}$ for the fixed spin absorption error and $-4.66\times10^{-10}$ for the spin offset shift. At leading order the corresponding split of $C_0-C_*$ is $+2.95\times10^{-3}$ for the fixed spin absorption error and $+1.10\times10^{-2}$ for the spin offset shift, and replacing $v=1$ with the exact carrier detuning $v_c\simeq1.022$ at the predicted crossing lowers $C_0$ only to $0.02398$ ($86.9\%$ above $C_*$).

For Eq.~\eqref{eq:Xi-def} we extract the $x$ derivatives of $\vp$ by Cauchy circle Fourier projection at fixed $\ln\epsilon$ and cross check them against direct linear response differentiation of the coupled radial and angular residuals $\mathbf R(\vp,\nu;x)=0$, solving $\partial_{(\vp,\nu)}\mathbf R\,(\vp',\nu')^{\mathsf T}=-\partial_x\mathbf R$ at $x=0$. Interpolating near the first zero gives $\chi_1(0)=0.99629500280$, with both methods agreeing to better than $10^{-12}$ on $\chi_1(0)$, $\Xi(0.998)$, and Eq.~\eqref{eq:crossing-real-split}.

\subsection{Real waves and simultaneous crossings}
\label{app:scatter-checks}

For Fig.~\ref{fig:scattering}, we independently check the flux decomposition by transporting the fundamental matrix around circles $r=1+R e^{\ii\theta}$ ($R=0.82,1.21$) and projecting the horizon and exterior waves onto both eigenlines over $0\le M\mu\le0.30$, $\epsilon=0.002,10^{-4}$, and $-0.25\le v\le2$ (initializing the SW $u_0$ solver from $b=-1/2+\ii\delta$). The contour radius dependence, the deviations from Eq.~\eqref{eq:exact-moduli}, and the discrepancies with direct absorption calculations are all below $10^{-13}$. Across the six channels of Fig.~\ref{fig:scattering}(a), the maximum SW absorption error drops from $4.07\times10^{-4}$ at order $2$ to $1.06\times10^{-12}$ at order $12$, with $|\mathcal J_{\rm SW}-\mathcal J_{\rm proj}|<10^{-11}$.

For real $\omega$, we integrate the ingoing wave outward by Taylor series to $r-r_+=100$, project onto the asymptotic radiation basis, and verify flux conservation against the reflected power. Simultaneous $\gamma_p=1/2$ modes are located by refining the limiting $(u,\lambda)$ directly against both complex radial conditions. Under angular, Taylor order, and outer radius refinement, and in independent multiprecision checks at fixed $(M\mu,\epsilon)$ (using up to $\sim260$ digits for the smallest gaps in Table~\ref{tab:half}), both damping rates and absorbed fractions remain stable to better than $10^{-13}$.

For Fig.~\ref{fig:wide}(b), we evaluate the wide band averages in the logarithmic detuning variable $d=\pm W e^{-z}$ by composite Gauss--Legendre quadrature. Refining the quadrature grid, starting point, propagation orders, and outer matching radius shifts the integrated fractions by less than $10^{-11}$, while flux conservation holds to better than $10^{-13}$ at the quadrature nodes.

\subsection{Continuation and analyticity of the three lifts}
\label{app:trace-lifts}

\paragraph{Contour extension across root collisions.}
To continue the symmetric combinations~\eqref{eq:cluster} through collisions of the accessory roots, set $c=1-\lambda t$ and $\delta_t=1/4-a_t^2$, and impose apparency through $u_t=U(\lambda,s)=c(a_0^2-s^2+L^2/4-\msw L)-\delta_t/c$, so the accessory roots solve $T(\lambda,s)=\operatorname{tr}M_{0,\lambda t}+2\cos(2\pi\beta)=0$. For $c\lambda tL\ne0$ we fix a local branch of $\log\lambda$, a loop around $0$ and $\lambda t$ that excludes $1$, a common exterior path, and a regular radiation sector. With regular data at the horizon, the boundary columns and the monodromy are then holomorphic. For $2\beta\notin\mathbb Z$ we define
\begin{align}
 \zeta_\sigma&=-e^{2\pi\ii\sigma\beta},\qquad E_\sigma=(M_{0,\lambda t}-\zeta_{-\sigma}I)/(\zeta_\sigma-\zeta_{-\sigma}),\notag\\
 W_\sigma&=\Wr_z[E_\sigma\Phi_H^{(z)},\Phi_{\rm out}^{(z)}],\qquad
 Y(\lambda,s)=\lambda^{-2(\beta+j_{\min})}W_-/W_+ .
 \label{eq:cluster-extension}
\end{align}
The matrices $E_\sigma$ extend analytically away from $T=0$ and act as projectors on $T=0$, where $Y$ reduces to $Y_j$ on the common continuation. On fixed positively oriented contours $\Gamma$ isolating the roots with $T\ne0$ on $\Gamma$ and $W_+\ne0$ on and inside it, the residue theorem yields
\begin{equation}
 \mathcal I[f]=\frac{1}{2\pi\ii}\oint_\Gamma f(s)\frac{T_s}{T}\,ds,\qquad
 h_Y(v)=\mathcal I\!\left[Y(\lambda,s)\frac{p(v)-p(s)}{v-s}\right].
 \label{eq:cluster-contour}
\end{equation}
Because the divided difference is a polynomial and the power sums $\mathcal I[s^k]$ determine $p$, the coefficients of $p$ and $h_Y$ remain holomorphic when roots collide.

\paragraph{Regular first order matrix system.}
Writing locally (within this paragraph) $u=\lambda t$, $p_z=z(z-u)$, $D=\msw-1/2$, $W=s+L/2$, $A=(1-u)W-\msw$, $C=A^2-a_0^2u^2$, and $E=[C+2AD+u(D^2-a_t^2+a_0^2)]/(1-u)$, the system
\begin{equation}
 p_z F'=\begin{pmatrix}a&z-1\\ C+Ez&-a\end{pmatrix}F,
 \qquad a=A+Dz-Lp_z/2
 \label{eq:odd-matrix}
\end{equation}
gives Eq.~\eqref{eq:curve} at $t=u$, $u_t=U(\lambda,s)$ by elimination with $\psi=F_1/\sqrt{(z-1)/p_z}$. The square root preserves its sign around both horizons together, excluding $1$, and the system is regular at $1$. Specifically, the squared residue eigenvalues at $0$ and $u$ are $a_0^2$ and $a_t^2$ since $A^2-C=a_0^2u^2$ and $(A+Du)^2+(u-1)(C+Eu)=a_t^2u^2$, while the scalar projection has simple pole coefficient $a(1)/(1-u)+1/2+1/[2(1-u)]=s+1/2$ at $1$, double pole coefficient $-3/4$ with no logarithm, and $1/z$ coefficient $(D+1/2)L$ at infinity. These principal parts together with apparency yield Eq.~\eqref{eq:curve}.

\paragraph{Nonvanishing of the projected denominator and removability at $\lambda=0$.}
Consider a domain of $\lambda$ on which $|u|<r<1$ for a fixed radius $r$ (with $u=\lambda t$ and $t\ne0$), $\operatorname{Re}L>0$, and the exponents satisfy the nonresonance conditions
\[
 2\beta,\quad 2a_0,\quad \tfrac12+\sigma\beta+a_0\mp a_t,\quad \msw+\sigma\beta\notin\mathbb Z\qquad(\sigma=\pm1).
\]
We work in scalar normal form with base point $-r$ and take the recessive outgoing solution on the negative real ray at infinity. For $u\ne0$ we transport the ingoing solution out along the ray opposite $u$ to $|z|=r$, then along the circle to the base point, following the angle continuously from $u>0$, and denote the positive composite loop by $\mathsf M$. All statements about eigenlines below are on $T=0$.

First, neither projected horizon column can vanish. Otherwise the ingoing line is an eigenline of both the local monodromy at zero, with eigenvalue $-e^{-2\pi\ii a_0}$, and $\mathsf M$. Removing the based loop about zero from the composite loop gives a conjugate of the loop about $u$. Thus for some signs,
\begin{equation}
 -e^{2\pi\ii\sigma\beta}=e^{2\pi\ii(-a_0\pm a_t)} ,
 \label{eq:exclude-inner}
\end{equation}
which contradicts $\tfrac12+\sigma\beta+a_0\mp a_t\notin\mathbb Z$.

Second, the outgoing line cannot be a composite eigenline. A large positive loop acts by $-\mathsf M$ because the apparent point has monodromy $-I$. On the universal cover take consecutive recessive columns $F_0,G_1,F_2$ centered at $\arg(Lz)=\pi,2\pi,3\pi$, respectively, normalized with a continuous logarithm. The $F$ columns have asymptotic $e^{Lz/2}z^{-\msw}$ and $G_1$ has $e^{-Lz/2}z^{\msw}$. The adjacent Wronskians, evaluated on the common oscillatory rays, satisfy
\begin{equation}
 \Wr_z[F_0,G_1]=\Wr_z[F_2,G_1]=-L .
\end{equation}
For the boundary asymptotics put $x=Lz$, $\sigma=\pm1$, and remove $f_\sigma=e^{\sigma x/2}z^{-\sigma\msw}$ from the scalar wave. The quotient $w$ obeys $(f_\sigma^2 w')'=f_\sigma^2 O(x^{-2})w$, with derivatives in $x$. In $\sigma\operatorname{Re}x\le0$ integrate to infinity along $y=x-\sigma\tau_r$, $\tau_r\ge0$, where $|f_\sigma(y)/f_\sigma(x)|^2\le C e^{-\tau_r}(1+\tau_r)^{2|\msw|}$ and $|y|^2\ge|x|^2+\tau_r^2$; integrating once bounds $w'$ by $C|x|^{-2}\|w\|_\infty$, and integrating again yields a Volterra operator of norm $O(|x|^{-1})$, so contraction at large $|x|$ gives $w=1+O(|x|^{-1})$ up to the oscillatory edges. If the outgoing line were invariant, the continued $F_0$ would be proportional to $F_2$; the Wronskian identity forces equality, so returning to the original logarithm yields multiplier $e^{-2\pi\ii\msw}$, which would require $\msw+\sigma\beta\in\mathbb Z$, contradicting nonresonance.

These two exclusions imply $W_\pm\ne0$ at every root for $u\ne0$, so near each $\lambda$ we can choose small disjoint contours around the distinct roots on which and inside which $W_+$ stays nonzero, as required by Eq.~\eqref{eq:cluster-contour}. When $u$ winds counterclockwise once, the path back to the base point acquires one clockwise loop, changing the horizon column by $\mathsf M^{-1}$ (up to a common scalar) while leaving the exterior column fixed; thus $W_-/W_+$ picks up the factor $e^{4\pi\ii\beta}$, canceled by $\lambda^{-2(\beta+j_{\min})}$ in Eq.~\eqref{eq:cluster-extension} (after relabeling any permuted roots on the trace curve).

At $u=0$ the three regular branches selected in Sec.~\ref{sec:lifts} use $B_j=\beta+j$ and $\operatorname{Re}S_j>0$. The same nonresonance conditions keep the Gamma factors in $\Hc(-a_0,B_j;a_t)$ and $K_+^{\rm exact}$ [Eq.~\eqref{eq:Kexact}] finite and nonzero, and the denominator $S_j+L/2+B_j$ cannot vanish (since the conic equation would then force $L(\msw+B_j)=0$). The regular inner annulus and the outer Whittaker solution then give the holomorphic factors of Eq.~\eqref{eq:strip-lifts}, with nonnegative integer powers $2(j-j_{\min})$, so the apparent singularity at $\lambda=0$ is removable. Consequently, whenever this cluster of roots of $T(\lambda,s)=0$ remains isolated inside a fixed contour $\Gamma$ on such a domain, the coefficients of $p$ and $h_Y$ are holomorphic there.

\paragraph{Numerical trace transport and convergence.}
Let $\tau(\lambda,s)=\operatorname{tr}M_{0,\lambda t}$ with $u_t=U(\lambda,s)$, and set $\tau_*=\tau(1,\varsigma)$ at the direct integration odd mode. Starting from the three conic roots with positive real part at $\lambda=0$, we follow $\tau(\lambda,s)=\tau_*$ by propagating Eq.~\eqref{eq:odd-matrix} and refining $s$ at each step. For each branch point $\lambda_k$ in Eq.~\eqref{eq:three-points}, we go straight to $\lambda_k-0.035\,\ii$, circle $\lambda_k$ once counterclockwise at radius $0.035$, and retrace the straight segment. At the order $40$ solutions of $p=p'=0$, direct trace transport gives $|T|,|T_s|<10^{-24}$ with $|T_{ss}|>78$ and $|T_\lambda|>0.37$, and reproduces the permutations reported in Sec.~\ref{sec:lifts}. Along the lower half plane path $\lambda=y-\ii y(1-y)/2$ ($0\le y\le1$), the $+1$ lift connects continuously to $\varsigma$. Continuing the discriminant $\prod_{j<k}(s_j-s_k)^2$ around $|\lambda|=1.05$ yields a winding number of $3$, matching the three simple branch points. Together, these numerical continuations support the root isolation assumption used above.

Solving Eq.~\eqref{eq:cluster-use} at $a/M=0.99$, $M\mu=0.4$ yields the frequency errors $M|\omega_{\rm SW}-\omega_{\rm dir}|$ (distinct from the mode equation residuals plotted in Fig.~\ref{fig:integer-lifts}(a)):
\begin{equation}
\setlength{\arraycolsep}{5pt}\renewcommand{\arraystretch}{1.2}\begin{array}{c|ccccc}
 N_t&8&12&16&20&24\\ \hline
 \text{Taylor}&4.95\times10^{-9}&8.04\times10^{-13}&5.20\times10^{-16}
 &3.37\times10^{-19}&2.36\times10^{-22}\\
 \text{Pad\'e}&2.88\times10^{-10}&3.59\times10^{-15}&4.18\times10^{-20}
 &9.69\times10^{-25}&1.72\times10^{-29}
\end{array}
\label{eq:compare-sums}
\end{equation}
The Taylor sum reaches $1.38\times10^{-28}$ at order $32$. 

\subsection{Uniform control of the near extremal matching error}
\label{app:matching-bound}

Fix a compact set of $\vp$ around a simple fundamental root on a simple angular branch ($\nu=\nu_0+O(g)$ uniformly) with $q_0\neq0$, $\delta>0$, and nonresonant horizon exponents. Let $z_r=r-r_+$ and $U=z_r^{1/2}(R,z_r\partial_{z_r} R)^{\mathsf T}$. Across the overlap region $Yg\leq z_r\leq\eta$ ($Y\gg1$, $\eta\ll1$), Eq.~\eqref{eq:radial} takes the form
\begin{equation}
 \frac{dU}{d\ln z_r}=(A_*+E)U,\qquad
 A_*=\begin{pmatrix}1/2&1\\ -(1/4+\delta^2)&-1/2\end{pmatrix},\qquad
 \|E\|\leq C(z_r+g/z_r+g).
 \label{eq:overlap-transfer}
\end{equation}
Because $A_*$ has purely imaginary eigenvalues $\pm\ii\delta$, its propagator and inverse stay uniformly bounded on positive real $z_r$. Variation of constants in this basis yields the uniform overlap estimate $C_1(\exp[C'(\eta+Y^{-1}+g|\ln g|)]-1)$ on the compact $\vp$ set.

At fixed $Y$, we rescale the horizon solution~\eqref{eq:physical-bases} to the $u_r=(r-r_+)/g$ normalization, $g^{\ii\vp/2}R_H\sim u_r^{-\ii\vp/2}$; this nonvanishing analytic factor cancels from both the mode condition $A_{\rm in}=0$ and the reflection ratio $A_{\rm out}/A_{\rm in}$. The rescaled solution at $z_r=Yg$ converges locally uniformly in $\vp$ to the near region hypergeometric solution, while at fixed $\eta$ continuing back from a decaying outgoing ray shows that the outgoing solution at $z_r=\eta$ converges locally uniformly to the extremal Whittaker solution. Removing the common factor $g^{1/2}$ from the two near region Euler coefficients leaves the unit modulus conversion factors $g^{\pm\ii\delta}$. Matching in this Euler basis and sending $g\to0$ before $Y\to\infty$ and $\eta\to0$ establishes that Eq.~\eqref{eq:nonlinear-inverse} carries a locally uniform $o(1)$ additive error.

To invert $f_\delta(\zeta)=s$ analytically on the closed phase disk, take $0<\delta\leq1/2$ and $\mphi,m'\ge1$. Then $\varrho_s^2=e^{-2\pi\delta}C_{\mphi}(\delta)C_{m'}(\delta)$, and differentiating at fixed $\mphi$ and $m'$ gives $\partial_\delta(-\ln\varrho_s)\ge K=\pi[1+2\tanh(\pi/2)]$. In the rectangle $Q_n=\{\zeta=a+\ii y:|a+n|<1/2,\ -\delta<y<1\}$ ($n\ge0$ an integer), $f_\delta$ has no poles and a single simple zero at $-n$. Its modulus equals unity on $y=-\delta$. On the other edges,
\[
 -\ln|f_\delta|=\int_y^{y+2\delta}\operatorname{Im}\psi(a+\ii t)\,dt,\qquad
 \operatorname{Im}\psi(a+\ii t)=\sum_{k\ge0}\frac{t}{(k+a)^2+t^2}.
\]
The integrand is nonpositive for $t\le0$. For $t>0$ it is bounded by the sum over all integers, which is $\pi\tanh(\pi t)$ on the vertical edges and at most $\pi\coth\pi$ on the top edge. Therefore
\begin{equation}
 \inf_{\partial Q_n}|f_\delta|\ge e^{-2\pi\delta\coth\pi}>e^{-K\delta}\ge\varrho_s .
 \label{eq:rect-bound}
\end{equation}
By Rouch\'e's theorem, $f_\delta(\zeta)=s$ has a unique simple root $Z_{\delta,n}(s)$ in $Q_n$, holomorphic on a neighborhood of $|s|\le\varrho_s$.

Equation~\eqref{eq:rect-bound} puts the simple fundamental roots in a compact nonresonant set for both polarizations and a small closed interval of real squared masses. On sufficiently small circles around the roots, $|f_\delta(\zeta)-s|$ has a common positive lower bound by compactness. The fixed cut estimates are uniform there since the angular roots are simple and $\delta$ stays away from zero. Rouch\'e's theorem therefore transfers the roots to the exact equation uniformly in phase and mass. On these contours the incoming coefficient stays away from zero after removal of the common $g^{1/2}$ and the horizon normalization. Cauchy integration transfers the residue in scaled frequency as well, with normalization fixed by Eq.~\eqref{eq:Kexact}.

\paragraph{Analytic factorization in the overlap.}
To estimate the matching error and its mass derivative we apply the annulus normal form of Appendix~\ref{app:deform}. Fix a nonresonant Euler pair $\pm B_*$ with $2B_*\notin\mathbb Z$, a simple angular root, $Q_r(1)\ne0$ at the limit, a nonzero radiation momentum, and a compact local patch in $\vp$ where the selected horizon solution is regular in the parameters. Set $w_r=g/z_r$ and retain $x=(M\mu)^2$ in the remainder of this factorization. Multiply the vector $U$ in Eq.~\eqref{eq:overlap-transfer} by
\[
 \left[(1+w_r)Q_r(r_+)/Q_r(r)\right]^{1/2}.
\]
The resulting system in $\ln z_r$ is traceless by the weighted Wronskian. Its matrix is holomorphic in a bidisk around $(z_r,w_r)=(0,0)$ after replacing $g=z_r w_r$. In particular, $\Delta=z_r^2(1+w_r)$ and $K_r=z_r[w_r\vp/2+\omega(2r_++z_r)]$ remove the apparent small denominators. A constant, locally holomorphic basis transformation puts the matrix into the form $D_*+E(z_r,w_r)$ with $D_*=\diag(B_*,-B_*)$ and $E(0,0)=0$. Setting $(z_1,z_2)=(z_r,w_r)$ and $g_0=g$ in Eqs.~\eqref{eq:normal-annulus}--\eqref{eq:contraction} yields holomorphic $I+V(z_r,w_r)$ and $\Lambda(g)=\diag(B_0-B_*,-B_0+B_*)$ with $B_0=B_*+O(g)$. The factor $z_r^{1/2}$ in $U$ restores the minus sign of Eq.~\eqref{eq:neg-trace} for the physical column, identifying the local exponent by continuation from $B_*$.

The cuts $z_r=gY$ and $z_r=\eta$ lie inside the bidisk for fixed sufficiently large $Y$, small $\eta$, and sufficiently small $g$, where the near data normalized in $Y$ and the far data at $\eta$ are holomorphic by the regular Frobenius and radiation constructions above. Stripping the common near normalization $g^{1/2}$ and expanding the Wronskian in the two columns of Eq.~\eqref{eq:normal-annulus} produces two terms carrying $g^{\mp B_0}$ times holomorphic coefficients. Their limiting values are the Frobenius connections of the near and far problems, since the gauges at $z_r=0$ and $w_r=0$ reduce to the regular local series normalized by $I+V(0,0)=I$. Taking their ratio yields $X=K(g,x,\vp)g^{2B_0}$ with $K$ holomorphic wherever the reference channel is nonzero. This establishes Eq.~\eqref{eq:regularK} directly from the radial ODE, while Appendix~\ref{app:deform} identifies the same two projections with the quiver connection formula on common regular continuations from weak coupling.

For $B_*=\ii\delta(x)$ and real $x$ the leading phase has unit modulus. Let $L_g=1+|\ln g|$. On compact neighborhoods of the simple limiting poles, replacing $K,B_0$ by $K(0,x,\vp),B_*(x)$ at fixed $g$ in this factorization changes $X$ by $O(gL_g)$ and its $x$ derivative by $O(gL_g^2)$, since each derivative of the leading phase brings down at most one logarithm; a $\vp$ derivative preserves these bounds by Cauchy's estimate because $B_*$ is independent of $\vp$. Implicit differentiation at a uniformly simple root then gives a scaled root error $O(gL_g)$ and a derivative error $O(gL_g^2)$, bounding the leading error in $\Xi$ by $O(gL_g^2)$. On compact real detunings the same factorization holds for $\mathcal J=-1/X$ by continuity at $v=0$, and $|\mathcal J_0|^2\le C_1 C_{m'}<1$ passes the $O(gL_g)$ error to Eq.~\eqref{eq:pole-to-power}.

\paragraph{Extrema of the Maxwell damping profile.}
To verify that $G(\theta)=G_p(\theta;0)$ has exactly two extrema in one period (Sec.~\ref{sec:reversals}), let $A=2\ii\delta_M$, $k(z)=\psi(A+z)-\psi(1+z)$, and $Z=Z_{\delta_M}$. For $|z|\le r\le0.14$ the digamma series gives
\[
 |k|\le\frac{|1-A|}{1-r}\left(1+\frac1{|A|-r}\right),
\]
where the second summand comes from the $j=0$ term and the remaining terms are bounded by a telescoping sum. At $r=0.04$ this gives $|k|<3.118$, and integrating $k$ yields $|f_{\delta_M}(z)|\ge|\Gamma(A)|r e^{-3.118r}$ on the circle $|z|=r$. Since $\varrho_s/|\Gamma(A)|<0.03185<r e^{-3.118r}$, Rouch\'e's theorem ensures $|Z|<r$. Applying Cauchy's estimate with the bound at $r=0.14$ gives $|k'|<38.02$ on the smaller disk, whence
\[
 |sZ''/Z'|=\left|\frac{z(2k+zk'+zk^2)}{(1+zk)^2}\right|<0.426,\qquad z=Z(s).
\]
Because $Z'$ does not vanish, the tangent $\ii sZ'$ turns monotonically through $2\pi$ along the phase circle, so its real part has exactly two simple zeros.

\paragraph{Uniform derivative bound in the inner and overlap regions.}
To establish the uniform $x$ derivative estimate of Sec.~\ref{sec:resolution} (where $d=\omega-1/2$ denotes the physical detuning in units $M=1$, $s_*=g+4|d|$, $\beta_s=g/s_*$, and $\varsigma=\operatorname{sgn}d$), set $y=z_r/s_*$, $D_y=y(y+\beta_s)$, and $d\tau_y=dy/D_y$. With $K_*=K_r/s_*$, $U_r=(2-Q_r)\sigma/(Q_r\nu)-Q_r x/\nu^2$, and $R=Q_r^{1/2}\Psi$, and dots denoting derivatives with respect to $\tau_y$, Eq.~\eqref{eq:radial} becomes
\begin{equation}
 \ddot\Psi+[K_*^2+D_y U_r+\tfrac12\ddot{\ln Q_r}
                  -\tfrac14(\dot{\ln Q_r})^2]\Psi=0 .
 \label{eq:uniform-inner}
\end{equation}
When $\beta_s$ is bounded away from zero, the Frobenius data remain smooth after removing $y^{-\ii v/2}$, even at $v=0$. As $(s_*,\beta_s)\to(0,0)$ we have $K_*(0)\to\varsigma/2$; on a small fixed inner interval we use the vectors $(1,\pm\ii K_*)^{\mathsf T}$ and extract the phases $\exp(\pm\ii\int K_*\,d\tau_y)$, with the integral based at the outer endpoint of the interval. Because $\dot K_*=O(D_y)$ and $\partial_x K_*=0$, the residual coupling and its $x$ derivative are $O(D_y)$ in $\tau_y$, so the measure $D_y\,d\tau_y=dy$ provides an integrable majorant for the Volterra solution and its derivative down to $\beta_s=0$. The ingoing solution keeps the minus sign even for $K_*(0)<0$, and propagation to a fixed large $Y$ remains regular across any later zero of $K_*$.

Across the logarithmic overlap $Ys_*\le z_r\le\eta_0$, the Euler remainder and its $x$ derivative are $O(z_r+s_*/z_r)$ while the limiting indices stay compactly inside $(0,1/2)$; variation of constants keeps the propagator and its inverse bounded, so differentiating with respect to $x$ over this logarithmic interval introduces at most a factor $O(1+|\ln s_*|)$, whereas the exterior radiation basis at fixed $\eta_0$ has a bounded $x$ derivative. In the limiting inner equation the Frobenius error at $Y$ is $O(Y^{-1})$, uniformly on the compact interval of $\beta_s$, because the exponents are separated and the solution is analytic in $1/Y$; the far Euler error is $O(\eta_0)$. Fixing the two cuts before taking the limit makes the convergence uniform, keeping the matched columns (after removing the common factor $s_*^{1/2}$) invertible and bounded away from zero.

% Bibliography: output of BibTeX (apsrev4-2) pasted in, as APS requests.

\begin{thebibliography}{57}%
\makeatletter
\providecommand \@ifxundefined [1]{%
 \@ifx{#1\undefined}
}%
\providecommand \@ifnum [1]{%
 \ifnum #1\expandafter \@firstoftwo
 \else \expandafter \@secondoftwo
 \fi
}%
\providecommand \@ifx [1]{%
 \ifx #1\expandafter \@firstoftwo
 \else \expandafter \@secondoftwo
 \fi
}%
\providecommand \natexlab [1]{#1}%
\providecommand \enquote  [1]{``#1''}%
\providecommand \bibnamefont  [1]{#1}%
\providecommand \bibfnamefont [1]{#1}%
\providecommand \citenamefont [1]{#1}%
\providecommand \href@noop [0]{\@secondoftwo}%
\providecommand \href [0]{\begingroup \@sanitize@url \@href}%
\providecommand \@href[1]{\@@startlink{#1}\@@href}%
\providecommand \@@href[1]{\endgroup#1\@@endlink}%
\providecommand \@sanitize@url [0]{\catcode `\\12\catcode `\$12\catcode
  `\&12\catcode `\#12\catcode `\^12\catcode `\_12\catcode `\%12\relax}%
\providecommand \@@startlink[1]{}%
\providecommand \@@endlink[0]{}%
\providecommand \url  [0]{\begingroup\@sanitize@url \@url }%
\providecommand \@url [1]{\endgroup\@href {#1}{\urlprefix }}%
\providecommand \urlprefix  [0]{URL }%
\providecommand \Eprint [0]{\href }%
\providecommand \doibase [0]{https://doi.org/}%
\providecommand \selectlanguage [0]{\@gobble}%
\providecommand \bibinfo  [0]{\@secondoftwo}%
\providecommand \bibfield  [0]{\@secondoftwo}%
\providecommand \translation [1]{[#1]}%
\providecommand \BibitemOpen [0]{}%
\providecommand \bibitemStop [0]{}%
\providecommand \bibitemNoStop [0]{.\EOS\space}%
\providecommand \EOS [0]{\spacefactor3000\relax}%
\providecommand \BibitemShut  [1]{\csname bibitem#1\endcsname}%
\let\auto@bib@innerbib\@empty
%</preamble>
\bibitem [{\citenamefont {Berti}\ \emph {et~al.}(2009)\citenamefont {Berti},
  \citenamefont {Cardoso},\ and\ \citenamefont {Starinets}}]{Berti:2009kk}%
  \BibitemOpen
  \bibfield  {author} {\bibinfo {author} {\bibfnamefont {E.}~\bibnamefont
  {Berti}}, \bibinfo {author} {\bibfnamefont {V.}~\bibnamefont {Cardoso}},\
  and\ \bibinfo {author} {\bibfnamefont {A.~O.}\ \bibnamefont {Starinets}},\
  }\bibfield  {title} {\bibinfo {title} {{Quasinormal modes of black holes and
  black branes}},\ }\href {https://doi.org/10.1088/0264-9381/26/16/163001}
  {\bibfield  {journal} {\bibinfo  {journal} {Class. Quant. Grav.}\ }\textbf
  {\bibinfo {volume} {26}},\ \bibinfo {pages} {163001} (\bibinfo {year}
  {2009})},\ \Eprint {https://arxiv.org/abs/0905.2975} {arXiv:0905.2975
  [gr-qc]} \BibitemShut {NoStop}%
\bibitem [{\citenamefont {Lunin}(2017)}]{Lunin:2017drx}%
  \BibitemOpen
  \bibfield  {author} {\bibinfo {author} {\bibfnamefont {O.}~\bibnamefont
  {Lunin}},\ }\bibfield  {title} {\bibinfo {title} {{Maxwell's equations in the
  Myers-Perry geometry}},\ }\href {https://doi.org/10.1007/JHEP12(2017)138}
  {\bibfield  {journal} {\bibinfo  {journal} {JHEP}\ }\textbf {\bibinfo
  {volume} {12}},\ \bibinfo {pages} {138} (\bibinfo {year} {2017})},\ \Eprint
  {https://arxiv.org/abs/1708.06766} {arXiv:1708.06766 [hep-th]} \BibitemShut
  {NoStop}%
\bibitem [{\citenamefont {Krtou{\v{s}}}\ \emph {et~al.}(2018)\citenamefont
  {Krtou{\v{s}}}, \citenamefont {Frolov},\ and\ \citenamefont
  {Kubiz{\v{n}}{\'a}k}}]{Krtous:2018bvk}%
  \BibitemOpen
  \bibfield  {author} {\bibinfo {author} {\bibfnamefont {P.}~\bibnamefont
  {Krtou{\v{s}}}}, \bibinfo {author} {\bibfnamefont {V.~P.}\ \bibnamefont
  {Frolov}},\ and\ \bibinfo {author} {\bibfnamefont {D.}~\bibnamefont
  {Kubiz{\v{n}}{\'a}k}},\ }\bibfield  {title} {\bibinfo {title} {{Separation of
  Maxwell equations in Kerr--NUT--(A)dS spacetimes}},\ }\href
  {https://doi.org/10.1016/j.nuclphysb.2018.06.019} {\bibfield  {journal}
  {\bibinfo  {journal} {Nucl. Phys. B}\ }\textbf {\bibinfo {volume} {934}},\
  \bibinfo {pages} {7} (\bibinfo {year} {2018})},\ \Eprint
  {https://arxiv.org/abs/1803.02485} {arXiv:1803.02485 [hep-th]} \BibitemShut
  {NoStop}%
\bibitem [{\citenamefont {Frolov}\ \emph {et~al.}(2018)\citenamefont {Frolov},
  \citenamefont {Krtou{\v{s}}}, \citenamefont {Kubiz{\v{n}}{\'a}k},\ and\
  \citenamefont {Santos}}]{Frolov:2018ezx}%
  \BibitemOpen
  \bibfield  {author} {\bibinfo {author} {\bibfnamefont {V.~P.}\ \bibnamefont
  {Frolov}}, \bibinfo {author} {\bibfnamefont {P.}~\bibnamefont
  {Krtou{\v{s}}}}, \bibinfo {author} {\bibfnamefont {D.}~\bibnamefont
  {Kubiz{\v{n}}{\'a}k}},\ and\ \bibinfo {author} {\bibfnamefont {J.~E.}\
  \bibnamefont {Santos}},\ }\bibfield  {title} {\bibinfo {title} {{Massive
  Vector Fields in Rotating Black-Hole Spacetimes: Separability and Quasinormal
  Modes}},\ }\href {https://doi.org/10.1103/PhysRevLett.120.231103} {\bibfield
  {journal} {\bibinfo  {journal} {Phys. Rev. Lett.}\ }\textbf {\bibinfo
  {volume} {120}},\ \bibinfo {pages} {231103} (\bibinfo {year} {2018})},\
  \Eprint {https://arxiv.org/abs/1804.00030} {arXiv:1804.00030 [hep-th]}
  \BibitemShut {NoStop}%
\bibitem [{\citenamefont {Brito}\ \emph {et~al.}(2015)\citenamefont {Brito},
  \citenamefont {Cardoso},\ and\ \citenamefont {Pani}}]{Brito:2015oca}%
  \BibitemOpen
  \bibfield  {author} {\bibinfo {author} {\bibfnamefont {R.}~\bibnamefont
  {Brito}}, \bibinfo {author} {\bibfnamefont {V.}~\bibnamefont {Cardoso}},\
  and\ \bibinfo {author} {\bibfnamefont {P.}~\bibnamefont {Pani}},\ }\bibfield
  {title} {\bibinfo {title} {{Superradiance: Energy Extraction, Black-Hole
  Bombs and Implications for Astrophysics and Particle Physics}},\ }\href
  {https://doi.org/10.1007/978-3-319-19000-6} {\bibfield
  {journal} {\bibinfo  {journal} {Lect. Notes Phys.}\ }\textbf {\bibinfo
  {volume} {906}},\ \bibinfo {pages} {1} (\bibinfo {year} {2015})},\ \Eprint
  {https://arxiv.org/abs/1501.06570} {arXiv:1501.06570 [gr-qc]} \BibitemShut
  {NoStop}%
\bibitem [{\citenamefont {Dolan}(2018)}]{Dolan:2018dqv}%
  \BibitemOpen
  \bibfield  {author} {\bibinfo {author} {\bibfnamefont {S.~R.}\ \bibnamefont
  {Dolan}},\ }\bibfield  {title} {\bibinfo {title} {{Instability of the Proca
  field on Kerr spacetime}},\ }\href
  {https://doi.org/10.1103/PhysRevD.98.104006} {\bibfield  {journal} {\bibinfo
  {journal} {Phys. Rev. D}\ }\textbf {\bibinfo {volume} {98}},\ \bibinfo
  {pages} {104006} (\bibinfo {year} {2018})},\ \Eprint
  {https://arxiv.org/abs/1806.01604} {arXiv:1806.01604 [gr-qc]} \BibitemShut
  {NoStop}%
\bibitem [{\citenamefont {Percival}\ and\ \citenamefont
  {Dolan}(2020)}]{Percival:2020skc}%
  \BibitemOpen
  \bibfield  {author} {\bibinfo {author} {\bibfnamefont {J.}~\bibnamefont
  {Percival}}\ and\ \bibinfo {author} {\bibfnamefont {S.~R.}\ \bibnamefont
  {Dolan}},\ }\bibfield  {title} {\bibinfo {title} {{Quasinormal modes of
  massive vector fields on the Kerr spacetime}},\ }\href
  {https://doi.org/10.1103/PhysRevD.102.104055} {\bibfield  {journal} {\bibinfo
   {journal} {Phys. Rev. D}\ }\textbf {\bibinfo {volume} {102}},\ \bibinfo
  {pages} {104055} (\bibinfo {year} {2020})},\ \Eprint
  {https://arxiv.org/abs/2008.10621} {arXiv:2008.10621 [gr-qc]} \BibitemShut
  {NoStop}%
\bibitem [{\citenamefont {Calz\`a}\ \emph {et~al.}(2026)\citenamefont
  {Calz\`a}, \citenamefont {Barbosa}, \citenamefont {Perez-Gonzalez},\ and\
  \citenamefont {Rosa}}]{Calza:2026}%
  \BibitemOpen
  \bibfield  {author} {\bibinfo {author} {\bibfnamefont {M.}~\bibnamefont
  {Calz\`a}}, \bibinfo {author} {\bibfnamefont {M.~F.}\ \bibnamefont
  {Barbosa}}, \bibinfo {author} {\bibfnamefont {Y.~F.}\ \bibnamefont
  {Perez-Gonzalez}},\ and\ \bibinfo {author} {\bibfnamefont {J.~G.}\
  \bibnamefont {Rosa}},\ }\bibfield  {title} {\bibinfo {title} {{Hawking
  emission of massive vector fields by Kerr black holes}},\ }\href
  {https://doi.org/10.1103/kcpk-yyz1} {\bibfield  {journal} {\bibinfo
  {journal} {Phys. Rev. D}\ } (\bibinfo {year} {2026}),\ \bibinfo {note}
  {accepted 11 December 2026}},\ \Eprint {https://arxiv.org/abs/2607.18395}
  {arXiv:2607.18395} \BibitemShut {NoStop}%
\bibitem [{\citenamefont {Aminov}\ \emph {et~al.}(2022)\citenamefont {Aminov},
  \citenamefont {Grassi},\ and\ \citenamefont {Hatsuda}}]{Aminov:2020yma}%
  \BibitemOpen
  \bibfield  {author} {\bibinfo {author} {\bibfnamefont {G.}~\bibnamefont
  {Aminov}}, \bibinfo {author} {\bibfnamefont {A.}~\bibnamefont {Grassi}},\
  and\ \bibinfo {author} {\bibfnamefont {Y.}~\bibnamefont {Hatsuda}},\
  }\bibfield  {title} {\bibinfo {title} {{Black Hole Quasinormal Modes and
  Seiberg{\textendash}Witten Theory}},\ }\href
  {https://doi.org/10.1007/s00023-021-01137-x} {\bibfield  {journal} {\bibinfo
  {journal} {Annales Henri Poincar{\'e}}\ }\textbf {\bibinfo {volume} {23}},\
  \bibinfo {pages} {1951} (\bibinfo {year} {2022})},\ \Eprint
  {https://arxiv.org/abs/2006.06111} {arXiv:2006.06111 [hep-th]} \BibitemShut
  {NoStop}%
\bibitem [{\citenamefont {Bonelli}\ \emph {et~al.}(2022)\citenamefont
  {Bonelli}, \citenamefont {Iossa}, \citenamefont {Panea~Lichtig},\ and\
  \citenamefont {Tanzini}}]{Bonelli:2021uvf}%
  \BibitemOpen
  \bibfield  {author} {\bibinfo {author} {\bibfnamefont {G.}~\bibnamefont
  {Bonelli}}, \bibinfo {author} {\bibfnamefont {C.}~\bibnamefont {Iossa}},
  \bibinfo {author} {\bibfnamefont {D.}~\bibnamefont {Panea~Lichtig}},\ and\
  \bibinfo {author} {\bibfnamefont {A.}~\bibnamefont {Tanzini}},\ }\bibfield
  {title} {\bibinfo {title} {{Exact solution of Kerr black hole perturbations
  via CFT2 and instanton counting: Greybody factor, quasinormal modes, and Love
  numbers}},\ }\href {https://doi.org/10.1103/PhysRevD.105.044047} {\bibfield
  {journal} {\bibinfo  {journal} {Phys. Rev. D}\ }\textbf {\bibinfo {volume}
  {105}},\ \bibinfo {pages} {044047} (\bibinfo {year} {2022})},\ \Eprint
  {https://arxiv.org/abs/2105.04483} {arXiv:2105.04483 [hep-th]} \BibitemShut
  {NoStop}%
\bibitem [{\citenamefont {Wang}\ \emph {et~al.}(2026)\citenamefont {Wang},
  \citenamefont {Yang},\ and\ \citenamefont {Zhang}}]{Wang:2026ern}%
  \BibitemOpen
  \bibfield  {author} {\bibinfo {author} {\bibfnamefont {Y.-R.}\ \bibnamefont
  {Wang}}, \bibinfo {author} {\bibfnamefont {P.}~\bibnamefont {Yang}},\ and\
  \bibinfo {author} {\bibfnamefont {K.}~\bibnamefont {Zhang}},\ }\bibfield
  {title} {\bibinfo {title} {{Quasinormal modes of extremal
  Reissner--Nordstr\"om black holes via Seiberg--Witten quantization}},\
  }\href {https://doi.org/10.1007/JHEP07(2026)121} {\bibfield  {journal}
  {\bibinfo  {journal} {J. High Energy Phys.}\ }\textbf {\bibinfo {volume}
  {07}}\ (\bibinfo {year} {2026})\ \bibinfo {pages} {121}},\ \Eprint
  {https://arxiv.org/abs/2603.19168} {arXiv:2603.19168 [hep-th]} \BibitemShut
  {NoStop}%
\bibitem [{\citenamefont {Ge}\ \emph {et~al.}(2025)\citenamefont {Ge},
  \citenamefont {Matsumoto},\ and\ \citenamefont {Zhang}}]{Ge:2025yqk}%
  \BibitemOpen
  \bibfield  {author} {\bibinfo {author} {\bibfnamefont {X.-H.}\ \bibnamefont
  {Ge}}, \bibinfo {author} {\bibfnamefont {M.}~\bibnamefont {Matsumoto}},\ and\
  \bibinfo {author} {\bibfnamefont {K.}~\bibnamefont {Zhang}},\ }\bibfield
  {title} {\bibinfo {title} {{Massive vector field perturbations in the
  Schwarzschild spacetime from supersymmetric gauge theory}},\ }\href
  {https://doi.org/10.1103/3dwl-gg8g} {\bibfield  {journal} {\bibinfo
  {journal} {Phys. Rev. D}\ }\textbf {\bibinfo {volume} {112}},\ \bibinfo
  {pages} {046024} (\bibinfo {year} {2025})},\ \Eprint
  {https://arxiv.org/abs/2502.15627} {arXiv:2502.15627 [hep-th]} \BibitemShut
  {NoStop}%
\bibitem [{\citenamefont {Yang}\ \emph
  {et~al.}(2027)\citenamefont {Yang}, \citenamefont {Wang},\ and\
  \citenamefont {Zhang}}]{Yang:2026xrz}%
  \BibitemOpen
  \bibfield  {author} {\bibinfo {author} {\bibfnamefont {P.}~\bibnamefont
  {Yang}}, \bibinfo {author} {\bibfnamefont {Y.-R.}\ \bibnamefont {Wang}},\
  and\ \bibinfo {author} {\bibfnamefont {K.}~\bibnamefont {Zhang}},\
  }\bibfield
  {title} {\bibinfo {title} {{Extended Heun hierarchy in quantum
  Seiberg--Witten geometry}},\ }\href
  {https://doi.org/10.1016/j.aop.2026.170862} {\bibfield {journal} {\bibinfo
  {journal} {Ann. Phys. (N.Y.)}\ }\textbf {\bibinfo {volume} {497}},\ \bibinfo
  {pages} {170862} (\bibinfo {year} {2027})},\ \Eprint
  {https://arxiv.org/abs/2601.05204} {arXiv:2601.05204 [hep-th]} \BibitemShut
  {NoStop}%
\bibitem [{\citenamefont {Yang}\ and\ \citenamefont
  {Zhang}(2026)}]{Yang:2026dpt}%
  \BibitemOpen
  \bibfield  {author} {\bibinfo {author} {\bibfnamefont {P.}~\bibnamefont
  {Yang}}\ and\ \bibinfo {author} {\bibfnamefont {K.}~\bibnamefont {Zhang}},\
  }\bibfield
  {title} {\bibinfo {title} {{Decoupling limit of quiver theories and
  the angular spectra of extreme $C$ metrics}},\ }\href
  {https://doi.org/10.1103/nk2h-8jyn} {\bibfield {journal} {\bibinfo
  {journal} {Phys. Rev. D}} (accepted 17 December \bibinfo {year} {2026})},\
  \Eprint {https://arxiv.org/abs/2607.08747} {arXiv:2607.08747 [hep-th]}
  \BibitemShut {NoStop}%
\bibitem [{\citenamefont {Bonelli}\ \emph {et~al.}(2023)\citenamefont
  {Bonelli}, \citenamefont {Iossa}, \citenamefont {Panea~Lichtig},\ and\
  \citenamefont {Tanzini}}]{Bonelli:2022ten}%
  \BibitemOpen
  \bibfield  {author} {\bibinfo {author} {\bibfnamefont {G.}~\bibnamefont
  {Bonelli}}, \bibinfo {author} {\bibfnamefont {C.}~\bibnamefont {Iossa}},
  \bibinfo {author} {\bibfnamefont {D.}~\bibnamefont {Panea~Lichtig}},\ and\
  \bibinfo {author} {\bibfnamefont {A.}~\bibnamefont {Tanzini}},\ }\bibfield
  {title} {\bibinfo {title} {{Irregular Liouville Correlators and Connection
  Formulae for Heun Functions}},\ }\href
  {https://doi.org/10.1007/s00220-022-04497-5} {\bibfield  {journal} {\bibinfo
  {journal} {Commun. Math. Phys.}\ }\textbf {\bibinfo {volume} {397}},\
  \bibinfo {pages} {635} (\bibinfo {year} {2023})},\ \Eprint
  {https://arxiv.org/abs/2201.04491} {arXiv:2201.04491 [hep-th]} \BibitemShut
  {NoStop}%
\bibitem [{\citenamefont {Lisovyy}\ and\ \citenamefont
  {Naidiuk}(2022)}]{Lisovyy:2022flm}%
  \BibitemOpen
  \bibfield  {author} {\bibinfo {author} {\bibfnamefont {O.}~\bibnamefont
  {Lisovyy}}\ and\ \bibinfo {author} {\bibfnamefont {A.}~\bibnamefont
  {Naidiuk}},\ }\bibfield  {title} {\bibinfo {title} {{Perturbative connection
  formulas for Heun equations}},\ }\href
  {https://doi.org/10.1088/1751-8121/ac9ba7} {\bibfield  {journal} {\bibinfo
  {journal} {J. Phys. A}\ }\textbf {\bibinfo {volume} {55}},\ \bibinfo {pages}
  {434005} (\bibinfo {year} {2022})},\ \Eprint
  {https://arxiv.org/abs/2208.01604} {arXiv:2208.01604 [math-ph]} \BibitemShut
  {NoStop}%
\bibitem [{\citenamefont {Arnaudo}\ \emph {et~al.}(2026)\citenamefont
  {Arnaudo}, \citenamefont {Grassi},\ and\ \citenamefont
  {Hao}}]{Arnaudo:2025kof}%
  \BibitemOpen
  \bibfield  {author} {\bibinfo {author} {\bibfnamefont {P.}~\bibnamefont
  {Arnaudo}}, \bibinfo {author} {\bibfnamefont {A.}~\bibnamefont {Grassi}},\
  and\ \bibinfo {author} {\bibfnamefont {Q.}~\bibnamefont {Hao}},\ }\bibfield
  {title} {\bibinfo {title} {{On quivers, spectral networks and black holes}},\
  }\href {https://doi.org/10.1007/s11005-026-02136-x} {\bibfield  {journal}
  {\bibinfo  {journal} {Lett. Math. Phys.}\ }\textbf {\bibinfo {volume}
  {116}},\ \bibinfo {pages} {120} (\bibinfo {year} {2026})},\ \bibinfo {note}
  {connection conventions follow arXiv:2502.01526v1},\ \Eprint
  {https://arxiv.org/abs/2502.01526} {arXiv:2502.01526 [hep-th]} \BibitemShut
  {NoStop}%
\bibitem [{\citenamefont {Liu}\ and\ \citenamefont {Zhu}(2025)}]{Liu:2024eut}%
  \BibitemOpen
  \bibfield  {author} {\bibinfo {author} {\bibfnamefont {P.}~\bibnamefont
  {Liu}}\ and\ \bibinfo {author} {\bibfnamefont {R.-D.}\ \bibnamefont {Zhu}},\
  }\bibfield  {title} {\bibinfo {title} {{Notes on quasinormal modes of charged
  de Sitter blackholes from quiver gauge theories}},\ }\href
  {https://doi.org/10.1007/JHEP06(2025)015} {\bibfield  {journal} {\bibinfo
  {journal} {JHEP}\ }\textbf {\bibinfo {volume} {06}},\ \bibinfo {pages}
  {015} (\bibinfo {year} {2025})},\ \Eprint {https://arxiv.org/abs/2412.18359} {arXiv:2412.18359
  [hep-th]} \BibitemShut {NoStop}%
\bibitem [{\citenamefont {Yang}\ \emph
  {et~al.}(2026)\citenamefont {Yang}, \citenamefont {Matsumoto},
  \citenamefont {Ge},\ and\ \citenamefont {Zhang}}]{CompanionPRL}%
  \BibitemOpen
  \bibfield  {author} {\bibinfo {author} {\bibfnamefont {P.}~\bibnamefont
  {Yang}}, \bibinfo {author} {\bibfnamefont {M.}~\bibnamefont {Matsumoto}},
  \bibinfo {author} {\bibfnamefont {X.-H.}\ \bibnamefont {Ge}},\ and\ \bibinfo
  {author} {\bibfnamefont {K.}~\bibnamefont {Zhang}},\ }\bibfield  {title}
  {\bibinfo {title} {{Polarization lifetime reversals for massive vector fields
  near extremal Kerr black holes}}} (\bibinfo {year} {2026}),\
  \bibinfo {note} {companion Letter, \href{https://arxiv.org/abs/2612.04341}{arXiv:2612.04341}}\BibitemShut {Stop}%
\bibitem [{\citenamefont {Detweiler}(1980)}]{Detweiler:1980gk}%
  \BibitemOpen
  \bibfield  {author} {\bibinfo {author} {\bibfnamefont {S.~L.}\ \bibnamefont
  {Detweiler}},\ }\bibfield  {title} {\bibinfo {title} {{Black holes and
  gravitational waves. III. The resonant frequencies of rotating holes}},\
  }\href {https://doi.org/10.1086/158109} {\bibfield  {journal} {\bibinfo
  {journal} {Astrophys. J.}\ }\textbf {\bibinfo {volume} {239}},\ \bibinfo
  {pages} {292} (\bibinfo {year} {1980})}\BibitemShut {NoStop}%
\bibitem [{\citenamefont {Bredberg}\ \emph {et~al.}(2010)\citenamefont
  {Bredberg}, \citenamefont {Hartman}, \citenamefont {Song},\ and\
  \citenamefont {Strominger}}]{Bredberg:2009}%
  \BibitemOpen
  \bibfield  {author} {\bibinfo {author} {\bibfnamefont {I.}~\bibnamefont
  {Bredberg}}, \bibinfo {author} {\bibfnamefont {T.}~\bibnamefont {Hartman}},
  \bibinfo {author} {\bibfnamefont {W.}~\bibnamefont {Song}},\ and\ \bibinfo
  {author} {\bibfnamefont {A.}~\bibnamefont {Strominger}},\ }\bibfield  {title}
  {\bibinfo {title} {{Black hole superradiance from Kerr/CFT}},\ }\href
  {https://doi.org/10.1007/JHEP04(2010)019} {\bibfield  {journal} {\bibinfo
  {journal} {JHEP}\ }\textbf {\bibinfo {volume} {04}},\ \bibinfo {pages} {019}
  (\bibinfo {year} {2010})},\ \Eprint {https://arxiv.org/abs/0907.3477}
  {arXiv:0907.3477} \BibitemShut {NoStop}%
\bibitem [{\citenamefont {Hartman}\ \emph {et~al.}(2010)\citenamefont
  {Hartman}, \citenamefont {Song},\ and\ \citenamefont
  {Strominger}}]{Hartman:2009}%
  \BibitemOpen
  \bibfield  {author} {\bibinfo {author} {\bibfnamefont {T.}~\bibnamefont
  {Hartman}}, \bibinfo {author} {\bibfnamefont {W.}~\bibnamefont {Song}},\ and\
  \bibinfo {author} {\bibfnamefont {A.}~\bibnamefont {Strominger}},\ }\bibfield
   {title} {\bibinfo {title} {{Holographic derivation of Kerr--Newman
  scattering amplitudes for general charge and spin}},\ }\href
  {https://doi.org/10.1007/JHEP03(2010)118} {\bibfield  {journal} {\bibinfo
  {journal} {JHEP}\ }\textbf {\bibinfo {volume} {03}},\ \bibinfo {pages} {118}
  (\bibinfo {year} {2010})},\ \Eprint {https://arxiv.org/abs/0908.3909}
  {arXiv:0908.3909} \BibitemShut {NoStop}%
\bibitem [{\citenamefont {Castro}\ \emph {et~al.}(2013)\citenamefont {Castro},
  \citenamefont {Lapan}, \citenamefont {Maloney},\ and\ \citenamefont
  {Rodriguez}}]{Castro:2013}%
  \BibitemOpen
  \bibfield  {author} {\bibinfo {author} {\bibfnamefont {A.}~\bibnamefont
  {Castro}}, \bibinfo {author} {\bibfnamefont {J.~M.}\ \bibnamefont {Lapan}},
  \bibinfo {author} {\bibfnamefont {A.}~\bibnamefont {Maloney}},\ and\ \bibinfo
  {author} {\bibfnamefont {M.~J.}\ \bibnamefont {Rodriguez}},\ }\bibfield
  {title} {\bibinfo {title} {{Black hole scattering from monodromy}},\ }\href
  {https://doi.org/10.1088/0264-9381/30/16/165005} {\bibfield  {journal}
  {\bibinfo  {journal} {Class. Quantum Grav.}\ }\textbf {\bibinfo {volume}
  {30}},\ \bibinfo {pages} {165005} (\bibinfo {year} {2013})},\ \Eprint
  {https://arxiv.org/abs/1304.3781} {arXiv:1304.3781} \BibitemShut {NoStop}%
\bibitem [{\citenamefont {Jimbo}\ and\ \citenamefont
  {Miwa}(1981)}]{Jimbo:1981zz2}%
  \BibitemOpen
  \bibfield  {author} {\bibinfo {author} {\bibfnamefont {M.}~\bibnamefont
  {Jimbo}}\ and\ \bibinfo {author} {\bibfnamefont {T.}~\bibnamefont {Miwa}},\
  }\bibfield  {title} {\bibinfo {title} {{Monodromy preserving deformation of
  linear ordinary differential equations with rational coefficients. II}},\
  }\href {https://doi.org/10.1016/0167-2789(81)90021-X} {\bibfield  {journal} {\bibinfo  {journal} {Physica D}\
  }\textbf {\bibinfo {volume} {2}},\ \bibinfo {pages} {407} (\bibinfo {year}
  {1981})}\BibitemShut {NoStop}%
\bibitem [{\citenamefont {Novaes}\ and\ \citenamefont {Carneiro~da
  Cunha}(2014)}]{Novaes:2014lha}%
  \BibitemOpen
  \bibfield  {author} {\bibinfo {author} {\bibfnamefont {F.}~\bibnamefont
  {Novaes}}\ and\ \bibinfo {author} {\bibfnamefont {B.}~\bibnamefont
  {Carneiro~da Cunha}},\ }\bibfield  {title} {\bibinfo {title} {{Isomonodromy,
  Painlev{\'e} transcendents and scattering off of black holes}},\ }\href
  {https://doi.org/10.1007/JHEP07(2014)132} {\bibfield  {journal} {\bibinfo
  {journal} {JHEP}\ }\textbf {\bibinfo {volume} {07}},\ \bibinfo {pages}
  {132} (\bibinfo {year} {2014})},\ \Eprint {https://arxiv.org/abs/1404.5188} {arXiv:1404.5188 [hep-th]}
  \BibitemShut {NoStop}%
\bibitem [{\citenamefont {Carneiro~da Cunha}\ and\ \citenamefont
  {Novaes}(2015)}]{CarneirodaCunha:2015hzd}%
  \BibitemOpen
  \bibfield  {author} {\bibinfo {author} {\bibfnamefont {B.}~\bibnamefont
  {Carneiro~da Cunha}}\ and\ \bibinfo {author} {\bibfnamefont {F.}~\bibnamefont
  {Novaes}},\ }\bibfield  {title} {\bibinfo {title} {{Kerr Scattering
  Coefficients via Isomonodromy}},\ }\href
  {https://doi.org/10.1007/JHEP11(2015)144} {\bibfield  {journal} {\bibinfo
  {journal} {JHEP}\ }\textbf {\bibinfo {volume} {11}},\ \bibinfo {pages}
  {144} (\bibinfo {year} {2015})},\ \Eprint {https://arxiv.org/abs/1506.06588} {arXiv:1506.06588
  [hep-th]} \BibitemShut {NoStop}%
\bibitem [{\citenamefont {Carneiro~da Cunha}\ and\ \citenamefont
  {Cavalcante}(2020)}]{CarneirodaCunha:2019tia}%
  \BibitemOpen
  \bibfield  {author} {\bibinfo {author} {\bibfnamefont {B.}~\bibnamefont
  {Carneiro~da Cunha}}\ and\ \bibinfo {author} {\bibfnamefont {J.~P.}\
  \bibnamefont {Cavalcante}},\ }\bibfield  {title} {\bibinfo {title}
  {{Confluent conformal blocks and the Teukolsky master equation}},\ }\href
  {https://doi.org/10.1103/PhysRevD.102.105013} {\bibfield  {journal} {\bibinfo
   {journal} {Phys. Rev. D}\ }\textbf {\bibinfo {volume} {102}},\ \bibinfo
  {pages} {105013} (\bibinfo {year} {2020})},\ \Eprint
  {https://arxiv.org/abs/1906.10638} {arXiv:1906.10638 [hep-th]} \BibitemShut
  {NoStop}%
\bibitem [{\citenamefont {Lisovyy}\ \emph {et~al.}(2018)\citenamefont
  {Lisovyy}, \citenamefont {Nagoya},\ and\ \citenamefont
  {Roussillon}}]{Lisovyy:2018mnj}%
  \BibitemOpen
  \bibfield  {author} {\bibinfo {author} {\bibfnamefont {O.}~\bibnamefont
  {Lisovyy}}, \bibinfo {author} {\bibfnamefont {H.}~\bibnamefont {Nagoya}},\
  and\ \bibinfo {author} {\bibfnamefont {J.}~\bibnamefont {Roussillon}},\
  }\bibfield  {title} {\bibinfo {title} {{Irregular conformal blocks and
  connection formulae for Painlev{\'e} V functions}},\ }\href
  {https://doi.org/10.1063/1.5031841} {\bibfield  {journal} {\bibinfo
  {journal} {J. Math. Phys.}\ }\textbf {\bibinfo {volume} {59}},\ \bibinfo
  {pages} {091409} (\bibinfo {year} {2018})},\ \Eprint
  {https://arxiv.org/abs/1806.08344} {arXiv:1806.08344 [math-ph]} \BibitemShut
  {NoStop}%
\bibitem [{\citenamefont {Lisovyy}\ and\ \citenamefont
  {Naidiuk}(2021)}]{Lisovyy:2021bkm}%
  \BibitemOpen
  \bibfield  {author} {\bibinfo {author} {\bibfnamefont {O.}~\bibnamefont
  {Lisovyy}}\ and\ \bibinfo {author} {\bibfnamefont {A.}~\bibnamefont
  {Naidiuk}},\ }\bibfield  {title} {\bibinfo {title} {{Accessory parameters in
  confluent Heun equations and classical irregular conformal blocks}},\ }\href
  {https://doi.org/10.1007/s11005-021-01400-6} {\bibfield  {journal} {\bibinfo
  {journal} {Lett. Math. Phys.}\ }\textbf {\bibinfo {volume} {111}},\ \bibinfo
  {pages} {137} (\bibinfo {year} {2021})},\ \Eprint
  {https://arxiv.org/abs/2101.05715} {arXiv:2101.05715 [math-ph]} \BibitemShut
  {NoStop}%
\bibitem [{\citenamefont {Gaiotto}(2012)}]{Gaiotto:2009we}%
  \BibitemOpen
  \bibfield  {author} {\bibinfo {author} {\bibfnamefont {D.}~\bibnamefont
  {Gaiotto}},\ }\bibfield  {title} {\bibinfo {title} {{N=2 dualities}},\ }\href
  {https://doi.org/10.1007/JHEP08(2012)034} {\bibfield  {journal} {\bibinfo
  {journal} {JHEP}\ }\textbf {\bibinfo {volume} {08}},\ \bibinfo {pages}
  {034} (\bibinfo {year} {2012})},\ \Eprint {https://arxiv.org/abs/0904.2715} {arXiv:0904.2715 [hep-th]}
  \BibitemShut {NoStop}%
\bibitem [{\citenamefont {Nekrasov}\ \emph {et~al.}(2018)\citenamefont
  {Nekrasov}, \citenamefont {Pestun},\ and\ \citenamefont
  {Shatashvili}}]{Nekrasov:2013xda}%
  \BibitemOpen
  \bibfield  {author} {\bibinfo {author} {\bibfnamefont {N.}~\bibnamefont
  {Nekrasov}}, \bibinfo {author} {\bibfnamefont {V.}~\bibnamefont {Pestun}},\
  and\ \bibinfo {author} {\bibfnamefont {S.}~\bibnamefont {Shatashvili}},\
  }\bibfield  {title} {\bibinfo {title} {{Quantum geometry and quiver gauge
  theories}},\ }\href {https://doi.org/10.1007/s00220-017-3071-y} {\bibfield
  {journal} {\bibinfo  {journal} {Commun. Math. Phys.}\ }\textbf {\bibinfo
  {volume} {357}},\ \bibinfo {pages} {519} (\bibinfo {year} {2018})},\ \Eprint
  {https://arxiv.org/abs/1312.6689} {arXiv:1312.6689 [hep-th]} \BibitemShut
  {NoStop}%
\bibitem [{\citenamefont {Nekrasov}(2003)}]{Nekrasov:2002qd}%
  \BibitemOpen
  \bibfield  {author} {\bibinfo {author} {\bibfnamefont {N.~A.}\ \bibnamefont
  {Nekrasov}},\ }\bibfield  {title} {\bibinfo {title} {{Seiberg-Witten
  prepotential from instanton counting}},\ }\href
  {https://doi.org/10.4310/ATMP.2003.v7.n5.a4} {\bibfield  {journal} {\bibinfo
  {journal} {Adv. Theor. Math. Phys.}\ }\textbf {\bibinfo {volume} {7}},\
  \bibinfo {pages} {831} (\bibinfo {year} {2003})},\ \Eprint
  {https://arxiv.org/abs/hep-th/0206161} {arXiv:hep-th/0206161} \BibitemShut
  {NoStop}%
\bibitem [{\citenamefont {Nekrasov}\ and\ \citenamefont
  {Okounkov}(2006)}]{Nekrasov:2003rj}%
  \BibitemOpen
  \bibfield  {author} {\bibinfo {author} {\bibfnamefont {N.}~\bibnamefont
  {Nekrasov}}\ and\ \bibinfo {author} {\bibfnamefont {A.}~\bibnamefont
  {Okounkov}},\ }\bibfield  {title} {\bibinfo {title} {{Seiberg-Witten theory
  and random partitions}},\ }\href {https://doi.org/10.1007/0-8176-4467-9_15}
  {\bibfield  {journal} {\bibinfo  {journal} {Prog. Math.}\ }\textbf {\bibinfo
  {volume} {244}},\ \bibinfo {pages} {525} (\bibinfo {year} {2006})},\ \Eprint
  {https://arxiv.org/abs/hep-th/0306238} {arXiv:hep-th/0306238} \BibitemShut
  {NoStop}%
\bibitem [{\citenamefont {Nekrasov}\ and\ \citenamefont
  {Shatashvili}(2010)}]{Nekrasov:2009rc}%
  \BibitemOpen
  \bibfield  {author} {\bibinfo {author} {\bibfnamefont {N.~A.}\ \bibnamefont
  {Nekrasov}}\ and\ \bibinfo {author} {\bibfnamefont {S.~L.}\ \bibnamefont
  {Shatashvili}},\ }\bibfield  {title} {\bibinfo {title} {{Quantization of
  Integrable Systems and Four Dimensional Gauge Theories}},\ }in\ \href
  {https://doi.org/10.1142/9789814304634_0015} {\emph {\bibinfo {booktitle}
  {{16th International Congress on Mathematical Physics}}}}\ (\bibinfo {year}
  {2010})\ pp.\ \bibinfo {pages} {265--289},\ \Eprint
  {https://arxiv.org/abs/0908.4052} {arXiv:0908.4052 [hep-th]} \BibitemShut
  {NoStop}%
\bibitem [{\citenamefont {Matone}(1995)}]{Matone:1995rx}%
  \BibitemOpen
  \bibfield  {author} {\bibinfo {author} {\bibfnamefont {M.}~\bibnamefont
  {Matone}},\ }\bibfield  {title} {\bibinfo {title} {{Instantons and recursion
  relations in N=2 SUSY gauge theory}},\ }\href
  {https://doi.org/10.1016/0370-2693(95)00920-G} {\bibfield  {journal}
  {\bibinfo  {journal} {Phys. Lett. B}\ }\textbf {\bibinfo {volume} {357}},\
  \bibinfo {pages} {342} (\bibinfo {year} {1995})},\ \Eprint
  {https://arxiv.org/abs/hep-th/9506102} {arXiv:hep-th/9506102} \BibitemShut
  {NoStop}%
\bibitem [{\citenamefont {Flume}\ \emph {et~al.}(2004)\citenamefont {Flume},
  \citenamefont {Fucito}, \citenamefont {Morales},\ and\ \citenamefont
  {Poghossian}}]{Flume:2004rp}%
  \BibitemOpen
  \bibfield  {author} {\bibinfo {author} {\bibfnamefont {R.}~\bibnamefont
  {Flume}}, \bibinfo {author} {\bibfnamefont {F.}~\bibnamefont {Fucito}},
  \bibinfo {author} {\bibfnamefont {J.~F.}\ \bibnamefont {Morales}},\ and\
  \bibinfo {author} {\bibfnamefont {R.}~\bibnamefont {Poghossian}},\ }\bibfield
   {title} {\bibinfo {title} {{Matone's relation in the presence of
  gravitational couplings}},\ }\href
  {https://doi.org/10.1088/1126-6708/2004/04/008} {\bibfield  {journal}
  {\bibinfo  {journal} {JHEP}\ }\textbf {\bibinfo {volume} {04}},\ \bibinfo
  {pages} {008} (\bibinfo {year} {2004})},\ \Eprint {https://arxiv.org/abs/hep-th/0403057}
  {arXiv:hep-th/0403057} \BibitemShut {NoStop}%
\bibitem [{\citenamefont {Iwaki}\ \emph {et~al.}(2026)\citenamefont {Iwaki},
  \citenamefont {Nagoya},\ and\ \citenamefont {Shukuta}}]{Iwaki:2026accessory}%
  \BibitemOpen
  \bibfield  {author} {\bibinfo {author} {\bibfnamefont {K.}~\bibnamefont
  {Iwaki}}, \bibinfo {author} {\bibfnamefont {H.}~\bibnamefont {Nagoya}},\ and\
  \bibinfo {author} {\bibfnamefont {A.}~\bibnamefont {Shukuta}},\ }\href@noop {}
  {\bibinfo {title} {{Accessory Parameter of
  Confluent Heun Equations, Voros Periods and classical irregular conformal
  blocks}}} (\bibinfo {year} {2026}),\ \Eprint
  {https://arxiv.org/abs/2605.06079} {arXiv:2605.06079 [math-ph]} \BibitemShut
  {NoStop}%
\bibitem [{\citenamefont {Belavin}\ \emph {et~al.}(1984)\citenamefont
  {Belavin}, \citenamefont {Polyakov},\ and\ \citenamefont
  {Zamolodchikov}}]{Belavin:1984vu}%
  \BibitemOpen
  \bibfield  {author} {\bibinfo {author} {\bibfnamefont {A.~A.}\ \bibnamefont
  {Belavin}}, \bibinfo {author} {\bibfnamefont {A.~M.}\ \bibnamefont
  {Polyakov}},\ and\ \bibinfo {author} {\bibfnamefont {A.~B.}\ \bibnamefont
  {Zamolodchikov}},\ }\bibfield  {title} {\bibinfo {title} {{Infinite Conformal
  Symmetry in Two-Dimensional Quantum Field Theory}},\ }\href
  {https://doi.org/10.1016/0550-3213(84)90052-X} {\bibfield  {journal}
  {\bibinfo  {journal} {Nucl. Phys. B}\ }\textbf {\bibinfo {volume} {241}},\
  \bibinfo {pages} {333} (\bibinfo {year} {1984})}\BibitemShut {NoStop}%
\bibitem [{\citenamefont {Alday}\ \emph {et~al.}(2010)\citenamefont {Alday},
  \citenamefont {Gaiotto},\ and\ \citenamefont {Tachikawa}}]{Alday:2009aq}%
  \BibitemOpen
  \bibfield  {author} {\bibinfo {author} {\bibfnamefont {L.~F.}\ \bibnamefont
  {Alday}}, \bibinfo {author} {\bibfnamefont {D.}~\bibnamefont {Gaiotto}},\
  and\ \bibinfo {author} {\bibfnamefont {Y.}~\bibnamefont {Tachikawa}},\
  }\bibfield  {title} {\bibinfo {title} {{Liouville Correlation Functions from
  Four-dimensional Gauge Theories}},\ }\href
  {https://doi.org/10.1007/s11005-010-0369-5} {\bibfield  {journal} {\bibinfo
  {journal} {Lett. Math. Phys.}\ }\textbf {\bibinfo {volume} {91}},\ \bibinfo
  {pages} {167} (\bibinfo {year} {2010})},\ \Eprint
  {https://arxiv.org/abs/0906.3219} {arXiv:0906.3219 [hep-th]} \BibitemShut
  {NoStop}%
\bibitem [{\citenamefont {Litvinov}\ \emph {et~al.}(2014)\citenamefont
  {Litvinov}, \citenamefont {Lukyanov}, \citenamefont {Nekrasov},\ and\
  \citenamefont {Zamolodchikov}}]{Litvinov:2013sxa}%
  \BibitemOpen
  \bibfield  {author} {\bibinfo {author} {\bibfnamefont {A.}~\bibnamefont
  {Litvinov}}, \bibinfo {author} {\bibfnamefont {S.}~\bibnamefont {Lukyanov}},
  \bibinfo {author} {\bibfnamefont {N.}~\bibnamefont {Nekrasov}},\ and\
  \bibinfo {author} {\bibfnamefont {A.}~\bibnamefont {Zamolodchikov}},\
  }\bibfield  {title} {\bibinfo {title} {{Classical Conformal Blocks and
  Painlev{\'e} VI}},\ }\href {https://doi.org/10.1007/JHEP07(2014)144}
  {\bibfield  {journal} {\bibinfo  {journal} {JHEP}\ }\textbf {\bibinfo
  {volume} {07}},\ \bibinfo {pages} {144} (\bibinfo {year} {2014})},\ \Eprint
  {https://arxiv.org/abs/1309.4700} {arXiv:1309.4700 [hep-th]} \BibitemShut
  {NoStop}%
\bibitem [{\citenamefont {Lencs{\'e}s}\ and\ \citenamefont
  {Novaes}(2018)}]{Lencses:2017dgf}%
  \BibitemOpen
  \bibfield  {author} {\bibinfo {author} {\bibfnamefont {M.}~\bibnamefont
  {Lencs{\'e}s}}\ and\ \bibinfo {author} {\bibfnamefont {F.}~\bibnamefont
  {Novaes}},\ }\bibfield  {title} {\bibinfo {title} {{Classical Conformal
  Blocks and Accessory Parameters from Isomonodromic Deformations}},\ }\href
  {https://doi.org/10.1007/JHEP04(2018)096} {\bibfield  {journal} {\bibinfo
  {journal} {JHEP}\ }\textbf {\bibinfo {volume} {04}},\ \bibinfo {pages}
  {096} (\bibinfo {year} {2018})},\ \Eprint {https://arxiv.org/abs/1709.03476} {arXiv:1709.03476
  [hep-th]} \BibitemShut {NoStop}%
\bibitem [{\citenamefont {{NIST Digital Library of Mathematical
  Functions}}()}]{NIST:DLMF}%
  \BibitemOpen
  \bibfield  {author} {\bibinfo {author} {\bibnamefont {{NIST Digital Library
  of Mathematical Functions}}},\ }\href@noop {} {\bibinfo {title}
  {{Hypergeometric and confluent hypergeometric functions}}},\ \bibinfo
  {howpublished} {\url{https://dlmf.nist.gov/}},\ \bibinfo {note} {sections
  13.7, 13.14 and 15.8; accessed 29 September 2026}\BibitemShut {NoStop}%
\bibitem [{\citenamefont {Thorne}(1974)}]{Thorne:1974ve}%
  \BibitemOpen
  \bibfield  {author} {\bibinfo {author} {\bibfnamefont {K.~S.}\ \bibnamefont
  {Thorne}},\ }\bibfield  {title} {\bibinfo {title} {{Disk-accretion onto a
  black hole. II. Evolution of the hole}},\ }\href
  {https://doi.org/10.1086/152991} {\bibfield  {journal} {\bibinfo  {journal}
  {Astrophys. J.}\ }\textbf {\bibinfo {volume} {191}},\ \bibinfo {pages} {507}
  (\bibinfo {year} {1974})}\BibitemShut {NoStop}%
\bibitem [{\citenamefont {Bardeen}\ and\ \citenamefont
  {Horowitz}(1999)}]{Bardeen:1999px}%
  \BibitemOpen
  \bibfield  {author} {\bibinfo {author} {\bibfnamefont {J.~M.}\ \bibnamefont
  {Bardeen}}\ and\ \bibinfo {author} {\bibfnamefont {G.~T.}\ \bibnamefont
  {Horowitz}},\ }\bibfield  {title} {\bibinfo {title} {{The extreme Kerr throat
  geometry: A vacuum analog of AdS$_2\times S^2$}},\ }\href
  {https://doi.org/10.1103/PhysRevD.60.104030} {\bibfield  {journal} {\bibinfo
  {journal} {Phys. Rev. D}\ }\textbf {\bibinfo {volume} {60}},\ \bibinfo
  {pages} {104030} (\bibinfo {year} {1999})},\ \Eprint
  {https://arxiv.org/abs/hep-th/9905099} {arXiv:hep-th/9905099} \BibitemShut
  {NoStop}%
\bibitem [{\citenamefont {Hod}(2008)}]{Hod:2008zz}%
  \BibitemOpen
  \bibfield  {author} {\bibinfo {author} {\bibfnamefont {S.}~\bibnamefont
  {Hod}},\ }\bibfield  {title} {\bibinfo {title} {{Slow relaxation of rapidly
  rotating black holes}},\ }\href {https://doi.org/10.1103/PhysRevD.78.084035}
  {\bibfield  {journal} {\bibinfo  {journal} {Phys. Rev. D}\ }\textbf {\bibinfo
  {volume} {78}},\ \bibinfo {pages} {084035} (\bibinfo {year} {2008})},\
  \Eprint {https://arxiv.org/abs/0811.3806} {arXiv:0811.3806 [gr-qc]}
  \BibitemShut {NoStop}%
\bibitem [{\citenamefont {Yang}\ \emph
  {et~al.}(2013{\natexlab{a}})\citenamefont {Yang}, \citenamefont {Zhang},
  \citenamefont {Zimmerman}, \citenamefont {Nichols}, \citenamefont {Berti},\
  and\ \citenamefont {Chen}}]{Yang:2012pj}%
  \BibitemOpen
  \bibfield  {author} {\bibinfo {author} {\bibfnamefont {H.}~\bibnamefont
  {Yang}}, \bibinfo {author} {\bibfnamefont {F.}~\bibnamefont {Zhang}},
  \bibinfo {author} {\bibfnamefont {A.}~\bibnamefont {Zimmerman}}, \bibinfo
  {author} {\bibfnamefont {D.~A.}\ \bibnamefont {Nichols}}, \bibinfo {author}
  {\bibfnamefont {E.}~\bibnamefont {Berti}},\ and\ \bibinfo {author}
  {\bibfnamefont {Y.}~\bibnamefont {Chen}},\ }\bibfield  {title} {\bibinfo
  {title} {{Branching of quasinormal modes for nearly extremal Kerr black
  holes}},\ }\href {https://doi.org/10.1103/PhysRevD.87.041502} {\bibfield
  {journal} {\bibinfo  {journal} {Phys. Rev. D}\ }\textbf {\bibinfo {volume}
  {87}},\ \bibinfo {pages} {041502} (\bibinfo {year} {2013}{\natexlab{a}})},\
  \Eprint {https://arxiv.org/abs/1212.3271} {arXiv:1212.3271 [gr-qc]}
  \BibitemShut {NoStop}%
\bibitem [{\citenamefont {Yang}\ \emph
  {et~al.}(2013{\natexlab{b}})\citenamefont {Yang}, \citenamefont {Zimmerman},
  \citenamefont {Zengino{\u{g}}lu}, \citenamefont {Zhang}, \citenamefont
  {Berti},\ and\ \citenamefont {Chen}}]{Yang:2013uba}%
  \BibitemOpen
  \bibfield  {author} {\bibinfo {author} {\bibfnamefont {H.}~\bibnamefont
  {Yang}}, \bibinfo {author} {\bibfnamefont {A.}~\bibnamefont {Zimmerman}},
  \bibinfo {author} {\bibfnamefont {A.}~\bibnamefont {Zengino{\u{g}}lu}},
  \bibinfo {author} {\bibfnamefont {F.}~\bibnamefont {Zhang}}, \bibinfo
  {author} {\bibfnamefont {E.}~\bibnamefont {Berti}},\ and\ \bibinfo {author}
  {\bibfnamefont {Y.}~\bibnamefont {Chen}},\ }\bibfield  {title} {\bibinfo
  {title} {{Quasinormal modes of nearly extremal Kerr spacetimes: spectrum
  bifurcation and power-law ringdown}},\ }\href
  {https://doi.org/10.1103/PhysRevD.88.044047} {\bibfield  {journal} {\bibinfo
  {journal} {Phys. Rev. D}\ }\textbf {\bibinfo {volume} {88}},\ \bibinfo
  {pages} {044047} (\bibinfo {year} {2013}{\natexlab{b}})},\ \Eprint
  {https://arxiv.org/abs/1307.8086} {arXiv:1307.8086 [gr-qc]} \BibitemShut
  {NoStop}%
\bibitem [{\citenamefont {Arnaudo}\ and\ \citenamefont
  {Withers}(2025)}]{ArnaudoWithers2024}%
  \BibitemOpen
  \bibfield  {author} {\bibinfo {author} {\bibfnamefont {P.}~\bibnamefont
  {Arnaudo}}\ and\ \bibinfo {author} {\bibfnamefont {B.}~\bibnamefont
  {Withers}},\ }\bibfield  {title} {\bibinfo {title} {{Exact low-temperature
  Green's functions in AdS/CFT: From the Heun equation to the confluent Heun
  equation}},\ }\href {https://doi.org/10.1103/8n3f-2d33} {\bibfield  {journal}
  {\bibinfo  {journal} {Phys. Rev. D}\ }\textbf {\bibinfo {volume} {111}},\
  \bibinfo {pages} {L121903} (\bibinfo {year} {2025})},\ \Eprint
  {https://arxiv.org/abs/2412.01923} {arXiv:2412.01923 [hep-th]} \BibitemShut
  {NoStop}%
\bibitem [{\citenamefont {Frolov}\ and\ \citenamefont {Krtou{\v{s}}}(2019)}]{FrolovKrtous:2019Duality}%
  \BibitemOpen
  \bibfield {author} {\bibinfo {author} {\bibfnamefont {V.~P.}\ \bibnamefont {Frolov}}\ and\
  \bibinfo {author} {\bibfnamefont {P.}\ \bibnamefont {Krtou{\v{s}}}},\ }
  \bibfield {title} {\bibinfo {title} {Duality and $\mu$ separability of Maxwell equations in Kerr-NUT-(A)dS spacetimes},\ }
  \href {https://doi.org/10.1103/PhysRevD.99.044044}
  {\bibfield {journal} {\bibinfo {journal} {Phys. Rev. D}\ }\textbf {\bibinfo {volume} {99}},\
  \bibinfo {pages} {044044} (\bibinfo {year} {2019})},\
  \Eprint {https://arxiv.org/abs/1812.08697} {arXiv:1812.08697 [hep-th]}\BibitemShut {NoStop}%
\bibitem [{\citenamefont {Miguel}(2024)}]{Miguel:2024EFT}%
  \BibitemOpen
  \bibfield {author} {\bibinfo {author} {\bibfnamefont {F.~S.}\ \bibnamefont {Miguel}},\ }
  \bibfield {title} {\bibinfo {title} {EFT corrections to scalar and vector quasinormal modes of rapidly rotating black holes},\ }
  \href {https://doi.org/10.1103/PhysRevD.109.104016}
  {\bibfield {journal} {\bibinfo {journal} {Phys. Rev. D}\ }\textbf {\bibinfo {volume} {109}},\
  \bibinfo {pages} {104016} (\bibinfo {year} {2024})},\
  \Eprint {https://arxiv.org/abs/2308.03832} {arXiv:2308.03832 [gr-qc]}\BibitemShut {NoStop}%
\bibitem [{\citenamefont {Frolov}\ \emph {et~al.}(2017)\citenamefont {Frolov},
  \citenamefont {Krtou{\v{s}}},\ and\ \citenamefont
  {Kubiz{\v{n}}{\'a}k}}]{Frolov:2017kze}%
  \BibitemOpen
  \bibfield  {author} {\bibinfo {author} {\bibfnamefont {V.~P.}\ \bibnamefont
  {Frolov}}, \bibinfo {author} {\bibfnamefont {P.}~\bibnamefont
  {Krtou{\v{s}}}},\ and\ \bibinfo {author} {\bibfnamefont {D.}~\bibnamefont
  {Kubiz{\v{n}}{\'a}k}},\ }\bibfield  {title} {\bibinfo {title} {{Black holes,
  hidden symmetries, and complete integrability}},\ }\href
  {https://doi.org/10.1007/s41114-017-0009-9} {\bibfield  {journal} {\bibinfo
  {journal} {Living Rev. Rel.}\ }\textbf {\bibinfo {volume} {20}},\ \bibinfo
  {pages} {6} (\bibinfo {year} {2017})},\ \Eprint
  {https://arxiv.org/abs/1705.05482} {arXiv:1705.05482 [gr-qc]} \BibitemShut
  {NoStop}%
\bibitem [{\citenamefont {Dolan}(2019)}]{Dolan:2019Lorenz}%
  \BibitemOpen
  \bibfield {author} {\bibinfo {author} {\bibfnamefont {S.~R.}\ \bibnamefont {Dolan}},\ }
  \bibfield {title} {\bibinfo {title} {Electromagnetic fields on Kerr spacetime, Hertz potentials, and Lorenz gauge},\ }
  \href {https://doi.org/10.1103/PhysRevD.100.044044}
  {\bibfield {journal} {\bibinfo {journal} {Phys. Rev. D}\ }\textbf {\bibinfo {volume} {100}},\
  \bibinfo {pages} {044044} (\bibinfo {year} {2019})},\
  \Eprint {https://arxiv.org/abs/1906.04808} {arXiv:1906.04808 [gr-qc]}\BibitemShut {NoStop}%
\bibitem [{\citenamefont {Leung}\ \emph {et~al.}(1997)\citenamefont {Leung},
  \citenamefont {Liu}, \citenamefont {Suen}, \citenamefont {Tam},\ and\
  \citenamefont {Young}}]{Leung:1997was}%
  \BibitemOpen
  \bibfield  {author} {\bibinfo {author} {\bibfnamefont {P.~T.}\ \bibnamefont
  {Leung}}, \bibinfo {author} {\bibfnamefont {Y.~T.}\ \bibnamefont {Liu}},
  \bibinfo {author} {\bibfnamefont {W.-M.}\ \bibnamefont {Suen}}, \bibinfo
  {author} {\bibfnamefont {C.~Y.}\ \bibnamefont {Tam}},\ and\ \bibinfo {author}
  {\bibfnamefont {K.}~\bibnamefont {Young}},\ }\bibfield  {title} {\bibinfo
  {title} {{Quasinormal Modes of Dirty Black Holes}},\ }\href
  {https://doi.org/10.1103/PhysRevLett.78.2894} {\bibfield  {journal} {\bibinfo
   {journal} {Phys. Rev. Lett.}\ }\textbf {\bibinfo {volume} {78}},\ \bibinfo
  {pages} {2894} (\bibinfo {year} {1997})},\ \Eprint
  {https://arxiv.org/abs/gr-qc/9903031} {arXiv:gr-qc/9903031} \BibitemShut
  {NoStop}%
\bibitem [{\citenamefont {Green}\ \emph {et~al.}(2023)\citenamefont {Green},
  \citenamefont {Hollands}, \citenamefont {Sberna}, \citenamefont {Toomani},\
  and\ \citenamefont {Zimmerman}}]{Green:2022htq}%
  \BibitemOpen
  \bibfield  {author} {\bibinfo {author} {\bibfnamefont {S.~R.}\ \bibnamefont
  {Green}}, \bibinfo {author} {\bibfnamefont {S.}~\bibnamefont {Hollands}},
  \bibinfo {author} {\bibfnamefont {L.}~\bibnamefont {Sberna}}, \bibinfo
  {author} {\bibfnamefont {V.}~\bibnamefont {Toomani}},\ and\ \bibinfo {author}
  {\bibfnamefont {P.}~\bibnamefont {Zimmerman}},\ }\bibfield  {title} {\bibinfo
  {title} {{Conserved currents for a Kerr black hole and orthogonality of
  quasinormal modes}},\ }\href {https://doi.org/10.1103/PhysRevD.107.064030}
  {\bibfield  {journal} {\bibinfo  {journal} {Phys. Rev. D}\ }\textbf {\bibinfo
  {volume} {107}},\ \bibinfo {pages} {064030} (\bibinfo {year}
  {2023})},\ \Eprint {https://arxiv.org/abs/2210.15935} {arXiv:2210.15935
  [gr-qc]} \BibitemShut {NoStop}%
\bibitem [{\citenamefont {Berti}\ and\ \citenamefont
  {Cardoso}(2006)}]{BertiCardoso2006}%
  \BibitemOpen
  \bibfield  {author} {\bibinfo {author} {\bibfnamefont {E.}~\bibnamefont
  {Berti}}\ and\ \bibinfo {author} {\bibfnamefont {V.}~\bibnamefont
  {Cardoso}},\ }\bibfield  {title} {\bibinfo {title} {{Quasinormal ringing of
  Kerr black holes: The excitation factors}},\ }\href
  {https://doi.org/10.1103/PhysRevD.74.104020} {\bibfield  {journal} {\bibinfo
  {journal} {Phys. Rev. D}\ }\textbf {\bibinfo {volume} {74}},\ \bibinfo
  {pages} {104020} (\bibinfo {year} {2006})},\ \Eprint
  {https://arxiv.org/abs/gr-qc/0605118} {arXiv:gr-qc/0605118} \BibitemShut
  {NoStop}%
\bibitem [{\citenamefont {D\'ecanini}\ \emph {et~al.}(2014)\citenamefont
  {D\'ecanini}, \citenamefont {Folacci},\ and\ \citenamefont {Ould
  El~Hadj}}]{Decanini2014}%
  \BibitemOpen
  \bibfield  {author} {\bibinfo {author} {\bibfnamefont {Y.}~\bibnamefont
  {D\'ecanini}}, \bibinfo {author} {\bibfnamefont {A.}~\bibnamefont
  {Folacci}},\ and\ \bibinfo {author} {\bibfnamefont {M.}~\bibnamefont {Ould
  El~Hadj}},\ }\bibfield  {title} {\bibinfo {title} {{Resonant excitation of
  black holes by massive bosonic fields and giant ringings}},\ }\href
  {https://doi.org/10.1103/PhysRevD.89.084066} {\bibfield  {journal} {\bibinfo
  {journal} {Phys. Rev. D}\ }\textbf {\bibinfo {volume} {89}},\ \bibinfo
  {pages} {084066} (\bibinfo {year} {2014})},\ \Eprint
  {https://arxiv.org/abs/1402.2481} {arXiv:1402.2481 [gr-qc]} \BibitemShut
  {NoStop}%
\bibitem [{\citenamefont {Gaiotto}(2013)}]{Gaiotto:2009ma}%
  \BibitemOpen
  \bibfield  {author} {\bibinfo {author} {\bibfnamefont {D.}~\bibnamefont
  {Gaiotto}},\ }\bibfield  {title} {\bibinfo {title} {{Asymptotically free
  $\mathcal{N} = 2$ theories and irregular conformal blocks}},\ }\href
  {https://doi.org/10.1088/1742-6596/462/1/012014} {\bibfield  {journal}
  {\bibinfo  {journal} {J. Phys. Conf. Ser.}\ }\textbf {\bibinfo {volume}
  {462}},\ \bibinfo {pages} {012014} (\bibinfo {year} {2013})},\ \Eprint
  {https://arxiv.org/abs/0908.0307} {arXiv:0908.0307 [hep-th]} \BibitemShut
  {NoStop}%
\end{thebibliography}
\end{document}